\documentclass[aps,prd,onecolumn,showpacs,groupedaddress,nofootinbib]{revtex4-2}
\usepackage{graphicx}
\usepackage{dcolumn}
\usepackage{bm}
\usepackage{color}
\usepackage{longtable}
\usepackage{supertabular}
\usepackage[T1]{fontenc}
\usepackage{epstopdf}
\usepackage{amsmath}
\usepackage{amssymb}
\usepackage{setspace}
\usepackage{multirow}
\usepackage{booktabs}
\usepackage[section]{placeins}
\usepackage{mathrsfs}
\usepackage{hyperref}
\usepackage{xspace}

\makeatletter

\newcommand{\Rmnum}[1]{\expandafter\@slowromancap\romannumeral #1@} 
\newcommand{\bq}{\begin{equation}}
\newcommand{\eq}{\end{equation}}
\newcommand{\bqn}{\begin{eqnarray}}
\newcommand{\eqn}{\end{eqnarray}}
\newcommand{\nb}{\nonumber}

\newtheorem{prop}{Proposition}

\makeatother

\begin{document}
\title{Cuspy images and muted frame dragging of spinning black holes in spiky dark matter halos}

\author{Shui-Fa Shen$^{1}$}
\author{Wei-Liang Qian$^{2,3,4}$}\email[E-mail: ]{wlqian@usp.br}
\author{Kai Lin$^{5}$}
\author{Xiao-Mei Kuang$^{6}$}
\author{Dan Wen$^{7}$}
\author{Rui-Hong Yue$^{6}$}\email[E-mail: ]{rhyue@yzu.edu.cn}

\affiliation{$^{1}$ School of intelligent manufacturing, Zhejiang Guangsha Vocational and Technical University of Construction, 322100, Jinhua, Zhejiang, China}
\affiliation{$^{2}$ Escola de Engenharia de Lorena, Universidade de S\~ao Paulo, 12602-810, Lorena, SP, Brazil}
\affiliation{$^{3}$ Faculdade de Engenharia de Guaratinguet\'a, Universidade Estadual Paulista, 12516-410, Guaratinguet\'a, SP, Brazil}
\affiliation{$^{4}$ School of Physical Science and Technology, Nantong University, Nantong 226019, China}
\affiliation{$^{5}$ Departamento de F\'{\i}sica, Centro de Ci\^encias Exatas e da Natureza, Universidade Federal da Para\'{\i}ba, CEP 58059-970, Jo\~ao Pessoa, Brazil}
\affiliation{$^{6}$ Center for Gravitation and Cosmology, College of Physical Science and Technology, Yangzhou University, Yangzhou 225009, China}
\affiliation{$^{7}$ Chongqing University of Posts and Telecommunications, Chongqing 400065, China}

\begin{abstract}
In this work, we investigate how a dark matter spike affects frame dragging, the shadow and the lensed image of a spinning black hole.
To this end, we take advantage of a recently proposed rotating metric, whose analytic and separable form allows the photon orbits, the shadow and the image to be evaluated by simple quadratures.
Intuitively, one might expect the additional mass to strengthen frame dragging and enlarge the shadow, whereas, by analogy with Newton's shell theorem, matter outside the photon orbits might leave the shadow unaltered.
Instead, the halo slows the clocks in the central cavity and thereby weakens frame dragging as seen from infinity.
In fact, as long as the spike stays outside the photon orbits, the same redshift merely enlarges the Kerr shadow, whose shape remains intact.
However, the outcome is drastically different once a compact spike reaches the photon orbits.
We show that the shadow can then develop a cusp, even if the same spike supports no photon sphere in the absence of rotation.
At the cusp, the orbit that determines photon capture jumps between two radii inside the spike.
Moreover, ray tracing reveals that the cusp also leaves its mark on the image, where a second photon ring branches off from the shadow at this point.
In an example with $a/M_{\rm B}=0.78$, successive images of the background next to the retrograde edge approach the shadow by a factor of merely $3.7$ per half turn, compared with $50$ in Kerr.
\end{abstract}

\date{\today}

\maketitle

\newpage
\section{Introduction}\label{sec:intro}

Galactic dark matter (DM) halos provide a physical environment in which to examine how the spin and mass of a central black hole are inferred~\cite{agr-dark-matter-review-02,agr-dark-matter-review-03,agr-dark-matter-review-04}.
In particular, a concentration of DM near a spinning black hole may affect both the precession of orbits due to frame dragging and the image formed by light propagating through the halo.
The question is of practical relevance, since the mass and spin of a black hole are read from such observations by assuming that the hole is alone.
An unnoticed halo would therefore be misread as a different mass or a different spin.
Intuitively, there are two simple expectations, which contradict each other.
On the one hand, as the halo adds to the gravitational pull, one might expect the shadow and the dragging to grow with the total mass.
On the other hand, the photons that delineate the shadow circulate close to the hole, and by analogy with Newton's shell theorem, the matter outside their orbits should not matter at all.
As shown below, the outcome lies between the two.
The halo slows the clocks of the region it surrounds, and as a result, it enlarges the shadow without changing its shape, although by less than its mass would suggest.

The above picture relies on the matter staying outside the photon orbits.
One may ask what happens when the spike reaches them, as photons then circulate inside the matter.
It turns out that the image changes qualitatively.
The shadow is no longer an enlarged Kerr shadow, and it can develop a cusp, from which a second photon ring branches off in the lensed image.
The contrast between these two regimes is the main point of the present paper.

The cusp in question has a history in the study of black hole shadows~\cite{agr-strong-lensing-shadow-review-03}.
Cuspy shadows were found for rotating non-Kerr black holes~\cite{agr-strong-lensing-shadow-20} and for Kerr black holes with Proca hair~\cite{agr-strong-lensing-shadow-19}, where they were attributed to a jump between different branches of fundamental photon orbits.
Subsequently, we illustrated in~\cite{agr-strong-lensing-shadow-35} by a toy model that a thin rotating shell of dark matter around a slowly rotating black hole suffices to produce a cusp.
There, the position of the cusp is determined by a Maxwell construction, in analogy with the phase transition of a thermodynamic system, and the orbits excluded from the edge of the shadow, referred to as metastable, are expected to leave a lensing pattern connected to the cusp.
As the thickness of the shell was taken to be zero, it remained to be seen how the above picture is realized by a continuous distribution of matter.
The metric employed here allows us to answer this question and to calculate the resultant image.

In this work, we investigate frame dragging and the image in both regimes by using the revised version of a rotating black hole metric proposed recently by some of us~\cite{agr-dark-matter-085}.
The metric is analytic, up to a single quadrature for the lapse, and separable.
It is this feature that makes most of the calculations below possible, from the proof that the shadow is uniformly enlarged to the location of the cusp and the tracing of millions of rays.
The metric in question has the following key properties.
\begin{itemize}
\item A centrally depleted DM spike.
In canonical perturbation theory, conservation of the orbital actions during adiabatic black hole growth accounts for the steepening of a collisionless cusp into a spike~\cite{agr-dark-matter-024,agr-dark-matter-059}.
The adopted profile incorporates this steepening and the depletion of bound orbits by capture close to the hole~\cite{agr-dark-matter-059,agr-dark-matter-087}.
\item Vanishing radial pressure at both boundaries.
Mechanical equilibrium at the vacuum interface requires zero radial stress, and in an isolated halo the radial pressure also tends to zero at infinity.
The spherical Einstein-cluster model of Cardoso {\it et al.}~\cite{agr-BH-spectroscopy-024} and the rotating model of Fernandes and Cardoso~\cite{agr-BH-spectroscopy-062} both set the radial pressure to zero throughout the halo.
Here the halo joins an exact Kerr cavity without a surface layer, and the field equations generally give nonzero radial pressure between the two boundaries.
For the adopted smooth profile, the tangential stresses also tend to zero at the inner edge and at infinity.
\item Geodesic separability.
The Hamilton-Jacobi equation separates for both massive particles and photons, furnishing a Carter constant~\cite{agr-bh-Kerr-03}.
One can therefore calculate the radial and polar motions separately, which offers desirable mathematical convenience.
\item Inertial normalization and finite charges at infinity.
Time is normalized to a distant inertial clock, and the $r^{-3}$ current-dipole falloff of the dragging rate gives a finite total angular momentum.
\item One radial quadrature for the prescribed halo.
The mass profile and Kerr matching data determine the lapse function by quadrature.
The adopted dragging coefficient follows algebraically.
\end{itemize}

First, $N$-body simulations of cold, collisionless DM indicate a central density cusp~\cite{agr-dark-matter-027,agr-dark-matter-028,agr-dark-matter-029}, which can steepen into a spike during the growth of a central black hole~\cite{agr-dark-matter-023,agr-dark-matter-024,agr-dark-matter-059}.
Gondolo and Silk~\cite{agr-dark-matter-024} obtained the spike by assuming that the growth time is long compared with the orbital periods of the DM particles.
In canonical perturbation theory, averaging over the fast orbital angles makes the actions $(J_r,L,L_z)$ invariant to leading adiabatic order, so that the initial distribution can be transported in action space~\cite{agr-dark-matter-024,agr-dark-matter-059}.
As the central mass grows, particles of given actions occupy more tightly bound orbits, and an initial cusp $\rho\propto r^{-\gamma}$ steepens to $\rho\propto r^{-\gamma_{\rm sp}}$ with $\gamma_{\rm sp}=(9-2\gamma)/(4-\gamma)$~\cite{agr-dark-matter-024}.
Moreover, capture restricts the available phase space.
The spike has a limiting inner radius of $4R_{\rm S}$ in the original Newtonian prescription~\cite{agr-dark-matter-024} and $2R_{\rm S}$ in the relativistic Schwarzschild calculation~\cite{agr-dark-matter-059}, where $R_{\rm S}$ is the Schwarzschild radius.
For Kerr, the capture boundary also depends on the orbital energy and orientation~\cite{agr-dark-matter-087,agr-EMRI-056}.
Stellar heating, mergers, and annihilation can soften the spike~\cite{agr-dark-matter-043,agr-dark-matter-044,agr-dark-matter-045}, and the surviving central concentration is relevant to indirect detection~\cite{agr-dark-matter-034,agr-dark-matter-025,agr-dark-matter-056}.

For ultralight bosonic DM~\cite{agr-dark-matter-condensate-03,agr-dark-matter-condensate-13}, a slowly growing black hole compresses the halo according to the quantum adiabatic theorem, which conserves the occupation numbers of the eigenmodes~\cite{agr-dark-matter-condensate-14}.
In the semiclassical regime, the occupation of many modes reproduces the compressed particle profile~\cite{agr-dark-matter-condensate-14}.
However, the absorption of low-angular-momentum modes depends on the boson mass, the black hole mass, and the time available, and the surviving modes can have appreciable central support~\cite{agr-dark-matter-condensate-14}.
Stationary scalar configurations likewise illustrate how the near-horizon distribution can depend on the nature of DM~\cite{agr-dark-matter-condensate-15,agr-dark-matter-condensate-16,agr-bh-superradiance-review-01,agr-bh-Kerr-hair-10}.
In the present collisionless halo model, we use the adiabatic spike slope as a guide and prescribe a smooth taper to a vacuum cavity at a chosen inner radius.

Second, the pressure conditions follow from how the halo is bounded.
At its inner edge, the stress normal to the junction must approach the vacuum value if the matching is to be free of a surface layer.
At the outer end, the halo is isolated, and the radial pressure must decay as the medium becomes dilute.
Smooth matching constrains the normal derivatives as well as the metric values, which gives a check on any prescribed density and pressure law.
For instance, in the $P=\omega\rho$ models of Nampalliwar {\it et al.}~\cite{agr-dark-matter-098}, the power-law spike has a finite density just outside its cutoff, so the case $\omega=1$ has finite pressure there.
In addition, some rotating halo metrics are obtained by applying the Newman-Janis algorithm to phenomenological static metrics~\cite{agr-dark-matter-094,agr-dark-matter-095,agr-dark-matter-096,agr-dark-matter-098,agr-dark-matter-090}.
As the algorithm can change the effective source~\cite{agr-Newman-Janis-06,agr-Newman-Janis-05,agr-Newman-Janis-11}, the radial stress and its boundary values need to be checked in the resulting rotating geometry.

As discussed in~\cite{agr-dark-matter-085}, hydrostatic balance links the density profile, the pressure law, and the assumption of isotropy even in spherical symmetry.
To be specific, at zero spin the conservation law is Eq.~\eqref{TOVaniso}, where the gravitational force term is balanced by a radial pressure gradient and a pressure anisotropy.
If $p_r=0$ throughout the matter, isotropy would also set the tangential pressure $p_t$ to zero, leaving $\rho_s f_{\ast}'=0$ for the density $\rho_s$ and squared lapse $f_{\ast}$.
The radial Einstein equation instead gives $f_{\ast}'/f_{\ast}=2m/[r(r-2m)]>0$ on the regular halo branch with enclosed mass $m>0$.
In an Einstein cluster~\cite{agr-dark-matter-088,agr-BH-spectroscopy-024}, the circular orbits give $p_r=0$, and conservation determines the positive $p_t$ that supports the matter.
One may also prescribe a nonzero radial equation of state, as Zhao and Pani~\cite{agr-BH-spectroscopy-068} do, and then solve for the tangential stress from hydrostatic balance.
With an isotropic equation of state, the density and isotropic pressure must instead satisfy the same balance equation together.
The distinction is also relevant when metric potentials are prescribed phenomenologically from rotation curves or fluid ansatzes~\cite{agr-qnm-geometric-optics-12,agr-metric-quintessence-01,agr-dark-matter-096}.
In particular, equating the two metric functions after importing a Newtonian rotation curve gives $p_r=-\rho$ and a source which can violate the weak energy condition near the horizon~\cite{agr-dark-matter-097,agr-Newman-Janis-12}.

The static Einstein cluster has been used to compute the response of a Hernquist halo~\cite{agr-dark-matter-021,agr-BH-spectroscopy-024} and of more general profiles in lensing and gravitational radiation~\cite{agr-EMRI-044,agr-dark-matter-070,agr-BH-spectroscopy-066,agr-BH-spectroscopy-060,agr-dark-matter-082,agr-BH-spectroscopy-067,agr-dark-matter-089,agr-dark-matter-090}.
Spiked profiles have been used to study axial ringing and the effect of radial pressure~\cite{agr-dark-matter-059,agr-EMRI-059,agr-dark-matter-074,agr-dark-matter-075}.
Other applications include ringdown waveforms~\cite{agr-dark-matter-073}, superradiance~\cite{agr-dark-matter-081}, accretion~\cite{agr-dark-matter-080}, quasinormal modes~\cite{agr-dark-matter-091}, and the distribution of DM around inspirals~\cite{agr-EMRI-060}.
Besides, the Einstein cluster can be realized by a non-minimally coupled vector field~\cite{agr-dark-matter-092}, and its energy conditions and sound speed have been examined in Ref.~\cite{agr-dark-matter-093}.
Radial stress can arise, for instance, in self-interacting, superfluid, or wave-like DM~\cite{agr-dark-matter-032}, and can affect the redshift and tidal response appreciably~\cite{agr-BH-spectroscopy-068,agr-BH-spectroscopy-069}.
In the present metric, we inherit the static cluster relation and prescribe a finite-spin geometry.
Its density, pressures, meridional shear, and azimuthal momentum density follow from the Einstein tensor.
In particular, $p_r$ generally develops at finite spin, and the field equations verify its vanishing at the two boundaries.

Third, separability is advantageous when both inclined orbits and black hole images are to be calculated in the same geometry.
It is a well-known challenge to obtain a rotating black hole with a prescribed source~\cite{agr-bh-Kerr-05,agr-bh-Kerr-06,agr-bh-Kerr-09,agr-bh-Kerr-07}, and one often resorts to the Newman-Janis algorithm~\cite{agr-Newman-Janis-01,agr-Newman-Janis-02} and its variants~\cite{agr-bh-Kerr-55,agr-bh-Kerr-57,agr-Newman-Janis-10}.
Parametrized deformations of Kerr~\cite{agr-bh-Kerr-11,agr-bh-Kerr-15,agr-bh-Kerr-16,agr-bh-Kerr-33} can also retain a Carter constant~\cite{agr-bh-Kerr-30,agr-bh-Kerr-40,agr-bh-Kerr-50} as a mathematical property of the test metric.
In the present case the polar potential keeps its Kerr form while the halo changes the radial motion.
For massive particles, the two first-order equations give the radial and polar frequencies by separate quadratures.
For photons, one finds the candidate critical orbits from double roots of a radial potential and tests whether they control capture by examining the radial interval accessible from infinity.
The same separation lets us locate the turning points and trace the escaping rays by quadrature, making it possible to compare shadows and lensed backgrounds across halo profiles and viewing inclinations.
The distinction between geodesics and waves is relevant here, since the corresponding separation of the minimally coupled scalar equation encounters an obstruction at second order in spin.

Fourth, one must identify the inertial frame in which distant rates and the total spin are defined.
In the construction of~\cite{agr-dark-matter-085}, the halo redshift fixes the conversion between the Kerr cavity time and the proper time at infinity.
For the extended profiles considered here, the original choice of dragging coefficient leaves a retrograde $r^{-2}$ contribution to the angular velocity, even after that time normalization.
The corresponding Komar angular momentum grows linearly in magnitude, and the azimuthal null-energy condition fails sufficiently far out.
By allowing the coefficient of $\partial_\phi$ in the radial square of the inverse metric to vary with $r$, we preserve the Kerr dipole profile of locally nonrotating observers at linear order in spin.
The adopted finite-spin extension cancels the offending term exactly, giving $g_{T\phi}\propto r^{-1}$ and a finite angular momentum in the frame at infinity.
The dragging prescription is a physical input to the rotating model.
For instance, Fernandes and Cardoso~\cite{agr-BH-spectroscopy-062} construct numerical solutions by requiring that the halo carry zero angular momentum.

Finally, the inherited lapse equation needs only one quadrature once the radial mass profile and the cavity edge have been specified.
One may therefore change the spike slope or the concentration of the halo while keeping the central mass and spin fixed.
The quadrature gives the clock redshift from the cavity to infinity, and the algebraic dragging coefficient then gives the current dipole in the same normalization.
In this way, the changes due to the enclosed mass, the redshift, and the angular momentum can be examined in the same spacetime.

Motivated by these properties, we study zero-angular-momentum observers (ZAMOs), the precession of a gyroscope held at rest, and the nodal precession of a slightly inclined circular orbit.
Gyroscope and orbital precessions have been measured in the Solar System~\cite{agr-obs-general-relativity-05,agr-obs-general-relativity-06,agr-obs-general-relativity-07}, and stellar orbits near Sgr~A* offer a prospect for probing frame dragging and the central mass distribution~\cite{agr-dark-matter-086,agr-bh-exp-40,agr-bh-exp-41,agr-bh-exp-42}.
For light propagation, the Event Horizon Telescope observations of Sgr~A* resolve emission on the horizon scale~\cite{agr-strong-lensing-EHT-L12}, and a DM concentration can in principle change the angular scale of the shadow and the lensing of the surrounding emission~\cite{agr-dark-matter-070,agr-strong-lensing-shadow-70}.
In practice, the measured size is compared with the one calculated from the mass that governs the stellar orbits~\cite{agr-strong-lensing-EHT-09}, and therefore the response of both measurements to the halo is needed.
We use the shadow boundary and the ray-traced image of a source sphere to assess these geometric effects, which complement the precession measurements.
Environmental effects are also relevant to extreme-mass-ratio inspirals~\cite{agr-EMRI-017,agr-EMRI-018,agr-EMRI-019,agr-EMRI-040,agr-EMRI-042,agr-EMRI-043,agr-EMRI-044,agr-EMRI-052,agr-BH-spectroscopy-030} and to black hole spectroscopy~\cite{agr-BH-spectroscopy-060,agr-dark-matter-082,agr-BH-spectroscopy-010,agr-BH-spectroscopy-014,agr-BH-spectroscopy-025}, which motivate studies of the same environments with gravitational-wave detectors~\cite{agr-LIGO-01,agr-LISA-01,agr-TianQin-01,agr-ET-01,agr-CE-01}.

Our main findings are as follows.
First, the asymptotic charges are $M_\infty=M_{\rm B}+M_{\rm H}$ and $J_\infty=aM_{\rm B}/\sqrt{\mathcal C}$, where $\mathcal C^{-1/2}$ is the redshift factor of the cavity.
At linear order in spin, the ZAMO angular velocity seen from infinity is the Kerr dipole of $J_\infty$ at every radius, no matter how the halo is distributed.
The matter of the halo lags behind these observers at a velocity that depends only on the enclosed angular momentum and the local compactness, and it never exceeds $\sqrt3J/r^2$.
This explains why the null, weak, and strong energy conditions are satisfied by the configurations considered here, and we show that they are lost only when a part of the halo is close to being trapped.
Meanwhile, supported gyroscopes and the nodal precession of orbits are sensitive to the enclosed mass and the redshift.
Moreover, at second order in spin, a residual flattening of the halo gives rise to a fractional nodal precession that decays as $r^{-1}$ and, therefore, eventually overtakes the $r^{-3/2}$ Lense-Thirring term.
For the images, we prove that the shadow is the Kerr shadow enlarged by $\sqrt{\mathcal C}$ when the visible photon orbits lie in the cavity and the halo furnishes no competing barrier.
We map both conditions over the halo parameters.
In this regime, the halo enters the shadow only through the integrated redshift.
However, the central mass is not known a priori, and we compare the shadow with the mass inferred from circular orbits.
It is shown that, as long as the halo holds no photon orbits, the shadow is smaller than that of a hole with the total mass and the same ratio of spin to mass.
Moreover, for the spikes considered here, it is already smaller than suggested by the orbits beyond about twenty gravitational radii.
In other words, an unnoticed halo makes the shadow look too small, although it enlarges the shadow at fixed central mass.
The situation is different when the photon orbits meet the matter.
Once the halo holds photon orbits of its own, it is found that the spin splits their threshold in proportion to the enclosed angular momentum.
Moreover, there is a finite window of halo masses in which the critical curve is set partly by the cavity and partly by the halo, with a cusp in between.
When the spike extends down to the retrograde light ring, we find that a cusp can also arise from two orbits in the matter, even when the same mass distribution in the absence of rotation holds no photon sphere in the halo.
The cusp is not merely a corner of the shadow.
By tracing the rays for the same spikes, we show that it is the point at which a second photon ring leaves the edge of the shadow and passes around its prograde side.
Meanwhile, the images of the background close to the retrograde edge spread out by more than an order of magnitude when compared with Kerr.
Neither feature is present when a spike of the same mass and shape stays outside the photon orbits, for which the photon rings adjacent to the shadow are spaced exactly as in Kerr.
The lensed background farther outside the shadow is also sensitive to the profile, being remapped by angles ranging from a fraction of a degree for an extended halo to tens of degrees for a compact spike.

The remainder of the paper is organized as follows.
In Sec.~\ref{sec:rotating}, we present the rotating metric, discuss its separability and asymptotic normalization, and calculate the angular momentum and effective stresses.
Sec.~\ref{sec:fd} is devoted to frame dragging.
In Sec.~\ref{sec:image}, we derive the critical curve seen at infinity and establish when it is a uniform dilation of the Kerr curve.
We then identify the halo photon spheres, their splitting by the spin, and the spin range in which the halo changes the shape of the shadow, and follow the escaping rays to a patterned source sphere.
The section ends with the images of the spikes that reach the photon orbits, where the cusp and the second ring are found together.
Further discussions and concluding remarks are given in the last section.
The appendices give the spherical relations, the algebra of the rotating construction and separability, and the stress and charge calculations.
They also give the ray-tracing scheme, the comparison with the Newman-Janis tetrad, an explicit redshift integral, and the energy conditions of a compact halo.
We use geometrized units $G=c=1$ and the signature $(-,+,+,+)$.

\section{The rotating metric}\label{sec:rotating}\label{sec:ec}\label{sec:seed}

The aim of this section is to surround a Kerr black hole by a halo in such a way that the orbits and the images can be calculated by simple quadratures, while the source remains physically sensible.
One might think that it suffices to replace the mass in the Kerr metric by the enclosed mass.
However, the resultant source would have a radial tension as large as its energy density, which does not describe DM particles on orbits.
Moreover, the halo slows the clocks of the region it surrounds, so that the rotation in the cavity and the rotation seen from afar must be matched with care.
As shown below, a seemingly innocuous choice of the dragging leads to a total angular momentum that grows without bound, no matter how light the halo is.

We employ the rotating metric proposed in~\cite{agr-dark-matter-085} with one modification to its dragging coefficient.
We use Boyer-Lindquist coordinates $(t,r,\theta,\phi)$ and denote the spin parameter by $a$.
The metric functions are written as
\bqn
\Sigma=r^2+a^2 \cos^2\theta,\quad
\Delta_f=r^2+a^2-f(r),\quad\Delta_B=r^2+a^2-B(r),\quad
H=r^2+a^2-a\mathcal Y \sin^2\theta .\label{new:defs}
\eqn
The line element is
\bqn
ds^2 &=& \Sigma\left(\frac{dr^2}{\Delta_B}+d\theta^2\right)
-\frac{\Sigma\Delta_f}{H^2}(dt-a \sin^2\theta\,d\phi)^2
+\frac{\Sigma \sin^2\theta}{H^2}((r^2+a^2)\,d\phi-\mathcal Y\,dt)^2 .\label{Mansatz}
\eqn
Here $f(r)$ and $B(r)$ are the radial functions inherited from Eq.~(6) of Ref.~\cite{agr-dark-matter-085}, with $m(r)$ the prescribed mass function and $q(r)$ the auxiliary lapse mass function.
We use the same combinations
\bqn
f(r)=2rq(r),\qquad B(r)=2rm(r),\qquad f_{\ast}=1-\frac{2q}{r},\qquad g_{\ast}=1-\frac{B}{r^2}. \label{qmassFunc}
\eqn
The modification consists in replacing the constant $a$ in the radial Killing sector by the function
\begin{align}
\mathcal Y(r)&=a\left[1+\frac{2M_{\rm B}r-f(r)}{r^2}\right]
=a\left[1+\frac{2(M_{\rm B}-q(r))}{r}\right]\nonumber\\
&=a\left(f_{\ast}(r)+\frac{2M_{\rm B}}r\right),\label{new:Y}
\end{align}
We determine this coefficient from the dragging rate below.
Inside the cavity, $m=q=M_{\rm B}$ and $\mathcal Y=a$, so that $H=\Sigma$ and $\Delta_f=\Delta_B=\Delta_K\equiv r^2-2M_{\rm B}r+a^2$.
Consequently, in the matching time $t$, we have
\bqn
g_{\mu\nu}\big|_{r\leq r_{\rm in}}=g^{\rm Kerr}_{\mu\nu}(M_{\rm B},a),\qquad
r_{\rm h}^\pm=M_{\rm B}\pm\sqrt{M_{\rm B}^2-a^2},\qquad J_{\rm H}=aM_{\rm B}.\label{ConFallBack}
\eqn
In these coordinates, the horizon generator has the Kerr angular velocity, and the horizon Komar angular momentum is $J_{\rm H}$.
The zero-spin limit gives the spherical Einstein cluster of Ref.~\cite{agr-dark-matter-085}, whose relations are collected in App.~\ref{app:construction}.

For the adiabatically motivated spike, we retain the mass profile of Ref.~\cite{agr-dark-matter-085},
\bqn
m(r) =
\begin{cases}
   M_\mathrm{B}, &  r \le r_{\rm in}, \\
   M_\mathrm{B}+M_\mathrm{H}\left(\frac{r}{r_\mathrm{SP}+r}\right)^{\alpha}\left(1-\frac{r_{\rm in}}{r}\right)^2, &  r > r_{\rm in},
\end{cases}
\label{massF_ansatz}
\eqn
Here $\alpha>0$ sets the intermediate slope, $r_{\rm SP}$ sets the transition to the outer profile, and $r_{\rm in}=r_{\mathrm{ISCO}}(a)$ gives Eq.~(54) of that work.
The quadratic factor in $1-r_{\rm in}/r$ is the prescribed taper used to model the depletion of orbits near the hole.
By differentiating Eq.~\eqref{massF_ansatz} and using $\rho_s=m'/(4\pi r^2)$, one finds, for $r>r_{\rm in}$,
\bqn
\rho_s(r) &=& \frac{M_\mathrm{H}}{4\pi r^3}
\left(\frac{r}{r+r_{\rm SP}}\right)^\alpha
\left(1-\frac{r_{\rm in}}{r}\right)
\left[\frac{\alpha r_{\rm SP}}{r+r_{\rm SP}}\left(1-\frac{r_{\rm in}}{r}\right)+\frac{2r_{\rm in}}{r}\right]. \label{rhoStaticSpike}
\eqn
Therefore, the density $\rho_s$ of the spherical limit vanishes at $r_{\rm in}$ and throughout the cavity.
In the intermediate region $r_{\rm in}\ll r\ll r_{\rm SP}$, one has
\bqn
\rho_s(r) &=& \frac{\alpha M_\mathrm{H}}{4\pi r_{\rm SP}^{\alpha}}\,r^{-(3-\alpha)}
\left[1+O\!\left(\frac{r_{\rm in}}{r}\right)+O\!\left(\frac{r}{r_{\rm SP}}\right)\right]. \label{rhoSpikeIntermediate}
\eqn
In particular, $\alpha=2$ reproduces the inner $r^{-1}$ slope of the Navarro-Frenk-White (NFW) cusp~\cite{agr-dark-matter-026,agr-dark-matter-027}, while $\alpha=2/3$ gives $\rho_s\propto r^{-7/3}$, the spike slope obtained from the adiabatic growth of a black hole in an initially $r^{-1}$ cusp~\cite{agr-dark-matter-024}.
On the other hand, for $r\gg\max(r_{\rm in},r_{\rm SP})$, the density falls as $\rho_s=\mathcal A/(4\pi r^4)+O(r^{-5})$ with
\bqn
\mathcal A=M_\mathrm{H}(\alpha r_{\rm SP}+2r_{\rm in}),\label{Acoef}
\eqn
which is the outer slope of the Hernquist profile~\cite{agr-dark-matter-021}.
The normalization is $4\pi\int_{r_{\rm in}}^\infty r^2\rho_s\,dr=M_{\rm H}$.

For the fiducial edge, we take the prograde Kerr innermost stable circular orbit (ISCO), which supplies a circular-orbit scale in the cavity.
For $0\leq a<M_{\rm B}$, this radius is~\cite{agr-bh-Kerr-58}
\bqn\label{defISCO}
r_{\mathrm{ISCO}} &=& M_\mathrm{B} \left[3 + Z_2 - \sqrt{(3 - Z_1)(3 + Z_1 + 2 Z_2)}\right],\qquad
Z_2 = \sqrt{3 \frac{a^2}{M_\mathrm{B}^2} + Z_1^2},\nb\\
Z_1 &=& 1 + \left(1 - \frac{a^2}{M_\mathrm{B}^2}\right)^{1/3}\left[\left(1 + \frac{a}{M_\mathrm{B}}\right)^{1/3}+\left(1 - \frac{a}{M_\mathrm{B}}\right)^{1/3}\right].
\eqn
We note that bound eccentric Schwarzschild orbits can have pericenters between $4M_{\rm B}$ and $6M_{\rm B}$, and the capture in Kerr depends on the energy, axial angular momentum, and Carter constant.
Therefore, a smaller edge may also be prescribed, as long as the junction remains timelike and the seed branch regular.
The branch of the lapse quadrature used below requires $r_{\rm in}>2M_{\rm B}$ and $r>2m(r)$ throughout the halo, which restricts the prograde ISCO choice to $a/M_{\rm B}<2\sqrt{2}/3$.

To compute $q(r)$, we use the relation between $q$ and $m$ inherited from Ref.~\cite{agr-dark-matter-085},
\bqn
q'=\frac{q-m}{r-2m},\qquad
r(r-2m)f' = 2(r-m)f-2mr^2 .\label{relfB}
\eqn
Here and below, a prime denotes differentiation with respect to $r$ unless the differentiation variable is written explicitly.
At $r_{\rm in}$ we have $q(r_{\rm in})=m(r_{\rm in})=M_{\rm B}$ in the matching time $t$.
It follows from Eq.~\eqref{relfB} that $(r-2q)'=1-2q'=(r-2q)/(r-2m)$.
By integrating this equation from $r_{\rm in}$, one recovers Eq.~(50) of Ref.~\cite{agr-dark-matter-085} with the same lower limit for the adopted ISCO edge,
\begin{align}
q(r)&=\frac12\left[r-(r_{\rm in}-2M_{\rm B})
\exp\!\left(\int_{r_{\rm in}}^r\frac{d\tilde r}{\tilde r-2m(\tilde r)}\right)\right].\label{seed:matchedq}
\end{align}
The vacuum branch has $q=m=M_{\rm B}$ throughout the cavity.
Alternatively, by integrating the difference between $(\ln f_{\ast})'$ and $(\ln g_{\ast})'$ from the same edge, we write the redshift explicitly as
\bqn
I(r)&=&\int_{r_{\rm in}}^r\frac{m'(s)}{s-2m(s)}\,ds,\qquad
f_{\ast}=g_{\ast} e^{2I},\qquad q=\frac r2(1-f_{\ast}),\qquad
\mathcal C=e^{2I(\infty)}=\lim_{r\to\infty}\frac{r-2q(r)}r.\label{BmassFuncFormal}
\eqn
Equations~\eqref{seed:matchedq} and~\eqref{BmassFuncFormal} give the same lapse by one radial quadrature, and the limit defining $\mathcal C$ is the one used in Ref.~\cite{agr-dark-matter-085}.
Since $m^\prime=0$ in the cavity, we set $I=0$ there, which continues the static functions as $f_{\ast}=g_{\ast}=1-2M_{\rm B}/r$.

Physically, the function $I(r)$ has a simple meaning.
Since $e^{I}=\sqrt{f_{\ast}/g_{\ast}}\geq1$, it measures how much faster, in terms of the cavity time $t$, a static clock at $r$ runs than it would in the vacuum continuation with the same radial geometry.
In other words, $e^{-I}$ is the additional redshift accumulated by a signal that climbs from the edge to $r$ through the halo.
Each shell contributes $dm/(r-2m)$ to $I$, namely, its mass weighted by the local depth of the potential.
In a weak field, $I(r)\simeq\int_{r_{\rm in}}^r m^\prime(s)\,ds/s$, which is the sum of the Newtonian potential increments $dm/s$ inside radius $r$.

We note that the mass excess in Eq.~\eqref{massF_ansatz} is quadratic in the distance $x=r-r_{\rm in}$ from the edge, while the density rises linearly.
To be specific, $m(r_{\rm in}+x)=M_{\rm B}+\beta x^2+O(x^3)$ with $\beta=(M_{\rm H}/r_{\rm in}^2)[r_{\rm in}/(r_{\rm in}+r_{\rm SP})]^\alpha$, so that $\rho_s(r_{\rm in}+x)=\beta x/(2\pi r_{\rm in}^2)+O(x^2)$.
Since continuity gives $q(r_{\rm in})=M_{\rm B}$, the successive powers of $x$ in Eq.~\eqref{relfB} yield
\bqn
q(r_{\rm in})=m(r_{\rm in})=M_{\rm B},\quad m'(r_{\rm in})=q'(r_{\rm in})=q''(r_{\rm in})=0,\quad
q(r_{\rm in}+x)=M_{\rm B}-\frac{\beta x^3}{3(r_{\rm in}-2M_{\rm B})}+O(x^4). \label{proSce1ISO}
\eqn
For positive integer $\alpha$, the integrand is rational, and therefore the quadrature in Eq.~\eqref{BmassFuncFormal} is elementary.
The case $\alpha=2$ is evaluated in App.~\ref{app:quadrature}.
In general, it is a single smooth one-dimensional integral.

For the inverse metric, we use the vectors $u=(r^2+a^2)\partial_t+\mathcal Y\partial_\phi$ and $w=a \sin^2\theta\,\partial_t+\partial_\phi$ along the Killing directions.
The one-forms
\bqn
\tilde u=\frac{dt-a \sin^2\theta\,d\phi}{H},\qquad \tilde w=\frac{(r^2+a^2)\,d\phi-\mathcal Y\,dt}{H}\label{dualforms}
\eqn
are dual to them, namely, $\tilde u(u)=\tilde w(w)=1$ and $\tilde u(w)=\tilde w(u)=0$, where one makes use of $H=(r^2+a^2)-a\mathcal Y \sin^2\theta$.
The two Killing squares in Eq.~\eqref{Mansatz} are $\Sigma(-\Delta_f\,\tilde u\otimes\tilde u+\sin^2\theta\,\tilde w\otimes\tilde w)$.
Using the dual frame and the diagonal $(r,\theta)$ block, one obtains
\bqn
\Sigma\, g^{\mu\nu}\partial_\mu\partial_\nu
=\Delta_B\,\partial_r^2+\partial_\theta^2-\frac{1}{\Delta_f}\left((r^2+a^2)\,\partial_t+\mathcal Y\,\partial_\phi\right)^2+\frac{1}{\sin^2\theta}\left(a \sin^2\theta\,\partial_t+\partial_\phi\right)^2 ,\label{new:inverse}
\eqn
The resulting form separates into a radial and a polar part after multiplication by $\Sigma=r^2+a^2 \cos^2\theta$, as in the separable structure of Carter~\cite{agr-bh-Kerr-03,agr-bh-Kerr-61} and Benenti and Francaviglia~\cite{agr-bh-Kerr-59}.
In particular, the polar sector is that of Kerr~\cite{agr-bh-Kerr-60}.
The inversion is elaborated in App.~\ref{app:construction}.
By expanding the two squares, the Killing-coordinate block is found to be
\begin{align}
g_{tt}&=\frac{\Sigma}{H^2}(-\Delta_f+\mathcal Y^2 \sin^2\theta),&
g_{t\phi}&=\frac{\Sigma \sin^2\theta}{H^2}\bigl[a\Delta_f-(r^2+a^2)\mathcal Y\bigr],\nonumber\\
g_{\phi\phi}&=\frac{\Sigma \sin^2\theta}{H^2}\bigl[(r^2+a^2)^2-a^2\Delta_f \sin^2\theta\bigr],\label{new:block}
\end{align}
with $g_{tt}g_{\phi\phi}-g_{t\phi}^2=-\Sigma^2\Delta_f \sin^2\theta/H^2$.
An orthonormal coframe can be read off from the four squares in Eq.~\eqref{Mansatz}.
By orienting the azimuthal vector toward increasing $\phi$, its dual frame is
\bqn
e_{\hat0}&=&\frac{(r^2+a^2)\partial_t+\mathcal Y\partial_\phi}{\sqrt{\Sigma\Delta_f}},\quad
e_{\hat1}=\sqrt{\frac{\Delta_B}{\Sigma}}\partial_r,\quad
e_{\hat2}=\frac{1}{\sqrt\Sigma}\partial_\theta,\quad
e_{\hat3}=\frac{a \sin\theta\,\partial_t+\frac{\partial_\phi}{\sin\theta}}{\sqrt\Sigma}.\label{new:tetrad}
\eqn

The relation to the previous rotating solution is explicit in Eq.~\eqref{new:block}.
In particular, with $\mathcal Y=a$ everywhere, one has $H=\Sigma$ and $\Delta_f=\Sigma+a^2 \sin^2\theta-f$, so that Eq.~\eqref{new:block} gives
\begin{align}
g_{tt}&=-1+\frac{f}{\Sigma},&
g_{t\phi}&=-\frac{af \sin^2\theta}{\Sigma},&
g_{\phi\phi}&=\sin^2\theta\left(r^2+a^2+\frac{a^2f \sin^2\theta}{\Sigma}\right).\label{rot:restricted}
\end{align}
Together with $g_{rr}=\Sigma/(r^2+a^2-B)$ and $g_{\theta\theta}=\Sigma$, these are precisely the components of Eq.~(6) of Ref.~\cite{agr-dark-matter-085} in the matching time $t$.
If, in addition, one sets $f_{\ast}=g_{\ast}$, Eq.~\eqref{Mansatz} reduces to the Kerr-Schild metric with a mass function~\cite{agr-Newman-Janis-12}, whose static limit has the radial tension $p_r=-\rho$.

Let us now consider the geodesic motion with $E=-p_t$, $L=p_\phi$, and rest mass $\mu$.
The Hamilton-Jacobi equation $g^{\mu\nu}\partial_\mu S\partial_\nu S=-\mu^2$ with $S=-Et+L\phi+S_r(r)+S_\theta(\theta)$ separates, because the mass term splits as $\mu^2\Sigma=\mu^2r^2+\mu^2a^2 \cos^2\theta$.
Indeed, by substituting into Eq.~\eqref{new:inverse}, one finds
\begin{align}
\frac{\bigl[(r^2+a^2)E-\mathcal Y L\bigr]^2}{\Delta_f}-\Delta_B (S_r')^2-\mu^2r^2
 &= (\partial_\theta S_\theta)^2+\left(\frac{L}{\sin\theta}-aE\sin\theta\right)^2+\mu^2a^2 \cos^2\theta=K .\label{rot:split}
\end{align}
Since the two sides depend on independent coordinates, each is equal to the same separation constant $K$.
By using Hamilton's equations $\Sigma\dot r=\Delta_B S_r'$ and $\Sigma\dot\theta=\partial_\theta S_\theta$, the separated potentials are
\bqn
\mathcal R&=&\bigl[(r^2+a^2)E-\mathcal Y L\bigr]^2-\Delta_f(K+\mu^2r^2),\qquad
\Theta=K-\mu^2a^2 \cos^2\theta-\left(\frac{L}{\sin\theta}-aE\sin\theta\right)^2,\label{new:pot}\\
\Sigma^2\dot r^2&=&\frac{\Delta_B}{\Delta_f}\mathcal R,\qquad
\Sigma^2\dot\theta^2=\Theta ,\label{new:radmotion}
\eqn
where $K$ is the Carter constant, and the dot denotes the affine derivative with $p^\mu=\dot x^\mu$.
The associated Killing tensor, the remaining first integrals, and the relation to the Johannsen~\cite{agr-bh-Kerr-30} and Papadopoulos-Kokkotas~\cite{agr-bh-Kerr-40} classes are derived in App.~\ref{app:separation}.
In particular, the polar potential $\Theta$ is exactly that of Kerr, so that the halo enters the motion only through the radial potential $\mathcal R$, the factor $\Delta_B/\Delta_f$, and the radial parts of the $t$ and $\phi$ equations.
We will make repeated use of this property below.

To define the charges and the frequencies measured at infinity, we first fix the normalization of the clock and of the azimuthal frame.
For the finite-mass profile in Eq.~\eqref{massF_ansatz}, one has $m=M_\infty+O(r^{-1})$ with $M_\infty=M_{\rm B}+M_{\rm H}$ and $m^\prime=O(r^{-2})$.
By splitting the quadrature at $r$, one obtains
\bqn
f_{\ast}=g_{\ast} e^{2I(\infty)}\exp\left[-2\int_r^\infty\frac{m^\prime(s)\,ds}{s-2m(s)}\right]
=\mathcal C\left[1-\frac{2M_\infty}{r}+O(r^{-2})\right],\label{Uasym}
\eqn
because the remaining integral is $O(r^{-2})$.
Since $m'\geq 0$ and $M_{\rm H}>0$, one has $\mathcal C>1$, and the inertial time at infinity is
\bqn
T=\sqrt{\mathcal C}\,t .\label{Tdef}
\eqn
The normalized components are $g_{TT}=g_{tt}/\mathcal C$ and $g_{T\phi}=g_{t\phi}/\sqrt{\mathcal C}$, and an angular rate $d\phi/dt$ is divided by $\sqrt{\mathcal C}$.
This environmental redshift also governs several observables of static clusters~\cite{agr-BH-spectroscopy-024,agr-BH-spectroscopy-068}.

For a zero-angular-momentum observer, $p_\phi=0$ gives the rate $\omega_T=-g_{T\phi}/g_{\phi\phi}$ relative to the asymptotic time.
A rigid change of azimuth $\phi\mapsto\phi-\Omega_0 T$ shifts this rate by the constant $-\Omega_0$.
We use the original azimuth with period $2\pi$, for which $\omega_T\to0$, and keep the same axial Killing vector when computing the angular momentum.
The rate of decay then determines whether the angular momentum of distant spheres converges.

\begin{figure}[!htbp]
\centering\includegraphics[width=0.76\linewidth]{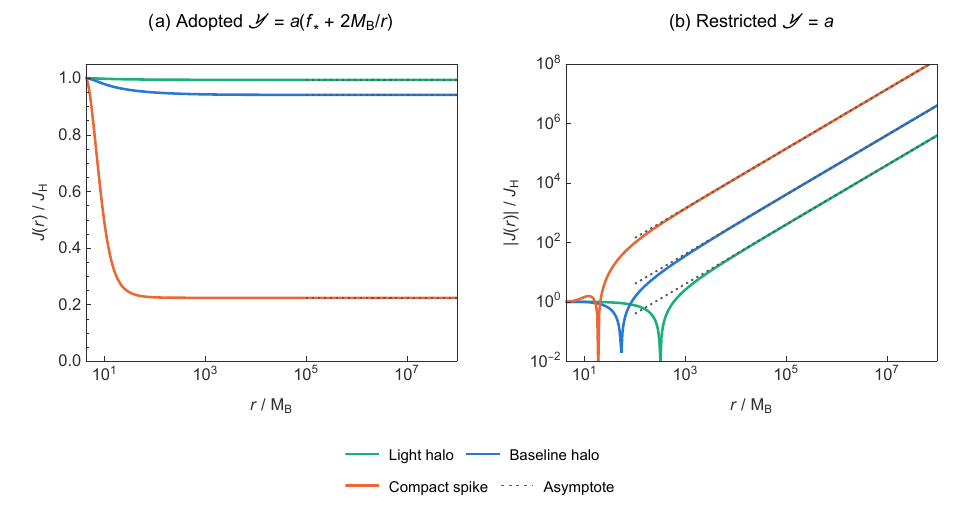}
\caption{Komar angular momentum enclosed by a coordinate sphere, at linear order in spin, for $a/M_{\rm B}=0.5$, $M_{\rm B}=1$ and the edge at the prograde ISCO.
The light and baseline halos have $(M_{\rm H},\alpha,r_{\rm SP})=(1,1/2,10^4)$ and $(10,1/2,10^4)$, and the compact spike has $(10,2/3,8)$.
(a) The dragging function in Eq.~\eqref{new:Y}: $J(r)=J_{\rm H}e^{-I(r)}$ decreases to $J_\infty=J_{\rm H}/\sqrt{\mathcal C}$ (dotted lines).
(b) The restricted continuation $\mathcal Y=a$, Eq.~\eqref{Jold}: the absolute value is shown, the cusps mark the sign change, and the dotted lines give the asymptote $|c_J|r/3$.}\label{fig:komar}
\end{figure}

To see why the radial dependence of $\mathcal Y$ matters, consider the far field of the choice $\mathcal Y=a$ of Ref.~\cite{agr-dark-matter-085}.
For the mass profile in Eq.~\eqref{massF_ansatz}, Eq.~\eqref{Uasym} gives $q=r(1-f_{\ast})/2=(1-\mathcal C)r/2+\mathcal C M_\infty+O(r^{-1})$ and $\Delta_f=\mathcal C r^2+O(r)$.
For the restricted continuation in Eq.~\eqref{rot:restricted}, the factor $f=2rq$ has a leading term $(1-\mathcal C)r^2$.
Since $\Sigma/r^2\to 1$, this term survives as a constant in $g_{t\phi}=-af \sin^2\theta/\Sigma$.
Therefore, Eq.~\eqref{new:block} yields
\bqn
g_{tt}\to-\mathcal C,\qquad g_{t\phi}\to a(\mathcal C-1)\sin^2\theta \label{oldfar}
\eqn
in the matching time.
By normalizing the time as in Eq.~\eqref{Tdef}, one has $g_{TT}\to-1$ while $g_{T\phi}\to c_J \sin^2\theta$, where
\bqn
c_J=\frac{a(\mathcal C-1)}{\sqrt{\mathcal C}}.\label{cJ}
\eqn
The invariant significance of this coefficient follows from the Komar angular momentum of a sphere, with the axial Killing vector oriented toward increasing $\phi$~\cite{agr-bh-thermodynamics-13}.
Since $g_{\phi\phi}\sim r^2 \sin^2\theta$, the original angular rate has the leading term $\omega_T=-c_J/r^2$.
The large-sphere Komar integral in Eq.~\eqref{new:komar} is dominated by the factor $r^4\sin^3\theta$ multiplying $\partial_r\omega_T$.
The leading $\omega_T$ is independent of $\theta$, and the factor $\int_0^\pi\sin^3\theta\,d\theta=4/3$ gives the term $-r^4\partial_r\omega_T/6$.
Therefore, $J(r)=-c_Jr/3+O(1)$ for the smooth tails used here.
In App.~\ref{app:charge}, we give the full surface integral and show that the associated momentum density falls as $r^{-3}$, which outlasts the diagonal stresses of our $r^{-4}$ seed and eventually violates the azimuthal null-energy inequality off the axis.
For a nonnegative halo density with $M_{\rm H}>0$, Eq.~\eqref{BmassFuncFormal} gives $\ln\mathcal C=2I(\infty)>0$, so that this divergence is present for any nonzero spin in the restricted continuation.
One may wonder whether the divergence can be removed by a different normalization.
First, a constant rescaling of $t$ multiplies both the lapse and the dragging rate in the Komar integral by the same factor.
Second, if one repeats the restricted construction with the boundary condition $f_{\ast}(\infty)=1$ instead, the cavity has $f_{\ast}=g_{\ast}/\mathcal C$, and the outer zero of $\Delta_B$ then has $\Delta_f=a^2(1-1/\mathcal C)\ne0$ for $a\ne0$, which is incompatible with a vacuum Kerr horizon.
Also, a monotone radial reparametrization $R^2=Z_r(r)$ of a Carter form with conformal factor $Z_r+a^2 \cos^2\theta$ only reparametrizes the radial arguments and leaves the Komar charge of each two-sphere unchanged.
Moreover, the leading magnetic Weyl component in the restricted far field is proportional to $c_J\cos\theta/r^3$, which is of the same radial order as the mass tidal field.
This asymptotic current is also reflected in the failure of the usual angular-momentum parity condition at spatial infinity~\cite{agr-bh-thermodynamics-14,agr-bh-thermodynamics-15}.
In panel (b) of Fig.~\ref{fig:komar}, we show the resultant budget at linear order in spin for three halos, obtained from Eq.~\eqref{Jold} of App.~\ref{app:charge}.
The angular momentum enclosed by a sphere starts at $J_{\rm H}$ at the edge and changes sign at $r=18.7$, $53.4$, and $319M_{\rm B}$ for the compact, baseline, and light halos, respectively.
Its magnitude then grows linearly with radius.
At nonzero spin, the $r^{-2}$ term therefore gives a divergent total angular momentum for every halo with $M_{\rm H}>0$, no matter how insignificant its mass is.

To select $\mathcal Y$, we look at the quantity it controls most directly, namely, the angular velocity of the locally nonrotating observers.
For an observer whose axial angular momentum vanishes, $p_\phi=g_{t\phi}u^t+g_{\phi\phi}u^\phi=0$ gives $u^\phi/u^t=-g_{t\phi}/g_{\phi\phi}$~\cite{agr-bh-Kerr-58}.
In the matching time, Eq.~\eqref{new:block} indicates
\bqn
\omega_t=-\frac{g_{t\phi}}{g_{\phi\phi}}=\frac{(r^2+a^2)\mathcal Y-a\Delta_f}{(r^2+a^2)^2-a^2\Delta_f \sin^2\theta}.\label{new:omega}
\eqn
As the common factor $\Sigma \sin^2\theta/H^2$ has canceled, $\omega_t$ depends on $\theta$ only through the last term of the denominator.
By writing $\Delta_f=r^2f_{\ast}+a^2$, one can rearrange the numerator as
\bqn
(r^2+a^2)\mathcal Y-a\Delta_f=r^2(\mathcal Y-af_{\ast})+a^2(\mathcal Y-a),\label{new:omeganum}
\eqn
and its denominator is $r^4+O(a^2)$.
Let us write $\mathcal Y=a\,y_1(r)+O(a^3)$ at fixed $m(r)$ and fixed $r_{\rm in}$, where the odd parity in $a$ is dictated by the reversal of the rotation axis.
Since the second term in Eq.~\eqref{new:omeganum} is then $O(a^3)$, one obtains
\bqn
\omega_t=\frac{a\,[y_1(r)-f_{\ast}(r)]}{r^2}+O(a^3).\label{new:omegalin}
\eqn
For Kerr$(M_{\rm B},a)$, $y_1=1$ and $f_{\ast}=1-2M_{\rm B}/r$, which gives the dipole rate $2aM_{\rm B}/r^3$.

Therefore, at linear order, the choice of $\mathcal Y$ is the choice of the radial profile of the dragging rate.
We require that the halo leave this profile unchanged in the matching time, namely,
\bqn
\omega_t=\frac{2J_{\rm H}}{r^3}+O(a^3)\qquad\text{for all }r,\label{new:dipolecond}
\eqn
which is the same condition as in the cavity.
Physically, Eq.~\eqref{new:dipolecond} states that the halo does not alter the radial profile of the gravitomagnetic field of the hole, measured in the cavity time.
It is the rotational counterpart of the static construction, in which the cavity geometry is continued in the matching time and the halo enters through the clock rate.
As a result, the halo redshifts the dragging rate uniformly when seen from infinity, as Eq.~\eqref{fd:zamolin} below makes explicit.
We note that other profiles correspond to other assumptions about the angular momentum carried by the halo, and one of them, a halo that carries no angular momentum, is compared below.
By making use of Eqs.~\eqref{new:omegalin} and~\eqref{new:dipolecond}, one finds that $y_1=f_{\ast}+2M_{\rm B}/r$ is fixed within Eq.~\eqref{new:inverse}.
However, the dipole condition leaves the higher odd powers of $a$ undetermined.
In the finite-spin model of Eq.~\eqref{new:Y}, we set those higher-order terms to zero, so that the coefficient is determined algebraically.

To see the effect at finite spin, we write the numerator of the dragging rate in terms of the original function $f$.
Since $r^2(\mathcal Y-a)=a(2M_{\rm B}r-f)$, one obtains
\begin{align}
(r^2+a^2)\mathcal Y-a\Delta_f
 &= af+r^2(\mathcal Y-a)+a^2(\mathcal Y-a)\nonumber\\
 &= 2J_{\rm H}r+a^2(\mathcal Y-a)
 = 2a\left[M_{\rm B}r+\frac{a^2(M_{\rm B}-q)}r\right].\label{new:cancel}
\end{align}
The correction cancels the entire $af$ term of the earlier metric at every spin.
Since $q=(1-\mathcal C)r/2+\mathcal C M_\infty+O(r^{-1})$, the residual $a^2(\mathcal Y-a)$ is $O(1)$ at fixed spin.
Moreover, $\mathcal Y=a\mathcal C+O(r^{-1})$ and $H=r^2+O(1)$, so that $\Sigma/H^2=r^{-2}+O(r^{-4})$.
Inserting these orders and $\Delta_f=\mathcal C(r^2-2M_\infty r)+O(1)$ into Eq.~\eqref{new:block} gives $g_{t\phi}=-2J_{\rm H} \sin^2\theta/r+O(r^{-2})$ and $g_{tt}=-\mathcal C+2\mathcal C M_\infty/r+O(r^{-2})$ in the matching time.
With the time normalization of Eq.~\eqref{Tdef}, the metric has the mass monopole and current dipole (App.~\ref{app:construction})
\bqn
g_{TT}&=&-1+\frac{2M_\infty}{r}+O(r^{-2}),\qquad
g_{T\phi}=-\frac{2J_\infty}{r} \sin^2\theta+O(r^{-2}),\qquad
J_\infty=\frac{J_{\rm H}}{\sqrt{\mathcal C}} ,\label{new:charges}
\eqn
with $g_{rr}=1+2M_\infty/r+O(r^{-2})$ and $g_{\phi\phi}=r^2 \sin^2\theta+O(1)$.
Since $g_{\phi\phi}=r^2 \sin^2\theta+O(1)$, the normalized rotation rate is $\omega_T=2J_\infty/r^3+O(r^{-4})$ at fixed spin.
For the smooth asymptotic expansion used here, $\partial_r\omega_T=-6J_\infty/r^4+O(r^{-5})$.
In Eq.~\eqref{new:komar}, the lapse in $T$ tends to one, while $g_{\phi\phi}^{3/2}\sqrt{g_{\theta\theta}/g_{rr}}=r^4\sin^3\theta[1+O(r^{-1})]$.
By integrating over the sphere, one obtains $J(r)=J_\infty+O(r^{-1})$, which identifies the dipole coefficient in Eq.~\eqref{new:charges} with the Komar charge.
In particular, under the constant time rescaling, $\partial_r\omega$ and the lapse acquire the same factor, so the integrand and the charge itself are invariant.

On the other hand, the shell-by-shell budget follows from the Komar integral derived in App.~\ref{app:charge}.
At first order, the derivative of $\omega_t$ is already $O(a)$, so that the remaining factors in the Komar integrand may be evaluated at $a=0$ for the same mass profile, giving $g_{\phi\phi}^{3/2}\sqrt{g_{\theta\theta}/g_{rr}}/N=r^4\sin^3\theta\sqrt{g_{\ast}/f_{\ast}}$ with $N=\sqrt{f_{\ast}}$.
By integrating over $\theta$, one finds the slow-rotation relation used by Hartle~\cite{agr-neutron-star-21},
\bqn
J(r)&=&-\frac{r^4}{6}\,j_0\,\omega_t'+O(a^3)
=J_{\rm H}\,j_0+O(a^3),\qquad
j_0=\sqrt{g_{\ast}/f_{\ast}}=e^{-I(r)}.\label{new:hartle}
\eqn
Since $j_0'=-j_0m'/(r-2m)$, differentiation gives $J'=-J_{\rm H}j_0m'/(r-2m)+O(a^3)$, and therefore each matter shell contributes angular momentum of the opposite sign to $J_{\rm H}$ at this order.
The integrated angular momentum outside the cavity is exactly $J_\infty-J_{\rm H}=J_{\rm H}(\mathcal C^{-1/2}-1)$.
Moreover, Eq.~\eqref{new:hartle} gives a second, equivalent statement of the dipole condition,
\bqn
J(r)\,e^{I(r)}=J(r)\sqrt{\frac{f_{\ast}}{g_{\ast}}}=J_{\rm H}+O(a^3),\label{new:Jredshift}
\eqn
In other words, the angular momentum on each sphere, weighted by the redshift accumulated between the edge and that sphere, is the same at every radius.
To be specific, at this order each shell contributes $dJ=-J\,dm/(r-2m)$, with the same weight $dm/(r-2m)$ that determines its contribution to the redshift.
The resultant budget is shown in panel (a) of Fig.~\ref{fig:komar}, which falls monotonically from $J_{\rm H}$ to $J_\infty$, with $J_\infty/J_{\rm H}=0.994$, $0.941$, and $0.224$ for the light, baseline, and compact halos, respectively.

We note that the halo angular momentum is not fixed by the static seed, and other assumptions are possible.
For instance, Fernandes and Cardoso~\cite{agr-BH-spectroscopy-062} require $T^t{}_{\phi}=0$, so that the matter co-rotates with the locally nonrotating frames and carries no angular momentum, and obtain $J_\infty=J_{\rm H}$ from a numerical solution.
In the present family, the corresponding linear-spin dragging function follows from setting $J(r)=J_{\rm H}$ in Eq.~\eqref{new:hartle}, which requires a further quadrature and is given in App.~\ref{app:charge}.
Physically, the two choices describe a halo whose shells carry no angular momentum and one whose shells carry the angular momentum fixed by Eq.~\eqref{new:Jredshift}.
We adopt Eq.~\eqref{new:Y} because the identity in Eq.~\eqref{new:cancel} ensures finite angular momentum at every spin, and the coefficient requires no further integration.

Let us now turn to the junction, where the vacuum and the halo meet on the timelike surface $r=r_{\rm in}$ with $g_{ri}=0$ for every tangential index $i$.
As the radial mass function changes by $O(x^2)$ and the lapse changes from its Kerr value by $O(x^3)$, one has $\Delta_B-\Delta_K=O(x^2)$ and $\Delta_f-\Delta_K=O(x^3)$.
Moreover, Eq.~\eqref{proSce1ISO} gives $\mathcal Y-a=O(x^3)$ at $r=r_{\rm in}+x$, so that both the value and the radial derivative of every tangential metric component agree with Kerr at $r_{\rm in}$.
By using the common outward normal $n=\sqrt{\Delta_B/\Sigma}\,\partial_r$ and tangential coordinates $y^i=(t,\theta,\phi)$, the junction quantities~\cite{agr-collapse-thin-shell-03} are
\bqn
h_{ij}=g_{ij},\qquad K_{ij}=\tfrac12\sqrt{\Delta_B/\Sigma}\,\partial_r g_{ij},\qquad
8\pi S_{ij}=h_{ij}[K]-[K_{ij}]=0. \label{junctionCurvatureJump}
\eqn
Here, $[Q]$ denotes the exterior limit minus the interior limit using the same normal, and the continuity of both fundamental forms makes the surface stress tensor vanish.
The one-sided bulk Einstein tensor also tends to zero, since the tangential metric components agree through second radial order, and $g_{rr}$ enters the curvature only through its first radial derivative.
In particular, the radial pressure retains the definition of Ref.~\cite{agr-dark-matter-085}, namely, the stress $T_{\mu\nu}n^\mu n^\nu$ along the unit radial vector $n=e_{\hat1}$.
The normal projection of the Einstein equation on a timelike surface of constant $r$ gives
\begin{align}
8\pi p_r=\tfrac12\bigl(K^2-K_{ij}K^{ij}-{}^{(3)}R[h]\bigr),\label{rot:normalstress}
\end{align}
where $\,{}^{(3)}R[h]$ is the intrinsic scalar curvature of the induced metric and $K=h^{ij}K_{ij}$.
At the inner edge, both $h_{ij}$ and $K_{ij}$ match their Kerr values, so the expression on the halo side equals the vacuum value, zero.
At the outer end, the smooth finite-mass tail of Eq.~\eqref{massF_ansatz} gives, by Eq.~\eqref{new:asymT},
\begin{align}
8\pi r^4 p_r(r,\theta)=a^2(\mathcal C-1)\bigl(-5+2/\mathcal C+10\cos^2\theta\bigr)+o(1).\label{rot:pressuretail}
\end{align}
It follows that $\lim_{r\downarrow r_{\rm in}}p_r(r,\theta)=\lim_{r\to\infty}p_r(r,\theta)=0$, as required at the two boundaries.
For $a\ne0$ and $\mathcal C>1$, the leading equatorial coefficient is nonzero, so the rotating halo has radial pressure even though the static seed has $p_r=0$ everywhere.
For the configurations considered below, we find $H>0$, $\Delta_f,\Delta_B>0$, and $(r^2+a^2)^2-a^2\Delta_f \sin^2\theta>0$ throughout the halo, in accordance with the sufficient condition in Eq.~\eqref{ec:reg} below.
Therefore, the metric is nondegenerate and Lorentzian, with spacelike azimuthal circles off the axis, and $g_{\phi\phi}/(\Sigma \sin^2\theta)\to1$ establishes the elementary flatness on the axis.

For the rotating geometry, we infer the effective stress tensor from $8\pi T_{\mu\nu}=G_{\mu\nu}$, whose conservation is ensured by the contracted Bianchi identity.
Since the spacetime is block diagonal between $(t,\phi)$ and $(r,\theta)$, the frame components of the stress tensor have six independent entries,
\bqn
T_{\hat a\hat b}=\begin{pmatrix}
\rho&0&0&h\\0&p_r&k&0\\0&k&p_\theta&0\\h&0&0&p_\phi
\end{pmatrix},\qquad h=T_{\hat0\hat3},\quad k=T_{\hat1\hat2}.\label{Tab}
\eqn
The explicit expressions for all six entries in terms of $m$, $m'$, and $f_{\ast}$ are given in App.~\ref{app:tensor}, including the meridional shear $k$, which vanishes on the equator.
These expressions reproduce Eq.~\eqref{asymRho} at $a=0$ and vanish in the cavity.
By raising the first tetrad index, the time-azimuthal block becomes $\bigl(\begin{smallmatrix}-\rho&-h\\h&p_\phi\end{smallmatrix}\bigr)$.
Its eigenvalue discriminant is $(\rho+p_\phi)^2-4h^2$, whereas the meridional block is a real symmetric pressure matrix.
In the halo, the condition $X=\rho+p_\phi>2|h|$ selects the Hawking-Ellis type-I branch~\cite{book-cosmology-Hawking}, with timelike eigenvalue $-\epsilon$ and principal pressures
\bqn
d&=&\sqrt{X^2-4h^2},\qquad \epsilon=(\rho-p_\phi+d)/2,\qquad
p_{\phi *}=(-\rho+p_\phi+d)/2,\label{rhoPrincipal}\\
p_\pm&=&\tfrac12\left(p_r+p_\theta\pm\sqrt{(p_r-p_\theta)^2+4k^2}\right),\qquad v=-\frac{2h}{X+d}.\label{new:principal}
\eqn
As the timelike matter eigenvector is $(e_{\hat0}+v e_{\hat3})/\sqrt{1-v^2}$, $v$ is the azimuthal velocity of the matter relative to the frame in Eq.~\eqref{new:tetrad}.
Physically, the azimuthal boost removes $h$ in the matter rest frame, and a rotation in the meridional plane yields the other two principal pressures.
While the source is anisotropic already in the static limit, where $p_r=0\neq p_t$, at finite spin the three principal pressures differ and the meridional shear is nonzero.
In particular, when the shear is present, $p_r$ in Eq.~\eqref{rot:normalstress} is the radial normal stress, whereas the meridional principal pressures are $p_\pm$.

For any rest-frame null vector $k^{\hat a}=(1,\boldsymbol n)$ with $|\boldsymbol n|=1$, the contraction $T_{\hat a\hat b}k^{\hat a}k^{\hat b}=\epsilon+\sum_i p_i n_i^2$ attains its minimum at the smallest principal pressure.
Therefore, the energy conditions are tested by~\cite{agr-bh-exp-39,book-cosmology-Hawking}
\bqn
N&=&\min_i(\epsilon+p_i),\qquad W=\min(\epsilon,N),\nonumber\\
S_{\rm e}&=&\min(N,\epsilon+\textstyle\sum_i p_i),\qquad D_{\rm e}=\min_i(\epsilon-|p_i|), \label{energy_conditions}
\eqn
with $p_i\in\{p_-,p_+,p_{\phi*}\}$.
To be specific, nonnegative $N,W,S_{\rm e},D_{\rm e}$ correspond to the null, weak, strong, and dominant energy conditions, where the type-I test is evaluated before taking these minima.

\begin{table}[tb]
\centering
\begin{tabular}{lrrrrrr}
\toprule
$(a,\alpha,r_{\rm SP})$ & $\mathcal C$ & $J_\infty$ & $r_{\rm az}^{\rm old}$ & $\min N/\epsilon$ & $\min D_{\rm e}/\epsilon$ & $\max |v|$\\
\midrule
$(0.5,2/3,8)$       &19.91164 &0.11205 &69.07              &0.9175 &0.5056 &0.133\\
$(0.5,2,8)$         &4.02382  &0.24926 &313.1              &0.9931 &0.7374 &0.133\\
$(0.5,1/2,10^4)$    &1.12867  &0.47064 &$8.121\,10^5$     &0.9990 &0.7374 &0.133\\
$(0.9,1/2,10^4)$    &1.23815  &0.80883 &$2.447\,10^5$     &0.9831 &$-4.153$ &0.356\\
$(0.5,2/3,10^5)$    &1.01192  &0.49705 &$1.123\,10^8$     &0.9994 &0.7374 &0.133\\
\bottomrule
\end{tabular}
\caption{Finite-spin results for the profile in Eq.~\eqref{massF_ansatz}, with $M_{\rm B}=1$ and $M_{\rm H}=10$.
Only the column $r_{\rm az}^{\rm old}$ refers to the restricted continuation $\mathcal Y=a$ and records the equatorial zero of $\rho+p_\phi-2|h|$.
The remaining stress and velocity columns refer to Eq.~\eqref{new:Y}.
Lengths are measured in $M_{\rm B}$ and angular momenta in $M_{\rm B}^2$.}\label{tab:audit}
\end{table}

\begin{figure}[!htbp]
\centering\includegraphics[width=0.80\linewidth]{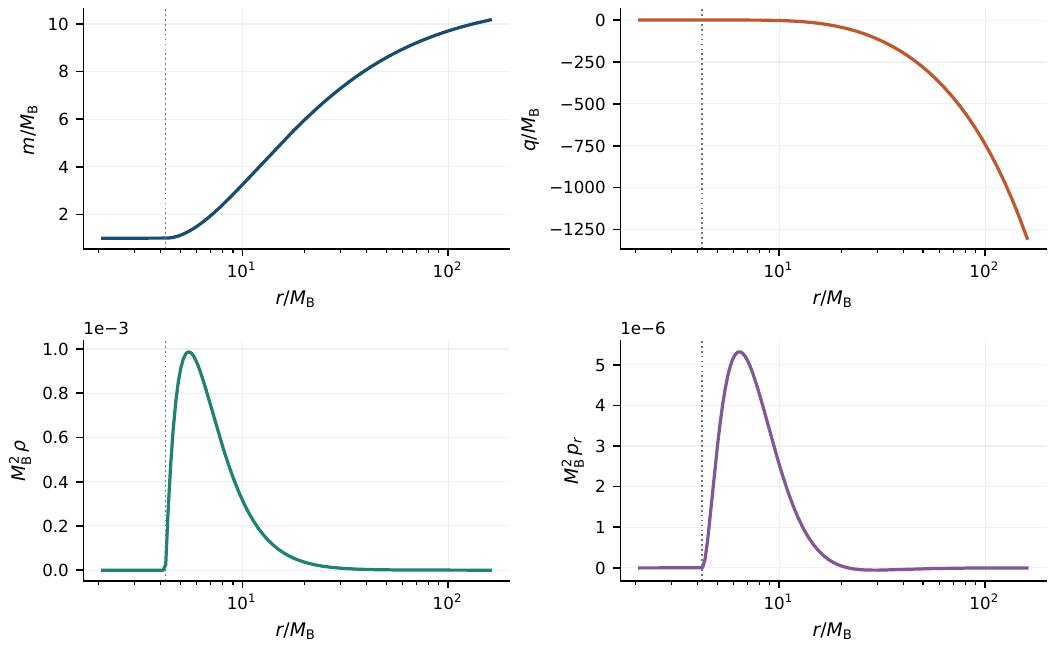}
\caption{Enclosed mass, lapse mass function $q$, frame energy density and radial normal stress for the metric in Eq.~\eqref{Mansatz} at $M_{\rm B}=1$, $a=1/2$, $M_{\rm H}=10$, $\alpha=2/3$, $r_{\rm SP}=8$ and $\cos\theta=1/2$.
The vertical dotted line gives the edge $r_{\rm in}=4.2330$.
The density and stress are evaluated from Eq.~\eqref{new:stress}.}\label{illusDKModel01}
\end{figure}

\begin{figure}[!htbp]
\centering\includegraphics[width=0.80\linewidth]{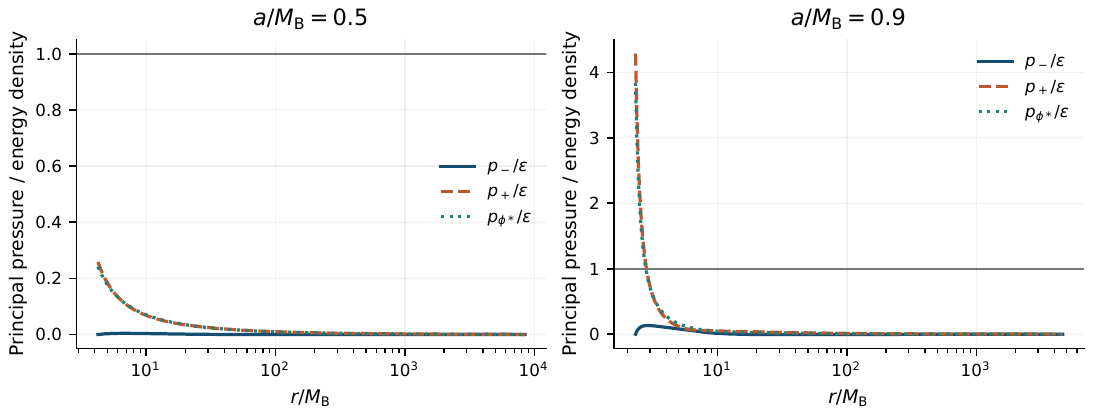}
\caption{Meridional and azimuthal principal pressures of the metric in Eq.~\eqref{Mansatz}, divided by the rest energy density, for the baseline halo of Tab.~\ref{tab:audit} at $\cos\theta=1/2$.
The panels show $a/M_{\rm B}=0.5$ and $0.9$.
The horizontal line marks $p_i/\epsilon=1$, the upper threshold of the dominant energy condition.}\label{fig:EnergyCondition}
\end{figure}

In Tab.~\ref{tab:audit}, we summarize five representative configurations, and Fig.~\ref{illusDKModel01} illustrates the transition from the Kerr cavity to a compact spike.
For each case, we sampled 130 radii and 13 angles.
The radial grid comprises 29 values $r_{\rm in}(1+\delta)$ with $\delta$ logarithmically spaced from $10^{-5}$ to $0.6$, followed by 101 logarithmically spaced radii from $1.65r_{\rm in}$ to $10^8M_{\rm B}$, and the angles have $\cos\theta=0,0.1,\ldots,0.9,0.95,0.985,0.999$.
It is found that $\epsilon>0$, $X>2|h|$, $N>0$, $W>0$, and $S_{\rm e}>0$ at every one of the 8,450 matter points, while the vacuum saturates the inequalities.
Moreover, the shear is small, with sampled maxima of $|k|/\rho$ of $5.22\%$ for the first row and $0.191\%$ for the third, and the matter moves slowly relative to the frame in Eq.~\eqref{new:tetrad}, $|v|\le0.133$ for $a/M_{\rm B}=0.5$.
However, in the rapid-spin case, the dominant energy condition fails near the inner edge, where a principal pressure exceeds the rest energy density (Fig.~\ref{fig:EnergyCondition}).
At $r=2.322M_{\rm B}$ and $\cos\theta=1/2$, the largest meridional pressure divided by $\epsilon$ is $4.268$, compared with $2.791$ for the restricted continuation, so that this violation is not introduced by Eq.~\eqref{new:Y}, although it is strengthened by the latter.
This is consistent with the existing findings, as a similar dominant-energy violation near the hole was found for anisotropic environments in Ref.~\cite{agr-BH-spectroscopy-068}.

These results can be understood analytically at linear order in spin, which also shows how far they extend beyond the sampled configurations.
To be specific, the angular momentum of a shell is given by its inertia multiplied by the velocity $v_Z$ of the matter relative to the ZAMOs, which the momentum constraint expresses as (App.~\ref{app:compact})
\bqn
J'=\frac{8\pi}{3}\,\frac{r^3(\rho_s+p_t)}{\sqrt{g_{\ast}}}\,\frac{v_Z}{\sin\theta}+O(a^3).\label{ec:shell}
\eqn
On the one hand, Eq.~\eqref{asymRho} gives $\rho_s+p_t=(1+3g_{\ast})\rho_s/(4g_{\ast})$ for the static seed.
On the other hand, the dipole condition gives $J'=-Jm'/(r-2m)$, which is also proportional to the density.
Therefore, the density drops out, and one finds
\bqn
v_Z=-\frac{6\sqrt{g_{\ast}}}{1+3g_{\ast}}\,\frac{J(r)\,\sin\theta}{r^2}+O(a^3),\qquad |v_Z|\leq\frac{\sqrt3\,J(r)\,\sin\theta}{r^2} .\label{ec:vz}
\eqn
The bound follows because $\sqrt{g_{\ast}}/(1+3g_{\ast})$ has the maximum $1/(2\sqrt3)$, attained at $g_{\ast}=1/3$, namely, where $r=3m(r)$.
Physically, the matter lags behind the local inertial frames, and its velocity is governed by the enclosed angular momentum, no matter how dense or how compact the halo is.
The condition $X>2|h|$ for the existence of a rest frame, evaluated in the frame of the ZAMOs, reads $2|v_Z|<1$ at this order.
Since $J\leq aM_{\rm B}$ and $r>2M_{\rm B}$ in the halo, $2|v_Z|$ is smaller than $(\sqrt3/2)\,a/M_{\rm B}$, and the condition is satisfied everywhere for any mass profile with $m'\geq0$ and $r>2m$.
Moreover, as $p_r$ vanishes and $p_t$ is positive in the seed, the null, weak, and strong conditions hold at this order as well, so that any violation must originate from the terms quadratic in the spin.
It is interesting to note that the upper bound of $2|v_Z|$ on the equator, namely, $2\sqrt3J/r^2$, is the same combination that splits the photon orbits of the halo in Eq.~\eqref{img:3mspin}.

\begin{figure}[!htbp]
\centering\includegraphics[width=0.76\linewidth]{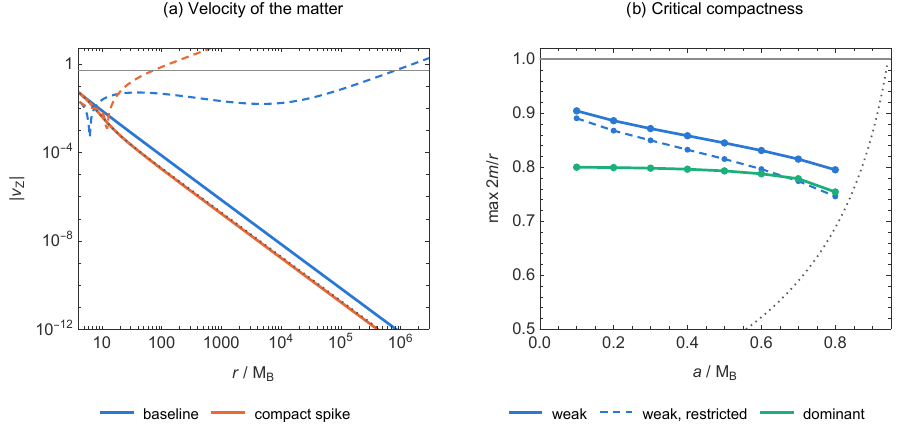}
\caption{Motion and energy conditions of the halo matter.
(a) Velocity relative to the ZAMOs on the equator at linear order in spin, for $a/M_{\rm B}=0.5$ and the baseline and compact halos.
The solid curves are Eq.~\eqref{ec:vz}, the dashed curves are Eq.~\eqref{ec:vzold} for the restricted continuation $\mathcal Y=a$, and the dotted curve, nearly on top of the solid one, is the bound $\sqrt3J/r^2$ for the compact spike.
The source has no rest frame above the horizontal line $|v_Z|=1/2$.
(b) Largest compactness $\max2m/r$ up to which the weak and the dominant energy conditions hold, for $\alpha=1/2$, $r_{\rm SP}=10^4M_{\rm B}$ and $r_{\rm in}=r_{\rm ISCO}(a)$.
The dashed curve refers to the restricted continuation inside $r_{\rm SP}/10$, the dotted curve is the value $2M_{\rm B}/r_{\rm in}$ at the edge, and the horizontal line is the limit $r=2m$.}\label{fig:compactenergy}
\end{figure}

The velocity $v$ in Tab.~\ref{tab:audit} refers to the frame in Eq.~\eqref{new:tetrad}, which itself moves with the velocity $a \sin\theta\,\sqrt{f_{\ast}}/r$ relative to the ZAMOs at linear order.
As a result, one has $v=v_Z-a \sin\theta\,\sqrt{f_{\ast}}/r$, which at the inner edge simplifies to
\bqn
v(r_{\rm in})=-\frac{2a \sin\theta}{2r_{\rm in}-3M_{\rm B}}\sqrt{1-\frac{2M_{\rm B}}{r_{\rm in}}}+O(a^3).\label{ec:vedge}
\eqn
For $a/M_{\rm B}=0.5$, it gives $|v|=0.133$ on the equator, in agreement with the last column of Tab.~\ref{tab:audit}.
In other words, the largest velocity occurs at the edge and is the same for the four halos with this spin.
On the contrary, the matter of the restricted continuation must also support the momentum flux in Eq.~\eqref{new:oldflux}, whose size is unrelated to the local density.
Its velocity, shown by the dashed curves in panel (a) of Fig.~\ref{fig:compactenergy}, therefore eventually increases with the radius until $2|v_Z|$ reaches unity, where the source ceases to have a rest frame.

The dominant energy condition, on the other hand, is mostly decided by the static seed, where
\bqn
\frac{p_t}{\rho_s}=\frac{m}{2(r-2m)}\leq1\quad\Longleftrightarrow\quad r\geq\frac52\,m(r).\label{ec:dec}
\eqn
At $r=3m$, where the circular orbits become null, this ratio equals one half.
Therefore, a cluster of massive particles on circular orbits~\cite{agr-dark-matter-088} satisfies $p_t/\rho_s<1/2$, and a shell of orbiting massless particles~\cite{agr-dark-matter-105} saturates the inequality.
The compact spike is close to this limit, as shown by $\min D_{\rm e}/\epsilon=0.5056$ in Tab.~\ref{tab:audit}, compared with $0.5072$ for its static seed.
For a halo that holds photon orbits of its own, the seed does not admit timelike circular orbits in the region $r<3m$ between them.
There, the source should be viewed as an effective fluid rather than a cluster of orbiting particles, although it satisfies the dominant condition down to $r=5m/2$.
Moreover, the prograde ISCO moves inside $3M_{\rm B}$ for $a/M_{\rm B}>0.782$ and inside $5M_{\rm B}/2$ for $a/M_{\rm B}>0.872$.
This explains the violation in the fourth row of Tab.~\ref{tab:audit}, which is present already in the static seed, with $p_t/\rho_s=1.558$ at $r_{\rm in}=2.321M_{\rm B}$, and is strengthened by the rotation.

At finite spin, one must also ensure that the metric itself remains regular.
By making use of $r>2M_{\rm B}$, it is straightforward to show that both $H$ and $[(r^2+a^2)^2-a^2\Delta_f \sin^2\theta]/r^2$ are larger than $r^2-a^2f_{\ast}$ in the halo.
Therefore, a sufficient condition for a regular metric without closed azimuthal timelike curves is
\bqn
|a|<b_{\min},\qquad b_{\min}\equiv\min_{r\geq r_{\rm in}}\frac{r}{\sqrt{f_{\ast}(r)}} .\label{ec:reg}
\eqn
Here, $r/\sqrt{f_{\ast}}$ is the critical impact parameter of the static seed in the cavity time, namely, $b_{\rm c}/\sqrt{\mathcal C}$ in terms of Eq.~\eqref{img:bc} below.
For the halos of Tab.~\ref{tab:audit}, the light halo, and the supercritical spike of Sec.~\ref{sec:image}, $b_{\min}$ is between $5.13M_{\rm B}$ and $5.83M_{\rm B}$, and the condition is satisfied by a wide margin.
It becomes restrictive only when $r$ is close to $2m$ somewhere in the halo, since the accumulated redshift $e^{I}$, and with it $f_{\ast}$ further out, then grows rapidly.

To find out what happens in such an extreme case, we increase $M_{\rm H}$ at $\alpha=1/2$ and $r_{\rm SP}=10^4M_{\rm B}$ until the energy conditions fail one after another.
The resultant critical values of the compactness $\max2m/r$ are shown in panel (b) of Fig.~\ref{fig:compactenergy} and collected in Tab.~\ref{tab:compact} of App.~\ref{app:compact}.
The dominant condition is lost first, at a compactness close to the static value $4/5$ of Eq.~\eqref{ec:dec} for slow rotation.
It is followed by the weak condition at a compactness between $0.90$ and $0.80$ for $a/M_{\rm B}=0.1$ to $0.8$.
In this case, it is the energy density itself that vanishes, and it does so next to the rotation axis, whereas the strong and null conditions and, eventually, the regularity of the metric are lost at slightly larger masses.
The reason is that the rotation of the geometry gives rise to a negative contribution to the energy density, which is proportional to $a^2f_{\ast}/r^2$ and must be compensated by the local density of the seed.
As shown in App.~\ref{app:compact}, for an extended halo, the outcome is governed by the ratio $a/b_{\min}$ rather than by $a/M_{\rm B}$.
Indeed, the density vanishes at $a/b_{\min}=0.355$ to $0.375$ for all the spins considered, although the corresponding halo mass varies by more than a factor of two.
In comparison, this ratio is $0.086$ for the four halos of Tab.~\ref{tab:audit} with $a/M_{\rm B}=0.5$, and it is $0.174$ for the rapid-spin case.
For the family of the compact spike with $a/M_{\rm B}=0.5$, the outer tail is reached before the redshift stops growing, and the null condition fails first at $M_{\rm H}=13.15M_{\rm B}$, where the compactness is $0.82$, in agreement with Eq.~\eqref{new:sharptail}.
This mass is above the range in which the halo and the cavity share the control of the shadow in Sec.~\ref{sec:image}.
In other words, the null, weak, and strong energy conditions are robust as long as the halo is not close to being trapped, and the configurations of this paper are within the allowed range.
Besides, for the restricted continuation, the weak condition is already violated at $a/b_{\min}\simeq0.2$ in the inner part of the extended halo, irrespective of the violation at large radius discussed above.

The sampled results are also complemented by an analytic statement at large radius.
Although the dragging function in Eq.~\eqref{new:Y} removes the $r^{-3}$ momentum flux of the restricted continuation, there remains at order $r^{-4}$ a spin-squared stress proportional to
\bqn
d_2\equiv a^2(\mathcal C-1),\label{d2def}
\eqn
which is derived in App.~\ref{app:tail}.
For the profile in Eq.~\eqref{massF_ansatz}, it competes with the static density coefficient $\mathcal A$ of Eq.~\eqref{Acoef}, and $2\mathcal A>11d_2$ is a sufficient condition for a strictly positive leading null-energy margin uniformly in $\theta$.
The sharp condition is given by Eq.~\eqref{new:sharptail}.
All rows of Tab.~\ref{tab:audit} satisfy it, including the most compact example with $2\mathcal A/M_{\rm B}^2=276.0$ and $11d_2/M_{\rm B}^2=52.0$.
Intuitively, in a weakly redshifting, extended halo, $\mathcal A$ grows with $M_{\rm H}r_{\rm SP}$ while $d_2=a^2(\mathcal C-1)$ is small.
On the contrary, for a differentiably asymptotic seed with $\rho_s=o(r^{-4})$, $a\ne0$, and $\mathcal C>1$, the equatorial radial null contraction eventually becomes negative in this finite-spin model, as shown in App.~\ref{app:tail}.

\begin{figure}[!htbp]
\centering\includegraphics[width=0.80\linewidth]{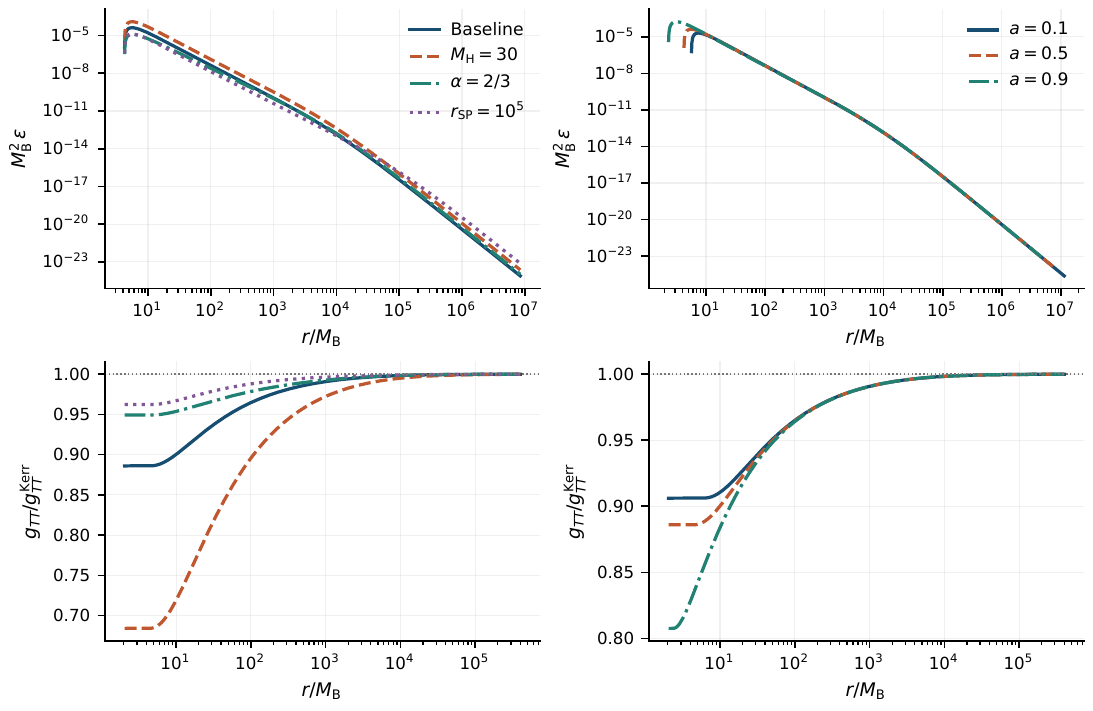}
\caption{Rest-frame density (top) and time-normalized metric ratio to Kerr with the same $M_{\rm B},a$ (bottom), at $\cos\theta=1/2$.
The left panels vary one halo parameter around the third row of Tab.~\ref{tab:audit} and the right panels vary the spin.
The lower curves have inner value $1/\mathcal C$ and outer limit one.}\label{fig:Density}
\end{figure}

In Fig.~\ref{fig:Density}, we show the dependence on the halo parameters.
For the baseline at $\cos\theta=1/2$, the ratios of the principal density to that of the nonrotating model, whose edge is at its own ISCO, $r_{\rm in}=6M_{\rm B}$, are $1.1688$, $0.9726$, and $0.9959$ at $r/M_{\rm B}=10$, $100$, and $1000$, respectively.
These differences are almost entirely due to the displacement of the edge with the spin.
Indeed, if the static density is evaluated for the same seed, the corresponding ratios are $1.00014$, $1.00008$, and $1.000001$.
The intermediate power law in Eq.~\eqref{rhoSpikeIntermediate} describes the radial profile well away from the cutoff and the outer transition.
If the spin is reversed at fixed seed, the odd metric components are reversed, while the diagonal metric components and the principal densities change only at even order.
For the baseline, the inner ratio is $g_{TT}/g_{TT}^{\rm Kerr}=1/\mathcal C=0.88600$, and the metric ratio tends to $1-2M_{\rm H}/r+O(r^{-2})$ at large radius.

To summarize this section, the halo enters the geometry in three ways, namely, through the enclosed mass, through the redshift it imposes on the cavity, and through the angular momentum it carries.
Its matter is well behaved as long as no part of it is close to being trapped.
We now ask which of the three can be observed, first by means of orbiting bodies and gyroscopes, and then by means of light.

\section{Frame dragging}\label{sec:fd}
In this section, we derive the observable consequences of frame dragging, which can be measured by following a zero-angular-momentum observer, a gyroscope supported at a fixed position, or the orbital plane of a freely falling body.
To be specific, the first experiment measures an angular velocity in the time of a distant clock, the second measures a proper rotation rate, and the third compares the vertical and azimuthal periods of one orbit.
Intuitively, one might expect a massive halo to be dragged along by the hole and to strengthen the rotation of the inertial frames.
It turns out that the halo weakens the dragging seen from infinity by its redshift, while its mass manifests itself only through the pace at which the test bodies orbit.
We note that this outcome does not hinge on the dipole condition in Eq.~\eqref{new:dipolecond}, as a halo without angular momentum also reduces the rate inside it, where Eq.~\eqref{new:hartle} gives $\omega_T=6J_{\rm H}\int_r^\infty e^{I(s)-I(\infty)}s^{-4}ds<2J_{\rm H}/r^3$.
We compare each observable at a common Boyer-Lindquist radius with two Kerr geometries, namely, the bare hole $(M_{\rm B},a)$ and a hole carrying the total charges $(M_\infty,J_\infty)$, whose Kerr spin parameter is $J_\infty/M_\infty$.
The distant rates are quoted in $T=\sqrt{\mathcal C}\,t$, and the third row of Tab.~\ref{tab:audit} is taken as the baseline.

\begin{figure}[!htbp]
\centering\includegraphics[width=\linewidth]{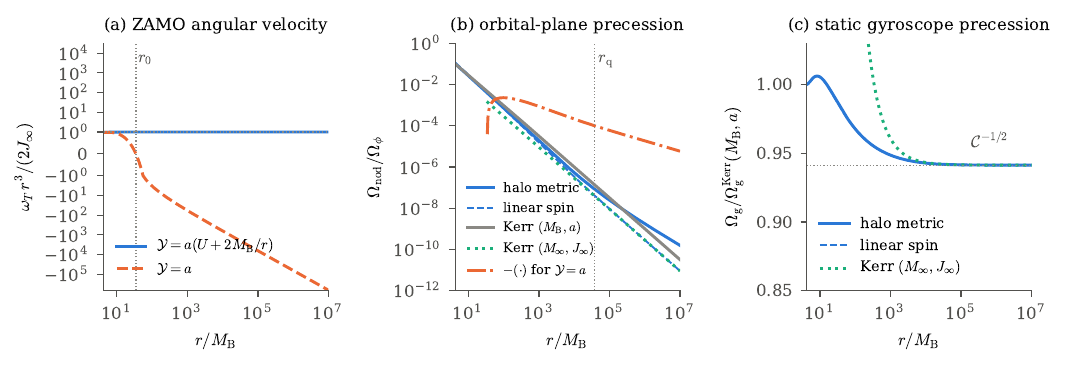}
\caption{Frame dragging on the equator for the baseline halo, $(a,\alpha,r_{\rm SP})=(0.5,1/2,10^4)$ with $M_{\rm B}=1$ and $M_{\rm H}=10$.
(a) ZAMO angular velocity in the asymptotic time, normalized by the Kerr dipole with $J_\infty$, for the dragging function in Eq.~\eqref{new:Y} and for the restricted continuation $\mathcal Y=a$.
The dotted line marks $r_0$, where the latter changes sign.
(b) Nodal precession per orbit from the separated equations, compared with the linear-spin formula in Eq.~\eqref{fd:nodlin}, with Kerr$(M_{\rm B},a)$ and with Kerr$(M_\infty,J_\infty)$.
For $\mathcal Y=a$ the negative of the retrograde value is shown.
The dotted line marks $r_{\rm q}$ of Eq.~\eqref{fd:rq}.
(c) Precession rate of static gyroscopes, Eq.~\eqref{fd:twist}, relative to Kerr$(M_{\rm B},a)$, with the linear-spin formula in Eq.~\eqref{fd:gyro} and Kerr$(M_\infty,J_\infty)$.
The dotted line marks $\mathcal C^{-1/2}$.}\label{fig:framedragging}
\end{figure}

By using Eqs.~\eqref{new:omega} and~\eqref{new:cancel}, the ZAMO angular velocity is found to be
\bqn
\omega_T=\frac{\omega_t}{\sqrt{\mathcal C}}
=\frac{2a}{\sqrt{\mathcal C}}\,\frac{M_{\rm B}r+a^2(M_{\rm B}-q)/r}{(r^2+a^2)^2-a^2\Delta_f\sin^2\theta},\label{fd:zamo}
\eqn
which is to be compared with $\omega^{\rm Kerr}=2aMr/((r^2+a^2)^2-a^2\Delta_K\sin^2\theta)$.
The comparison with the bare hole is determined by three factors in Eq.~\eqref{fd:zamo}.
First, the global factor $\mathcal C^{-1/2}$ redshifts the rotation of the whole inner region as seen from infinity.
Second, Eq.~\eqref{relfB} gives $(m-q)^\prime=m^\prime+(m-q)/(r-2m)$, with $m-q=0$ at $r_{\rm in}$.
Therefore, $m-q\geq0$ and $q^\prime\leq0$ for the adopted profile, so that $\Delta_f-\Delta_K=2r(M_{\rm B}-q)\geq0$ and the denominator decreases off the axis.
Besides, the numerator acquires $a^2(M_{\rm B}-q)/r\geq0$.
Since the last two effects are of relative order $a^2$, at linear order in spin one finds
\bqn
\omega_T=\frac{2J_\infty}{r^3}+O(a^3)\qquad (r\geq r_{\rm in}),\label{fd:zamolin}
\eqn
which is the dipole rate of Kerr$(M_\infty,J_\infty)$ at the same $r$ throughout the halo.
In other words, the halo acts on the ZAMOs only through the redshift of the dipole of the hole, no matter how its mass is distributed.
At arbitrary spin, the rate inside the cavity is the exact Kerr$(M_{\rm B},a)$ rate divided by $\sqrt{\mathcal C}$.
In particular, the angular velocity of the horizon measured at infinity is
\bqn
\Omega_{\rm H}=\frac{a}{\sqrt{\mathcal C}\,((r_{\rm h}^+)^2+a^2)} ,\label{fd:OmegaH}
\eqn
which is reduced from $0.13397M_{\rm B}^{-1}$ to $0.12611M_{\rm B}^{-1}$ for the baseline and to $0.03002M_{\rm B}^{-1}$ for the compact halo of the first row of Tab.~\ref{tab:audit}.
As shown in panel (a) of Fig.~\ref{fig:framedragging}, $\omega_Tr^3/(2J_\infty)$ stays within about $2\%$ of unity on the equator from the edge to $10^7M_{\rm B}$.
The largest deviation, $0.980$ at $r=r_{\rm in}$, is the finite-spin correction already present in Kerr$(M_{\rm B},a)$ at the same radius.

We note that static observers exist where $g_{tt}<0$.
According to Eq.~\eqref{new:block}, $g_{tt}=0$ requires $\Delta_f=\mathcal Y^2\sin^2\theta$.
In the cavity, this is the Kerr ergosurface, which lies inside $r\le2M_{\rm B}<r_{\rm in}$ for $a/M_{\rm B}<2\sqrt2/3$.
For the profiles in Tab.~\ref{tab:audit}, $\Delta_f-\mathcal Y^2>0$ throughout the halo, so that the stationary-limit surface of the matched cavity is the only one in the exterior.
The energies of Penrose trajectories in the cavity carry the common conversion $E_T=E/\sqrt{\mathcal C}$.

To measure the local precession, let us consider a torque-free gyroscope supported on a stationary worldline, with four-velocity $u^\mu=\xi^\mu/\sqrt{-\xi^2}$ and $\xi=\partial_t$.
Relative to stationary axes, its Fermi-Walker transported spin precesses in proper time at the rate set by the twist of the timelike Killing field~\cite{agr-bh-Kerr-62}.
By denoting $\varepsilon^{tr\theta\phi}=1/\sqrt{-g}$, we choose the orientation
\bqn
\Omega_{\rm g}^\mu=\frac{1}{2\,\xi^\nu\xi_\nu}\,\varepsilon^{\mu\nu\rho\sigma}\xi_\nu\partial_\rho\xi_\sigma .\label{fd:twist}
\eqn
To evaluate Eq.~\eqref{fd:twist}, we put $f_t=g_{tt}$ and $\chi=g_{t\phi}/g_{tt}$, so that the Killing one-form is $\xi_\flat=f_t(dt+\chi\,d\phi)$.
One then has $\xi_\flat\wedge d\xi_\flat=f_t^2\,dt\wedge d\chi\wedge d\phi$, and the projection onto the unit radial and polar directions gives
\begin{align}
\Omega_{\rm g}^{\hat r}&=-\frac{f_t\sqrt{g_{rr}}}{2\sqrt{-g}}\,\partial_\theta\chi ,
&
\Omega_{\rm g}^{\hat\theta}&=\frac{f_t\sqrt{g_{\theta\theta}}}{2\sqrt{-g}}\,\partial_r\chi .
\label{fd:gyroexact}
\end{align}
Under $t\mapsto T$, the rescalings of $f_t$, $\chi$, and $\sqrt{-g}$ cancel, as required for a proper-time measurement.
At first order, one has $f_t=-f_{\ast}+O(a^2)$, $\chi=r^2\sin^2\theta\,\omega_t/f_{\ast}+O(a^3)$, and $\sqrt{-g}=r^2\sin\theta\sqrt{f_{\ast}/g_{\ast}}+O(a^2)$.
Therefore, the two derivatives are
\bqn
\partial_\theta\chi=\frac{2r^2\sin\theta\cos\theta\,\omega_t}{f_{\ast}},\qquad
\partial_r\chi=\frac{r\sin^2\theta}{f_{\ast}}\left(2\omega_t+r\omega_t^\prime-\frac{rf_{\ast}^\prime}{f_{\ast}}\omega_t\right),\label{fd:chiders}
\eqn
and by substituting them into Eq.~\eqref{fd:gyroexact}, one obtains
\bqn
\Omega_{\rm g}^{\hat r}=\frac{\omega_t\cos\theta}{\sqrt{f_{\ast}}}=\frac{2J_{\rm H}\cos\theta}{r^3\sqrt{f_{\ast}}},\qquad
\Omega_{\rm g}^{\hat\theta}=-\frac{\sqrt{g_{\ast}}\sin\theta}{2\sqrt{f_{\ast}}}\left(r\omega_t'+2\omega_t-\frac{r f_{\ast}'}{f_{\ast}}\omega_t\right)
=\frac{J_{\rm H}\sin\theta}{r^3\sqrt{f_{\ast}g_{\ast}}} ,\label{fd:gyro}
\eqn
through $O(a)$, where $r\omega_t^\prime=-3\omega_t$ and $1+rf_{\ast}^\prime/f_{\ast}=1+2m/(r-2m)=1/g_{\ast}$ follow from the dipole prescription and Eq.~\eqref{asymRho}, respectively, so that the bracket in the polar component is $-\omega_t/g_{\ast}$.
Physically, while the radial component measures the lapse, the polar component also measures the radial metric function $g_{\ast}$.
On the equator, the ratio of the latter to Kerr$(M_{\rm B},a)$ is $(1-2M_{\rm B}/r)/\sqrt{f_{\ast}g_{\ast}}$, which equals one at the edge and passes through a shallow maximum near $r\simeq8M_{\rm B}$, which is $1.006$ for the baseline and $1.18$ for the compact halo.
At large radius, the ratio tends to $\mathcal C^{-1/2}$, and the precession approaches that of Kerr$(M_\infty,J_\infty)$.
In panel (c) of Fig.~\ref{fig:framedragging}, we compare Eq.~\eqref{fd:gyro} with the exact finite-spin evaluation of Eq.~\eqref{fd:twist}, which agree to $4\times10^{-4}$ for the baseline at $a/M_{\rm B}=0.5$.
The ratio to the bare hole is $0.968$ at $r=100M_{\rm B}$ and $0.949$ at $10^3M_{\rm B}$ for the baseline, and $0.283$ and $0.230$ for the compact halo.

An inclined geodesic supplies a third measurement, because its orbital plane returns to the ascending node at the vertical frequency.
Let us consider a radially and vertically stable prograde circular orbit, use specific momenta ($\mu=1$), and take the inclination to be infinitesimal.
By denoting $\Omega=d\phi/dt$ for the reference equatorial circle, the radial geodesic equation at fixed $r$ reads $\partial_r g_{tt}+2\Omega\,\partial_r g_{t\phi}+\Omega^2\partial_r g_{\phi\phi}=0$.
For the prograde root at radii with $\partial_r g_{\phi\phi}>0$, the normalization and the Killing integrals give~\cite{agr-bh-Kerr-58}
\begin{align}
\Omega &=\frac{-\partial_r g_{t\phi}+
\sqrt{(\partial_r g_{t\phi})^2-(\partial_r g_{tt})(\partial_r g_{\phi\phi})}}{\partial_r g_{\phi\phi}},
&u^t&=\big[-g_{tt}-2g_{t\phi}\Omega-g_{\phi\phi}\Omega^2\big]^{-1/2},\nonumber\\
E&=-(g_{tt}+g_{t\phi}\Omega)u^t,
& L&=(g_{t\phi}+g_{\phi\phi}\Omega)u^t .\label{fd:circle}
\end{align}
These values also solve the radial double-root equations $\mathcal R=\partial_r\mathcal R=0$ with $K=(L-aE)^2$.
Moreover, a stable circle has $\partial_r^2\mathcal R<0$ at fixed $E,L,K$, since the factor $\Delta_B/\Delta_f$ in Eq.~\eqref{new:radmotion} is positive.
To remove the common factor in the radial and polar equations, we introduce the Mino time $d\lambda=d\tau/\Sigma$~\cite{agr-EMRI-061}.
The Killing-coordinate first integrals on the equator are then given by
\bqn
\frac{dt}{d\lambda}=\frac{(r^2+a^2)\mathcal P}{\Delta_f}+a(L-aE),\qquad
\frac{d\phi}{d\lambda}=\frac{\mathcal Y\mathcal P}{\Delta_f}+L-aE,\qquad
\mathcal P=(r^2+a^2)E-\mathcal Y L ,\label{fd:mino}
\eqn
where $E$ and $L$ are given by Eq.~\eqref{fd:circle}.
For a small inclination, we expand the polar potential about the equator.
Since $\sin^2\theta=1-\cos^2\theta$, one has $\left(\frac{L}{\sin\theta}-aE\sin\theta\right)^2=L^2(1+\cos^2\theta)-2aEL+a^2E^2(1-\cos^2\theta)+O(\cos^4\theta)$, so that Eq.~\eqref{new:pot} gives $(d(\cos\theta)/d\lambda)^2=(1-\cos^2\theta)\Theta=Q-\Upsilon_\theta^2 \cos^2\theta+O(\cos^4\theta,Q \cos^2\theta)$ with $Q=K-(L-aE)^2$ and
\bqn
\Upsilon_\theta^2=L^2+a^2(1-E^2).\label{fd:upsilon}
\eqn
For small $Q>0$, differentiating the polar first integral gives $d^2(\cos\theta)/d\lambda^2=-\Upsilon_\theta^2 \cos\theta$ to first order in the inclination, namely, a harmonic oscillation about the equator.
By writing $\Gamma=dt/d\lambda=r^2u^t$ and $\Upsilon_\phi=d\phi/d\lambda$ on the reference circle, the two frequencies in $t$ are $\Omega_\phi=\Upsilon_\phi/\Gamma=\Omega$ and $\Omega_\theta=\Upsilon_\theta/\Gamma$.
As both of them acquire the same factor $\mathcal C^{-1/2}$ in $T$, the fractional nodal precession $1-\Omega_\theta/\Omega_\phi$ is independent of that time normalization, and the nodal angular advance per azimuthal revolution is $2\pi$ times this fraction.

The first-order result can be seen directly in the two Mino frequencies.
At fixed seed and for $L>0$, Eq.~\eqref{fd:upsilon} gives $\Upsilon_\theta=L+O(a^2)$.
On the other hand, in Eq.~\eqref{fd:mino} one has $\mathcal P/\Delta_f=E/f_{\ast}+O(a)$, so that $\Upsilon_\phi=L+E(\mathcal Y/f_{\ast}-a)+O(a^2)$ and $\Gamma=Er^2/f_{\ast}+O(a)$.
Since $\mathcal Y-af_{\ast}=r^2\omega_t+O(a^3)$, the frequency difference is $\Omega_{\rm nod}=\Omega_\phi-\Omega_\theta=\omega_t+O(a^2)$.
In other words, the orbital plane is dragged at the rate of the local ZAMO.
For the static circular orbit, Eq.~\eqref{fd:circle} gives $\Omega_0^2=f_{\ast}^\prime/(2r)=mf_{\ast}/(r^3g_{\ast})$, and by using $\Omega_\phi=\Omega_0+O(a)$ in the denominator, one obtains
\begin{align}
\frac{\Omega_{\rm nod}}{\Omega_\phi}
 &=\frac{2J_{\rm H}}{r^{3/2}\sqrt{M_{\rm eff}(r)}}+O(a^2),
& M_{\rm eff}(r)&=\frac{m(r)f_{\ast}(r)}{g_{\ast}(r)}=m(r)e^{2I(r)} .\label{fd:nodlin}
\end{align}
Physically, the enclosed mass and the integrated redshift enter the orbital period together, so that the fractional precession relative to bare Kerr is $\sqrt{M_{\rm B}/M_{\rm eff}}$ at this order.
At large radius, Eq.~\eqref{fd:nodlin} tends to the Kerr$(M_\infty,J_\infty)$ value $2J_\infty/(r^{3/2}\sqrt{M_\infty})$.

However, at large radius, the fixed-spin expansion involves a second term with a different power of $r$.
For a unit-mass circular orbit, one has $E=\sqrt{\mathcal C}[1+O(r^{-1})]$ and $L^2=M_\infty r[1+O(r^{-1})]$.
As a result, Eq.~\eqref{fd:upsilon} gives $\Upsilon_\theta/L=1-d_2/(2M_\infty r)+O(r^{-2})$ with $d_2=a^2(\mathcal C-1)$.
Moreover, the identity in Eq.~\eqref{new:cancel} yields $\Upsilon_\phi/L=1+2J_\infty/(\sqrt{M_\infty}\,r^{3/2})+O(r^{-2})$, as detailed in App.~\ref{app:separation}.
By expanding $1-\Upsilon_\theta/\Upsilon_\phi$, one therefore finds
\bqn
\frac{\Omega_{\rm nod}}{\Omega_\phi}=\frac{2J_\infty}{r^{3/2}\sqrt{M_\infty}}+\frac{a^2(\mathcal C-1)}{2M_\infty r}+O(r^{-2}) .\label{fd:nodfar}
\eqn
The second term reflects the spin-squared flattening of the halo associated with the residual stress of App.~\ref{app:tail}.
By equating the magnitudes of the two displayed asymptotic contributions, one defines the far-zone crossover scale
\bqn
r_{\rm q}=\frac{16J_\infty^2M_\infty}{a^4(\mathcal C-1)^2},\label{fd:rq}
\eqn
which is $3.77\times10^4M_{\rm B}$ for the baseline and $4.9\times10^6M_{\rm B}$ for the last row of Tab.~\ref{tab:audit}.
On the other hand, for the compact halo the formal crossing lies inside $r_{\rm in}$, outside the range of the far-zone expansion, and therefore the relative contributions near the edge must be read from the exact frequencies.
In panel (b) of Fig.~\ref{fig:framedragging}, we show the exact precession per orbit together with Eq.~\eqref{fd:nodlin} and the two Kerr references.
Near the edge, the exact result lies below Eq.~\eqref{fd:nodlin} by the same finite-spin factor as in Kerr$(M_{\rm B},a)$, $0.86$ at $r=r_{\rm in}$.
Farther out, it lies above, by $23\%$ at $10^3M_{\rm B}$ and $59\%$ at $10^4M_{\rm B}$ for the baseline, as the spin-squared contribution grows.
For the baseline, the ratio to Kerr$(M_{\rm B},a)$ is $0.741$, $0.588$, and $0.528$ at $r/M_{\rm B}=10^2$, $10^3$, and $10^4$, respectively.
At $10^7M_{\rm B}$, Eq.~\eqref{fd:nodfar} reproduces the exact result of the compact halo to better than $1\%$.

The same observable also diagnoses the restricted continuation of Ref.~\cite{agr-dark-matter-085}.
By setting $\mathcal Y=a$, one finds $\omega_t=af/(\Sigma (r^2+a^2)+fa^2 \sin^2\theta)$ with $f=2rq$, so that its sign on the regular branch is that of $aq$.
Since $q$ decreases from $M_{\rm B}$ at the edge and tends to $(1-\mathcal C)r/2$, the ZAMOs counter-rotate beyond the radius $r_0$ where $q(r_0)=0$, and $\omega_T\to-c_J/r^2$.
For the rows of Tab.~\ref{tab:audit} with $a/M_{\rm B}=0.5$, one has $r_0=7.92$, $10.93$, $34.85$, and $249.6M_{\rm B}$.
In Fig.~\ref{fig:framedragging}, panel (a) shows the resultant sign change and the growth of $|\omega_Tr^3|$, while panel (b) shows that the orbital planes then precess in the retrograde sense.
Moreover, the precession per orbit exceeds the Lense-Thirring value of either Kerr reference by orders of magnitude.
Because the reversed rate decays only as $r^{-2}$, it would also dominate the Lense-Thirring precession far outside $r_0$.
For the baseline halo, the ratio is about $(\mathcal C-1)r/(2M_{\rm B})\simeq 2\times10^2$ at $r=3\times10^3M_{\rm B}$, roughly the pericenter of S2 for Sgr~A*~\cite{agr-bh-exp-41}.
These features are removed by the dragging function in Eq.~\eqref{new:Y}, and the magnetic part of the Weyl tensor falls back to the Kerr order $J_\infty/r^4$.

\begin{figure}[!htbp]\centering
\includegraphics[width=0.80\linewidth]{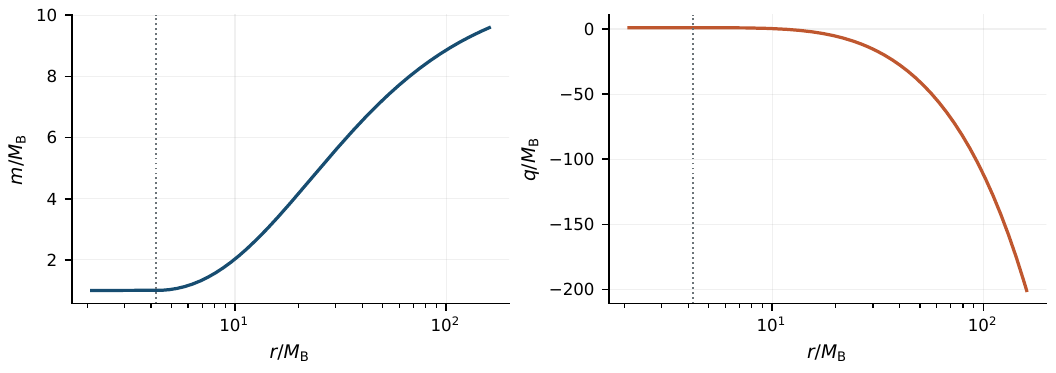}
\caption{Mass functions for $\alpha=2$, $M_{\rm B}=1$, $M_{\rm H}=10$, $a=1/2$ and $r_{\rm SP}=8$, using the exact prograde ISCO.
The linear term in $q$ encodes the asymptotic time normalization.}\label{anaDKalpha02}
\end{figure}

The origin of this reversal can be seen in the closed-form $\alpha=2$ solution of App.~\ref{app:quadrature}, plotted in Fig.~\ref{anaDKalpha02}.
While the enclosed mass approaches a constant, the lapse function $q$ becomes negative and grows in magnitude in the matching-time normalization.
In Eq.~\eqref{new:cancel}, on the other hand, the term linear in $r$ in $q$ contributes only a subleading term to the numerator of the completed dragging rate.

\begin{figure}[!htbp]
\centering\includegraphics[width=0.76\linewidth]{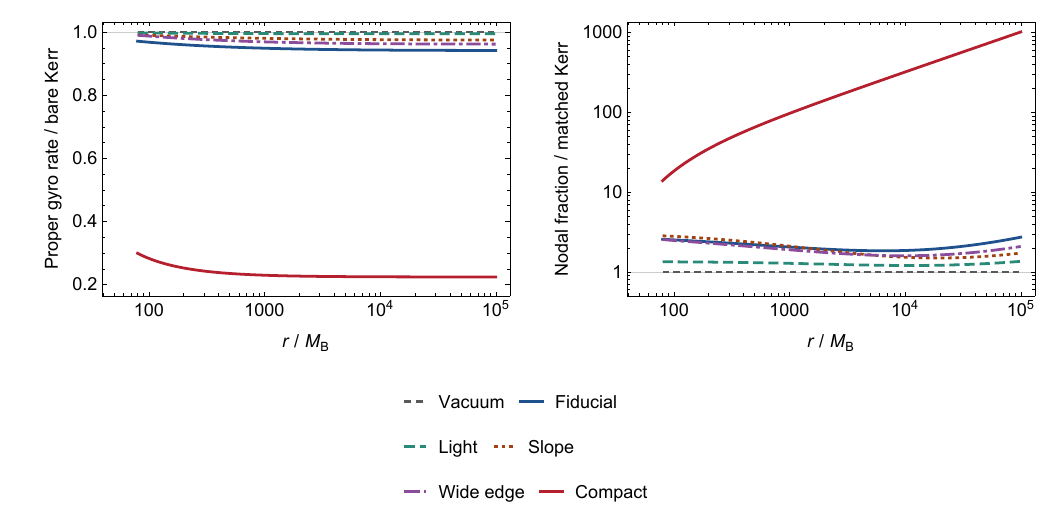}
\caption{Equatorial frame-dragging comparisons for $a/M_{\rm B}=0.5$ at a common radial coordinate.
The left panel divides the proper gyro rate by that of the bare Kerr hole, and the right panel divides the nodal fraction by that of Kerr with $(M_\infty,J_\infty)$.
The fiducial model is the third row of Tab.~\ref{tab:audit}.
In units of $M_{\rm B}$, the light case has $M_{\rm H}=1$, the slope case has $\alpha=2/3$, and the wide-edge case has $r_{\rm in}=8$, varying one fiducial parameter at a time.
The compact case is the first row of Tab.~\ref{tab:audit}, and the vacuum case gives unity in both panels.}
\label{fig:fdscenarios}
\end{figure}

In Fig.~\ref{fig:fdscenarios}, we compare the proper gyro rate and the nodal fraction as the halo mass, slope, edge, and scale vary.
At $r=100M_{\rm B}$, the baseline proper gyro rate is $0.968$ of the bare Kerr value, and the nodal fraction is $2.52$ times that of Kerr with the total charges, whereas for the compact spike these ratios become $0.283$ and $18.2$, respectively.
We use different reference holes in the two panels, because the first comparison probes the change from the central hole, and the second tests what a measurement of the far-field charges alone would predict.

To see what these results mean in practice, suppose that the spin of the hole is to be inferred from the precession of an orbital plane.
If the central mass is known but the halo is ignored, the baseline halo leads one to underestimate the spin by roughly $26\%$ at $r=100M_{\rm B}$ and $41\%$ at $10^3M_{\rm B}$, as the fractional precession is nearly proportional to the spin.
On the contrary, if the mass and angular momentum are read from the far field, the orbital plane at $r=100M_{\rm B}$ appears to precess about two and a half times too fast.
In other words, the halo biases the inferred spin in either direction, depending on which mass is taken as the reference.
The same ambiguity arises for the size of the shadow, to which we now turn.

\section{Black-hole images}\label{sec:image}
In this section, we study the images of the black hole, for which the capture boundary separates two classes of directions received by a distant observer.
By following a ray backward, one class ends at the horizon, and the other reaches the illuminating background at infinity.
For a transparent halo in geometrical optics, this boundary is determined by the null geodesics, and its angular scale is fixed by the locally measured photon energy of the observer~\cite{agr-strong-lensing-shadow-review-02,agr-strong-lensing-shadow-71}.
Owing to the exact Kerr cavity, it is possible to separate a uniform change of the angular scale from a change in the shape of the critical curve.
As mentioned in the introduction, one might expect the halo either to leave no trace, since it lies outside the photon orbits, or to act through its entire mass.
We will see that the shape of the shadow follows the first expectation, whereas its size falls between the two.
We first derive the critical curve and prove when it is a uniform dilation of the Kerr curve.
Subsequently, we identify the two ways in which the halo can change its shape, namely, a photon sphere in the halo and visible photon orbits outside the cavity, and map where each occurs.
Finally, we compute the capture silhouettes and lensed images of a patterned celestial sphere, first for halos that stay outside the photon orbits and then for spikes that reach them.

Let us use future-directed photon momenta, with $E=-p_t>0$, $L=p_\phi$, $\xi=L/E$, and $\eta=K/E^2$, where $K$ includes $(L-aE)^2$, and denote $F(r)=\mathcal R/E^2=((r^2+a^2)-\mathcal Y\xi)^2-\Delta_f\eta$ and $P_\gamma=(r^2+a^2)-\mathcal Y\xi$.
A spherical photon orbit is a double root of $F$ at fixed $\xi,\eta$, so that $P_\gamma^2=\Delta_f\eta$ and $2P_\gamma(2r-\mathcal Y^\prime\xi)=\Delta_f^\prime\eta$~\cite{agr-bh-Kerr-03,agr-strong-lensing-shadow-15}.
By dividing the second condition by the first, $\eta$ is eliminated, and one is left with $2\Delta_f(2r-\mathcal Y^\prime\xi)=\Delta_f^\prime((r^2+a^2)-\mathcal Y\xi)$ for $P_\gamma\ne0$, which is linear in $\xi$.
By solving it and returning to the first condition, one obtains the impact parameters in the matching time,
\begin{align}
\xi(r)&=\frac{(r^2+a^2)\Delta_f^\prime-4r\Delta_f}
              {\mathcal Y\Delta_f^\prime-2\mathcal Y^\prime\Delta_f},
&\eta(r)&=\frac{((r^2+a^2)-\mathcal Y\xi)^2}{\Delta_f} .\label{new:photon}
\end{align}
If a division in this step is singular, one uses the original double-root equations.
In the cavity, $\mathcal Y=a$, $\mathcal Y^\prime=0$, and $\Delta_f=\Delta_K$, and Eq.~\eqref{new:photon} reduces to the Kerr expressions, $\xi=[r^2(3M_{\rm B}-r)-a^2(r+M_{\rm B})]/[a(r-M_{\rm B})]$ and $\eta-(\xi-a)^2=r^3[4a^2M_{\rm B}-r(r-3M_{\rm B})^2]/[a^2(r-M_{\rm B})^2]$ (App.~\ref{app:raytrace}).
For a visible unstable orbit at $r=r_{\rm p}$, one requires $F''(r_{\rm p})>0$, admissible polar motion, and an exterior radial path to the observer.
In particular, one needs $F(r)\geq0$ along that path, and an intervening double root can itself control the boundary.

Let us consider an observer at radius $r_o$ and inclination $0<i<\pi$ and take $r_o\to\infty$.
In an asymptotically inertial orthonormal frame, the photon energy is $E_T=-p_T=E/\sqrt{\mathcal C}$, while $p^{\hat\phi}\simeq L/(r_o\sin i)$ and $p^{\hat\theta}\simeq p_\theta/r_o$.
If the horizontal axis points toward decreasing $\phi$, the screen lengths are $X_{\rm sky}=-L/(E_T\sin i)$ and $Y_{\rm sky}=p_\theta/E_T$.
By making use of $p_\theta^2=\Theta(i)$ in Eq.~\eqref{new:pot}, one finds
\begin{align}
 X_{\rm sky}&=-\sqrt{\mathcal C}\,\frac{\xi}{\sin i},
&Y_{\rm sky}&=\pm\sqrt{\mathcal C}\,
 \sqrt{\eta-(\xi/\sin i-a\sin i)^2}. \label{new:screen}
\end{align}
The radicand enforces the polar visibility, and dividing each screen length by $r_o$ gives the corresponding small angle~\cite{agr-strong-lensing-shadow-review-02}.
In terms of the Carter constant $Q=\eta-(\xi-a)^2$, the radicand reads
\bqn
\frac{Y_{\rm sky}^2}{\mathcal C}=Q+a^2\cos^2 i-\xi^2\cot^2 i\geq0,\label{new:visible}
\eqn
Therefore, for a given inclination, only an interval of photon-orbit radii, $r_{\rm min}(i)\le r_{\rm p}\le r_{\rm max}(i)$, appears on the critical curve.
At $i=90^\circ$, it is the whole band between the prograde and retrograde equatorial light rings, and as $i\to0$, it shrinks to the single orbit with $\xi=0$.
Physically, the factor $\sqrt{\mathcal C}$ in Eq.~\eqref{new:screen} has a simple origin.
The conserved ratios $\xi$ and $\eta$ are measured with the matching-time energy $E$, whereas a distant observer measures the transverse momenta relative to $E_T=E/\sqrt{\mathcal C}$.

These relations lead to the following statement, which organizes the rest of this section.

\begin{prop}[Uniform dilation]\label{prop:dilation}
Suppose that every photon orbit on the Kerr$(M_{\rm B},a)$ critical curve at inclination $i$ lies in the cavity, $r_{\rm p}\le r_{\rm in}$, and that the halo furnishes no competing barrier, namely, $F(r)>0$ for all $r>r_{\rm p}$ with the impact parameters of each of these orbits.
Then the critical curve is the Kerr$(M_{\rm B},a)$ curve at the same inclination, enlarged about the screen origin by $\sqrt{\mathcal C}$.
\end{prop}
\noindent
The proof makes use of the capture function $\mathcal G(r)$ of App.~\ref{app:raytrace}.
There, the critical curve is described by a radius $h_\gamma(\psi)$ from a shifted screen origin, and it is shown that a ray reaches $r$ from infinity if and only if $h_\gamma\,\mathcal G<1$ along its path, so that $1/h_{\gamma,\rm crit}=\max_{r\ge r_{\rm h}^+}\mathcal G$, Eq.~\eqref{img:envelope}.
In the cavity, $\mathcal Y=a$ and $\Delta_f=\Delta_K$, so that $\mathcal G$ is the Kerr capture function.
For Kerr, $\mathcal G$ has a single maximum outside the horizon for each $\psi$, located at the radius $r_{\rm p}$ of the corresponding spherical orbit, which by the first hypothesis belongs to the cavity.
By the second hypothesis, $\mathcal G(r)<\mathcal G(r_{\rm p})$ also holds for all $r>r_{\rm p}$ in the halo.
Therefore, the global maximum, and as a result $h_{\gamma,\rm crit}(\psi)$, is the same as in Kerr for every $\psi$.
As neither the shifted polar coordinates of Eq.~\eqref{img:screenpolar} nor the visibility condition~\eqref{new:visible} involves the halo, Eq.~\eqref{new:screen} maps the curve to the screen with the common factor $\sqrt{\mathcal C}$, which completes the proof.

The two hypotheses are not independent of each other.
Since $\Delta_f-\Delta_K$ and $\mathcal Y-a$ are of third order in $r-r_{\rm in}$ at the edge, $\mathcal G$ and its derivative are continuous there, and $\mathcal G$ decreases for $r_{\rm p}<r\le r_{\rm in}$.
It can increase again only after passing a stationary point in the halo, namely, a photon orbit.
In other words, when the visible orbits lie in the cavity and the halo does not possess any photon orbit of its own, the second hypothesis is satisfied automatically, no matter how the halo is distributed.
When the proposition holds, both axes, any linear diameter, and the horizontal displacement are multiplied by $\sqrt{\mathcal C}$, while the ratios of diameters retain their bare Kerr values.
We proceed to examine the two ways in which the hypotheses fail.

First, the uniform dilation can fail even for a slowly rotating hole, because a sufficiently compact halo can hold photons on circular orbits of its own.
It is simplest to see this in the static seed, where a photon of screen radius $R=\sqrt{X_{\rm sky}^2+Y_{\rm sky}^2}$ reaches a radius $r$ only if $R\le b_{\rm c}(r)$, with
\bqn
b_{\rm c}(r)=r\sqrt{\frac{\mathcal C}{f_{\ast}(r)}} .\label{img:bc}
\eqn
This follows from $F=r^4-\Delta_f\eta\ge0$ with $\Delta_f=r^2f_{\ast}$ at $a=0$, and from $R^2=\mathcal C\eta$ by Eq.~\eqref{new:screen}.
A ray is captured if $R<b_{\rm c}(r)$ for all $r$ outside the horizon, and therefore the shadow radius is the global minimum of $b_{\rm c}$, while the circular photon orbits are its extrema.
By substituting $f_{\ast}^\prime/f_{\ast}=2m/[r(r-2m)]$ from Eq.~\eqref{asymRho}, one finds
\bqn
\frac{d\ln b_{\rm c}}{dr}=\frac1r-\frac{f_{\ast}^\prime}{2f_{\ast}}=\frac{r-3m(r)}{r\,[r-2m(r)]} .\label{img:3m}
\eqn
Because $r>2m$ throughout the regular seed, the circular photon orbits of the Einstein cluster lie exactly where $r=3m(r)$, which is the Schwarzschild relation with the enclosed mass.
The orbit is unstable where $r-3m$ changes sign from negative to positive, and stable in the opposite case.
In the cavity, this gives the photon sphere at $3M_{\rm B}$.
For an edge with $r_{\rm in}>3M_{\rm B}$, such as the one adopted here, $r-3m$ is positive at the edge, and therefore the photon orbits in the halo can only appear in pairs, once $\max_{r>r_{\rm in}}3m(r)/r$ exceeds unity.
To be specific, there is a stable inner orbit and an unstable outer one, as required for ultracompact configurations in general~\cite{agr-strong-lensing-instability-02,agr-strong-lensing-13}.
At the outer orbit $r_{\rm o}=3m(r_{\rm o})$, one has $g_{\ast}=1/3$ and $f_{\ast}=e^{2I}/3$, so that
\bqn
b_{\rm c}(r_{\rm o})=3\sqrt{3\mathcal C}\,m(r_{\rm o})\,e^{-I(r_{\rm o})},\qquad
b_{\rm c}(3M_{\rm B})=3\sqrt{3\mathcal C}\,M_{\rm B} .\label{img:control}
\eqn
Therefore, the halo photon sphere sets the shadow edge if and only if $m(r_{\rm o})<M_{\rm B}\,e^{I(r_{\rm o})}$, that is, when the redshift accumulated between the edge and $r_{\rm o}$ exceeds the ratio of the enclosed mass to the mass of the hole.
Otherwise, it produces additional lensing structure outside the shadow, but the edge remains the dilated Kerr curve.

\begin{figure}[!htbp]
\centering\includegraphics[width=0.76\linewidth]{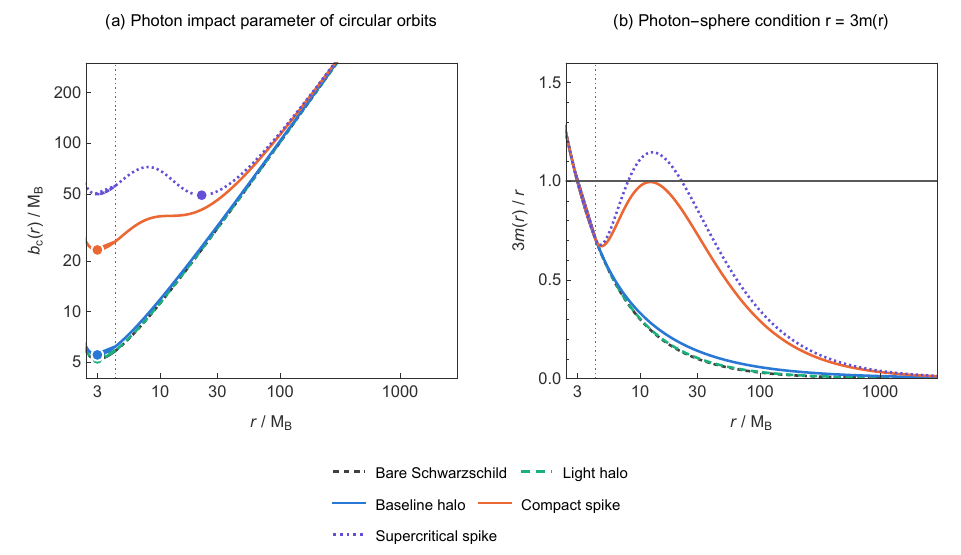}
\caption{Static photon orbits of the seed for the edge $r_{\rm in}=r_{\rm ISCO}(a=0.5)=4.233M_{\rm B}$ (vertical dotted lines).
(a) The screen radius $b_{\rm c}(r)$ of Eq.~\eqref{img:bc}, whose global minimum, marked by a dot, is the shadow radius.
(b) The compactness $3m(r)/r$; circular photon orbits lie where it equals one, Eq.~\eqref{img:3m}.
The compact spike reaches $0.995$ at $r=12.2M_{\rm B}$, just below the threshold.
The supercritical spike, with $M_{\rm H}=12M_{\rm B}$ and otherwise the parameters of the compact spike, has a stable and an unstable photon orbit in the halo, and the unstable one at $r=22.2M_{\rm B}$ sets the shadow radius.}\label{fig:photonsphere}
\end{figure}

In Fig.~\ref{fig:photonsphere}, we show $b_{\rm c}(r)$ and $3m(r)/r$ for the halos of Tab.~\ref{tab:lensimages} and for a supercritical spike.
For the light and baseline halos, $3m/r$ decreases monotonically from its edge value $3M_{\rm B}/r_{\rm in}=0.709$, and the shadow is controlled by the cavity.
The compact spike reaches $\max 3m/r=0.995$ at $r=12.2M_{\rm B}$, so that it lies just below the threshold, and its $b_{\rm c}$ has an inflection near that radius.
At $\alpha=2/3$, $r_{\rm SP}=8M_{\rm B}$, and the same edge, increasing $M_{\rm H}$ creates a pair of halo photon orbits at $M_{\rm H}=10.06M_{\rm B}$.
Subsequently, the outer one sets the shadow edge for $M_{\rm H}>11.96M_{\rm B}$, and the seed reaches $r=2m$ at $M_{\rm H}=16.64M_{\rm B}$.
For $M_{\rm H}=12M_{\rm B}$, the redshift factor rises to $\mathcal C=91.33$, and the shadow radius is $49.00M_{\rm B}$, smaller than the cavity value $3\sqrt{3\mathcal C}M_{\rm B}=49.66M_{\rm B}$.

\begin{figure}[!htbp]
\centering\includegraphics[width=0.76\linewidth]{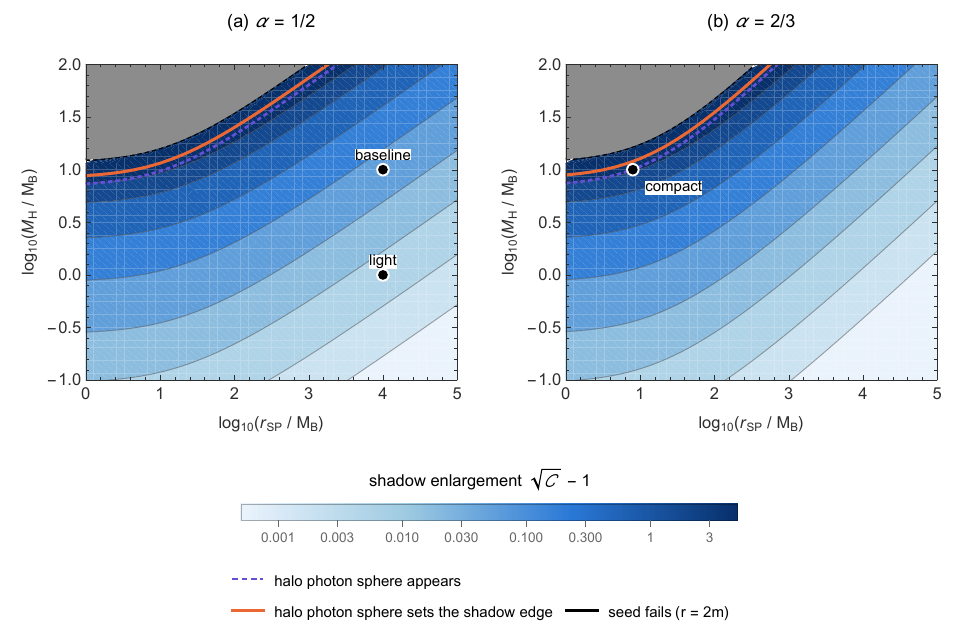}
\caption{Shadow enlargement $\sqrt{\mathcal C}-1$ for the static seed over $(r_{\rm SP},M_{\rm H})$, with the edge $r_{\rm in}=4.233M_{\rm B}$ and (a) $\alpha=1/2$, (b) $\alpha=2/3$.
Above the dashed curve the halo has a pair of photon orbits, above the solid orange curve the outer one sets the shadow edge, and in the gray region the seed reaches $r=2m$.
The dots mark the halos of Tab.~\ref{tab:lensimages}.}\label{fig:shadowmap}
\end{figure}

We extend this analysis over the halo parameters in Fig.~\ref{fig:shadowmap}, where the shadow enlargement $\sqrt{\mathcal C}$ is a single quadrature for each point, and the photon-sphere conditions follow from $m(r)$ alone.
The dependence on the parameters can be understood in a weak field, where $I(\infty)\simeq\int_{r_{\rm in}}^\infty m^\prime dr/r$.
Since $m-M_{\rm B}$ vanishes at the edge and $m/r$ vanishes at infinity, an integration by parts gives, for $\alpha<1$ and $r_{\rm SP}\gg r_{\rm in}$,
\bqn
\sqrt{\mathcal C}-1\simeq I(\infty)\simeq\frac{M_{\rm H}}{r_{\rm SP}^{\alpha}}\int_{r_{\rm in}}^\infty r^{\alpha-2}\left(1-\frac{r_{\rm in}}r\right)^2dr
=\frac{2}{(1-\alpha)(2-\alpha)(3-\alpha)}\,\frac{M_{\rm H}}{r_{\rm in}}\left(\frac{r_{\rm in}}{r_{\rm SP}}\right)^{\alpha} .\label{img:weakC}
\eqn
In other words, the enlargement is dominated by the inner part of the profile, and the contours in Fig.~\ref{fig:shadowmap} have slope $\alpha$ at large $r_{\rm SP}$.
For the baseline halo, Eq.~\eqref{img:weakC} gives $I(\infty)\simeq0.052$, compared with the exact value $0.0605$.
Most of the difference is due to the replacement of $r-2m$ by $r$ near the edge, since retaining the central mass in the denominator already gives $0.0592$.
However, large enlargements occur only in a narrow band below the curve where the halo photon orbits form.
Slightly above that curve, the proposition fails through the photon sphere, and the seed itself ceases to exist shortly afterward.

So far, the condition $r=3m(r)$ has been derived for the static seed.
As the dragging acts in the opposite sense on the photons that circulate along and against the rotation of the hole, one may wonder how the spin modifies it.
To this end, let us consider the photon orbits in the equatorial plane, for which $\eta=(\xi-a)^2$.
The radial equation then furnishes two turning curves,
\bqn
\xi_\sigma(r)=\frac{r^2+a^2+\sigma a\sqrt{\Delta_f}}{\mathcal Y+\sigma\sqrt{\Delta_f}},\qquad \sigma=\pm1,\label{img:xisigma}
\eqn
where the upper and lower signs correspond to the prograde and retrograde photons, respectively.
They play the role of $b_{\rm c}(r)$ in the static case, namely, a photon of impact parameter $\xi$ turns where $\xi=\xi_\sigma(r)$, and the circular orbits are the extrema of $\xi_\sigma$.
In App.~\ref{app:raytrace}, we show that, at linear order in spin and for an arbitrary radial profile of the dragging rate, these extrema lie where
\bqn
\frac{3m(r)}{r}=1+\sigma\,\frac{2\sqrt3\,J(r)}{r^2}+O(a^2) ,\label{img:3mspin}
\eqn
where $J(r)$ is the Komar angular momentum enclosed by the sphere, Eq.~\eqref{new:hartle}.
In other words, the enclosed mass of the static condition is now accompanied by the enclosed angular momentum, and no other property of the halo enters at this order.
For a hole without a halo, one has $m=M_{\rm B}$ and $J=aM_{\rm B}$, and Eq.~\eqref{img:3mspin} gives the familiar light rings of Kerr, $r=3M_{\rm B}-2\sigma a/\sqrt3$.
Physically, a photon that moves against the rotation is deflected more strongly, and therefore a smaller compactness suffices to hold it, whereas a photon that moves along the rotation requires a larger one.

\begin{figure}[!htbp]
\centering\includegraphics[width=\linewidth]{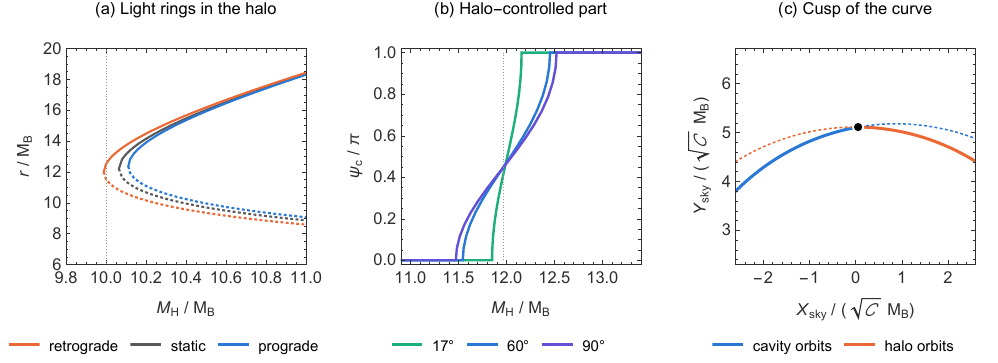}
\caption{Photon orbits held by the halo at $a/M_{\rm B}=0.5$, for $\alpha=2/3$, $r_{\rm SP}=8M_{\rm B}$, and $r_{\rm in}=4.233M_{\rm B}$.
(a) Radii of the retrograde and prograde equatorial orbits, compared with the static orbits at $r=3m(r)$; the solid branches are unstable and the dashed ones are stable, and the dotted line marks the compact spike.
(b) Polar angle $\psi_{\rm c}$ on the shifted screen of Eq.~\eqref{img:screenpolar} up to which the halo orbits set the critical curve, for three inclinations; the dotted line marks the static value $M_{\rm H}=11.96M_{\rm B}$.
(c) Upper part of the critical curve of the supercritical spike with $M_{\rm H}=12M_{\rm B}$ at $i=60^\circ$ near its cusp (dot); the solid curves form the critical curve, and the dashed ones are the continuations of the two branches.}\label{fig:spinrings}
\end{figure}

As a result, the spin splits the threshold above which the halo holds photons.
In panel (a) of Fig.~\ref{fig:spinrings}, we show the radii of the equatorial orbits in the halo for the compact family discussed above.
They are evaluated from the extrema of Eq.~\eqref{img:xisigma} without expansion in the spin.
For $a/M_{\rm B}=0.5$, the retrograde pair appears at $M_{\rm H}=9.989M_{\rm B}$ and the prograde one at $10.111M_{\rm B}$, on either side of the static value $10.064M_{\rm B}$.
The difference between the two, $0.123M_{\rm B}$, is in agreement with the estimate $0.121M_{\rm B}$ from Eq.~\eqref{img:3mspin}, while their mean is lowered by $0.014M_{\rm B}$ at second order in spin.
In particular, the compact spike with $M_{\rm H}=10M_{\rm B}$, which lies just below the static threshold, does possess a pair of retrograde equatorial orbits at this spin, a stable one at $r=11.52M_{\rm B}$ and an unstable one at $12.50M_{\rm B}$.
The latter corresponds to a screen distance $\sqrt{\mathcal C}\,|\xi|=37.2M_{\rm B}$ in the equatorial plane, well outside the capture boundary.
Therefore, the shadow of the compact spike is still the dilated Kerr shadow, and the halo orbit is only expected to add a narrow feature to the lensed background on the retrograde side.

Since Eq.~\eqref{img:3mspin} involves $J(r)$ instead of $J_{\rm H}$, the splitting is a measure of the angular momentum carried by the halo.
This furnishes a comparison at finite spin with a halo that carries no angular momentum, for which $\mathcal Y$ is given by Eq.~\eqref{new:zerohaloJ} and $J(r)=J_{\rm H}$ on every sphere.
For the latter, the pairs appear at $M_{\rm H}=9.883M_{\rm B}$ and $10.197M_{\rm B}$, so that the splitting grows to $0.314M_{\rm B}$.
The ratio of the two splittings is $2.57$, which is the factor $e^{I}$ at the static onset orbit $r=12.2M_{\rm B}$, as expected from the relation $J(r)=J_{\rm H}e^{-I(r)}$ of the adopted metric.

The spin also affects how the halo takes over the edge of the shadow.
In the static seed, the entire edge is taken over at once, at $M_{\rm H}=11.96M_{\rm B}$.
At finite spin, on the other hand, the critical curve in the direction $\psi$ of the shifted screen, Eq.~\eqref{img:screenpolar}, is given by $h_{\gamma,\rm crit}=\min(h_{\rm cav},h_{\rm halo})$, where the two branches belong to the photon orbits in the cavity and to the outer ones in the halo.
At linear order in spin, they read
\bqn
h_{\rm cav}=3\sqrt3M_{\rm B}+3a\sin i\cos\psi,\qquad
h_{\rm halo}=b_{\rm o}+a\sin i\cos\psi\left[1+\frac{2M_{\rm B}}{r_{\rm o}f_{\ast}(r_{\rm o})}\right],\qquad
b_{\rm o}=\frac{r_{\rm o}}{\sqrt{f_{\ast}(r_{\rm o})}} .\label{img:branches}
\eqn
The cavity branch is displaced farther toward the retrograde side $\psi=0$, because the dragging is stronger at the inner orbit.
Therefore, the two branches intersect at
\bqn
\cos\psi_{\rm c}=\frac{b_{\rm o}-3\sqrt3M_{\rm B}}{2a\sin i\left[1-M_{\rm B}/(r_{\rm o}f_{\ast}(r_{\rm o}))\right]} ,\label{img:cusp}
\eqn
and the halo sets the retrograde part of the curve, $|\psi|<\psi_{\rm c}$, while the cavity sets the rest.
In other words, there is a window of halo masses, whose width is proportional to $a\sin i$ at this order, in which only a part of the shadow is controlled by the halo.
In panel (b) of Fig.~\ref{fig:spinrings}, we show $\psi_{\rm c}$ evaluated from the global criterion of App.~\ref{app:raytrace}.
The window extends from $M_{\rm H}=11.85$ to $12.16M_{\rm B}$ for $i=17^\circ$, from $11.55$ to $12.45M_{\rm B}$ for $i=60^\circ$, and from $11.47$ to $12.52M_{\rm B}$ for $i=90^\circ$, and Eq.~\eqref{img:cusp} reproduces these limits within about $0.05M_{\rm B}$.
The supercritical spike lies inside the window for all three inclinations.

Moreover, the critical curve acquires a cusp at $\psi_{\rm c}$, as shown in panel (c) of Fig.~\ref{fig:spinrings}.
To be specific, for the supercritical spike at $i=60^\circ$, the controlling photon orbit jumps from $r=22.23M_{\rm B}$ in the halo to $r=2.89M_{\rm B}$ in the cavity at $\psi_{\rm c}=84.6^\circ$, without passing through the radii in between.
While $h_{\gamma,\rm crit}$ is continuous, its logarithmic slope changes from $-0.085$ to $-0.263$, which amounts to a corner of $9.9^\circ$.
As the critical curve is the smaller of two smooth branches, the corner always points outward.
Cuspy shadows are known to arise from such a transition between distinct branches of fundamental photon orbits~\cite{agr-strong-lensing-shadow-19,agr-strong-lensing-shadow-35,agr-strong-lensing-shadow-review-03}, and the present metric furnishes an example in which the branches are separated by the edge of the halo.
We note that the two orbits at the cusp share the same impact parameters, $(\xi_{\rm c},\eta_{\rm c})=(-0.0473M_{\rm B},\,26.364M_{\rm B}^2)$, for which $F$ possesses two double roots.
These numbers are properties of the spacetime and do not involve the observer.
Therefore, the same pair of orbits produces the cusp at every inclination above about half a degree, below which it leaves the visible range of Eq.~\eqref{new:visible}, while the corner grows from $3.4^\circ$ at $i=17^\circ$ to $11.4^\circ$ at $i=90^\circ$.

\begin{figure}[!htbp]
\centering\includegraphics[width=0.76\linewidth]{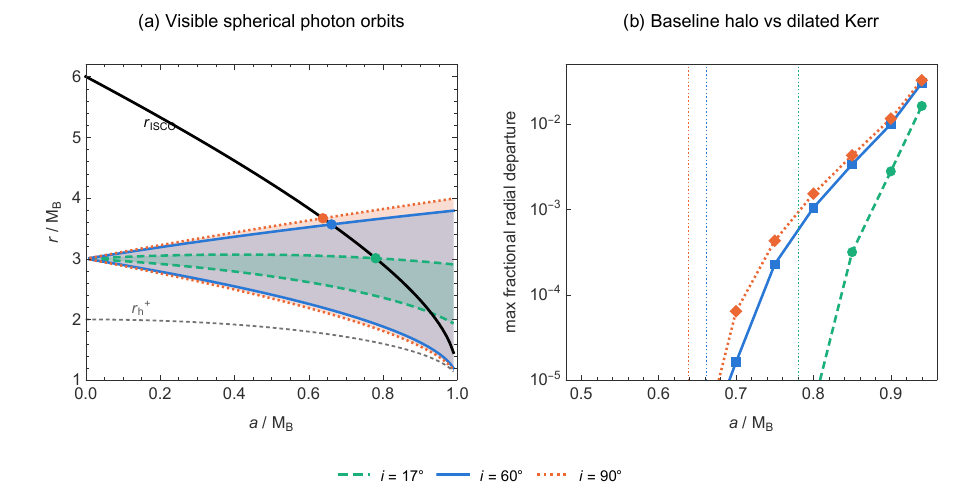}
\caption{(a) Radii of the spherical Kerr photon orbits that appear on the critical curve at $i=17^\circ$, $60^\circ$ and $90^\circ$ (shaded bands), compared with the edge $r_{\rm in}=r_{\rm ISCO}(a)$ (solid) and the horizon (dashed).
Dots mark where the visible band first reaches the edge, Eq.~\eqref{img:acrit}.
(b) Maximum fractional radial departure of the baseline-halo critical curve from the bare Kerr curve enlarged by $\sqrt{\mathcal C}$, measured from the shifted origin of App.~\ref{app:raytrace}; the vertical lines repeat the threshold spins.}\label{fig:spinband}
\end{figure}

Second, whether the visible photon orbits lie in the cavity depends on the spin and the inclination.
As the spin grows, the edge at the prograde ISCO decreases from $6M_{\rm B}$ toward the smallest value $2M_{\rm B}$ admitted by the seed, whereas the visible photon orbits fill a band around $3M_{\rm B}$ that widens with spin and inclination.
In panel (a) of Fig.~\ref{fig:spinband}, we show this band from Eq.~\eqref{new:visible} for $i=17^\circ$, $60^\circ$, and $90^\circ$.
The largest visible radius $r_{\rm max}(i)$, which belongs to retrograde orbits, reaches the edge at
\bqn
a/M_{\rm B}=0.638\ (i=90^\circ),\qquad 0.662\ (i=60^\circ),\qquad 0.780\ (i=17^\circ).\label{img:acrit}
\eqn
Below these spins, Proposition~\ref{prop:dilation} holds for every halo without a photon orbit, independently of the halo profile.
Above them, part of the critical curve is controlled by orbits in the halo, where $\mathcal Y\ne a$ and $\Delta_f\ne\Delta_K$.
In panel (b), we show the resultant maximum radial departure of the baseline-halo curve from the dilated Kerr curve.
It vanishes to rounding error below the thresholds in Eq.~\eqref{img:acrit}, rises steeply above them, and reaches $1.0\%$ at $a/M_{\rm B}=0.9$ and $3.0\%$ at $0.94$ for $i=60^\circ$.

\begin{figure}[!htbp]
\centering\includegraphics[width=0.94\linewidth]{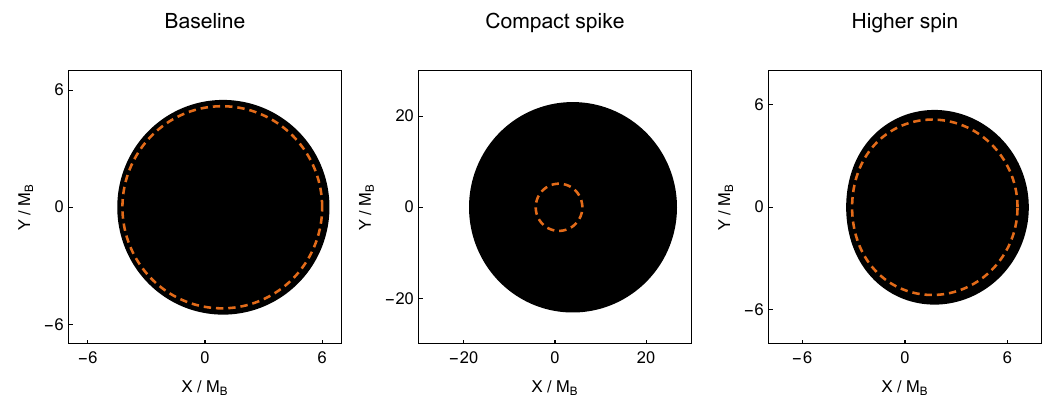}
\caption{Capture silhouettes at $i=60^\circ$ for the baseline, compact-spike and higher-spin halos in units of $M_{\rm B}$.
Black directions terminate at the horizon, white directions see the uniform background, and the dashed curve gives bare Kerr at the same spin.
The compact-spike panel uses a wider field of view.
The two $a/M_{\rm B}=0.5$ silhouettes exhibit the dilation in Eq.~\eqref{new:screen}, while part of the $a/M_{\rm B}=0.9$ boundary samples the halo.}
\label{fig:captures}
\end{figure}

In Fig.~\ref{fig:captures}, we show the capture silhouettes for a uniform background at $i=60^\circ$, computed with the global criterion of App.~\ref{app:raytrace}, which tests every barrier between the horizon and infinity.

For the light, baseline, and compact halos at $a/M_{\rm B}=0.5$, the visible critical orbits span $2.408$ to $3.442M_{\rm B}$, wholly inside the common edge $r_{\rm in}=4.233M_{\rm B}$, and are accessible from infinity.
We measure the silhouette by its area-equivalent diameter $D_{\rm area}=2\sqrt{\mathcal A_{\rm sky}/\pi}$, where $\mathcal A_{\rm sky}$ is its area on the screen.
In Tab.~\ref{tab:lensimages}, each halo is compared with a bare Kerr hole at the same $M_{\rm B}$, spin, and observer distance.
On the other hand, at $a/M_{\rm B}=0.9$, the visible family extends to $3.794M_{\rm B}$, beyond its edge $r_{\rm in}=2.321M_{\rm B}$.
For this example, the maximum radial departure from the uniformly enlarged Kerr curve is $1.0\%$ at the common angular parameter defined in App.~\ref{app:raytrace}.

\begin{figure}[!htbp]
\centering\includegraphics[width=\linewidth]{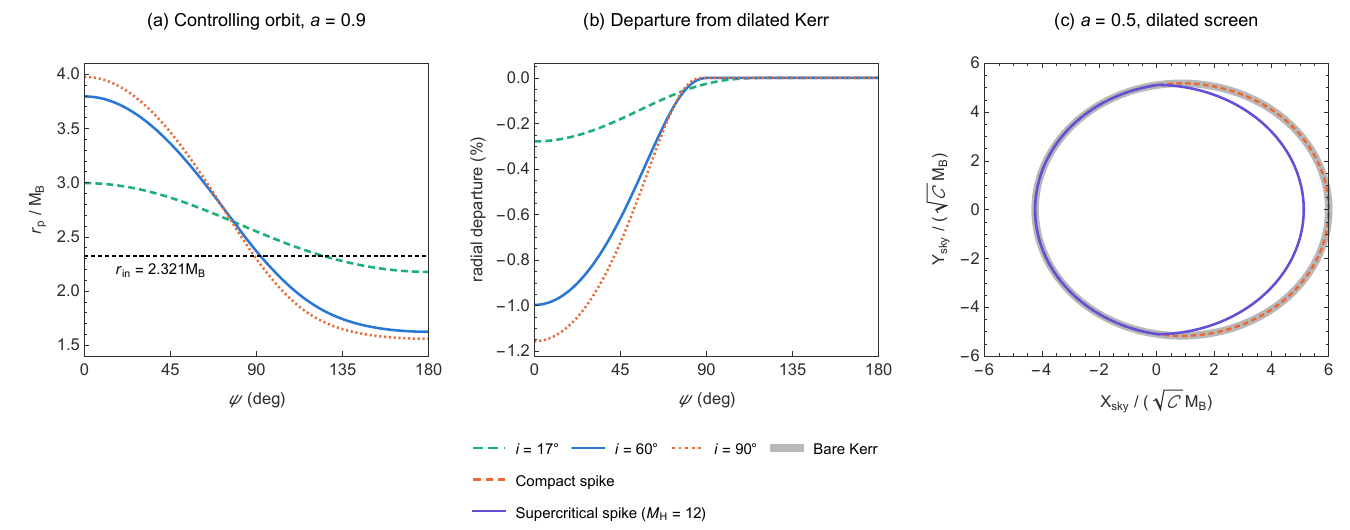}
\caption{Departures from the dilated Kerr critical curve.
(a) Radius $r_{\rm p}$ of the controlling photon orbit along the critical curve of the baseline halo at $a/M_{\rm B}=0.9$, as a function of the polar angle $\psi$ on the shifted screen, Eq.~\eqref{img:screenpolar}; the dashed line is the edge.
(b) Fractional radial departure from the bare Kerr curve enlarged by $\sqrt{\mathcal C}$.
(c) Critical curves at $a/M_{\rm B}=0.5$ and $i=60^\circ$ in units of $\sqrt{\mathcal C}M_{\rm B}$: bare Kerr (gray), the compact spike (dashed), and the supercritical spike with $M_{\rm H}=12M_{\rm B}$, whose retrograde side is set by a photon orbit in the halo.}\label{fig:departure}
\end{figure}

To see where this departure arises, we show in panel (a) of Fig.~\ref{fig:departure} the radius of the photon orbit that controls each direction $\psi$ on the shifted screen of Eq.~\eqref{img:screenpolar}.
It is observed that the retrograde directions near $\psi=0$ are controlled by orbits outside $r_{\rm in}$, and panel (b) shows that only these directions depart from the dilated Kerr curve, by at most $0.28\%$, $1.00\%$, and $1.16\%$ at $i=17^\circ$, $60^\circ$, and $90^\circ$, respectively.
Physically, the halo pulls the retrograde side of the curve inward, toward the screen origin.
In panel (c), we compare the two failure modes at $a/M_{\rm B}=0.5$ on a screen rescaled by $\sqrt{\mathcal C}$.
Again, the compact spike coincides with bare Kerr to rounding error, as the proposition requires.
Quite the contrary, the supercritical spike departs by up to $13.5\%$ on the retrograde side, where its critical curve is controlled by the halo photon orbit near $r=22.3M_{\rm B}$, while its prograde side is still controlled by cavity orbits.

To separate a change of shape from the enlargement of the shadow, let us compare its horizontal and vertical diameters, $D_x$ and $D_y$.
Their ratio is independent of the redshift factor, the distance to the observer and the choice of the origin on the screen.
For an observer in the equatorial plane, the top and bottom of the Kerr shadow correspond to photons at $r=3M_{\rm B}$, whereas the retrograde light ring lies farther out.
By placing the inner edge just outside $3M_{\rm B}$, one may therefore immerse the latter orbit in the matter while keeping the former in vacuum.

To this end, we take $a/M_{\rm B}=0.78$, for which the prograde ISCO is at $3.0095M_{\rm B}$ and the retrograde Kerr light ring is at $3.8002M_{\rm B}$.
To concentrate the matter near the photon orbits, we retain $\alpha=2/3$ and $r_{\rm SP}=8M_{\rm B}$ of the compact spike and vary its mass.
With the inner edge held fixed, the static seed first acquires a photon sphere in the halo at $M_{\rm H}=6.7882M_{\rm B}$.
We choose two masses below this value, so that $r>3m(r)$ throughout the matter in both cases.
These examples serve to amplify the effect of rotation and are not estimates of the spike surrounding Sgr~A*.

\begin{figure}[!htbp]
\centering\includegraphics[width=\linewidth]{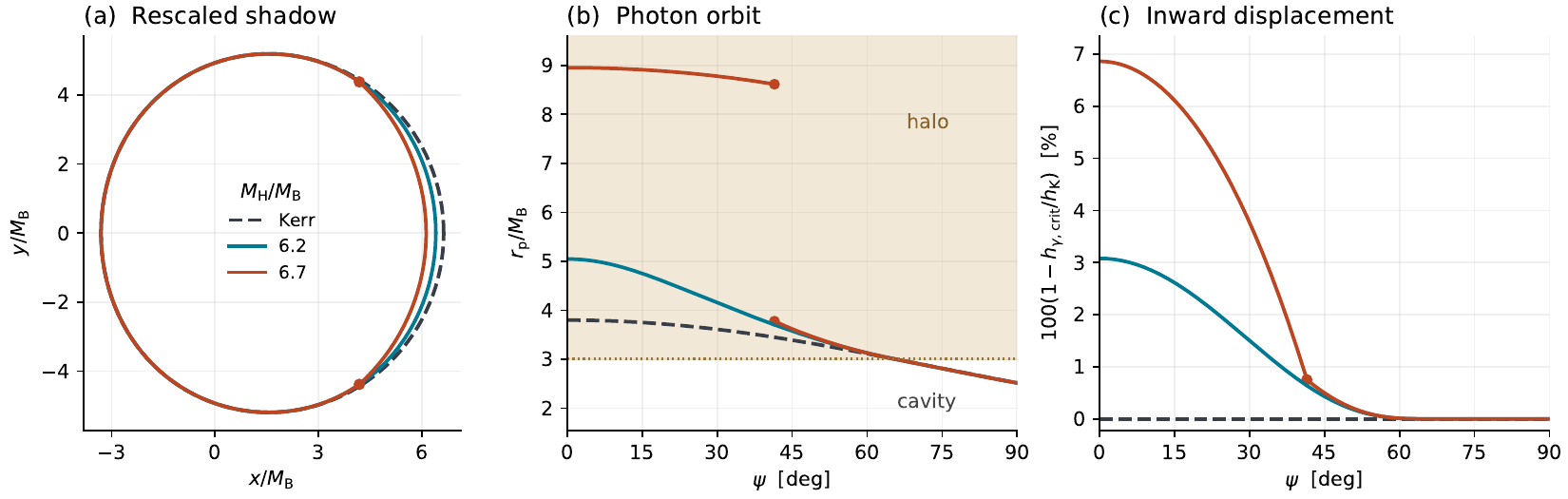}
\caption{A spike extending across the retrograde light ring at $a/M_{\rm B}=0.78$ and $i=90^\circ$.
(a) Critical curves after removing the cavity redshift, with the retrograde side on the right.
(b) Radius of the orbit that determines capture, with the halo shaded.
(c) Fractional decrease of the screen radius relative to Kerr at the same $\psi$ of Eq.~\eqref{img:screenpolar}.
The dots indicate the cusp and the two radii that give the same point on the upper half of the shadow.}
\label{fig:overlap}
\end{figure}

In Fig.~\ref{fig:overlap}, we divide both screen coordinates by $\sqrt{\mathcal C}$, which equals $3.429$ and $4.105$ for $M_{\rm H}/M_{\rm B}=6.2$ and $6.7$, respectively.
In both cases the prograde edge and the two vertical extrema coincide with those of Kerr.
On the other hand, for the lighter spike the retrograde light ring moves outward to $5.048M_{\rm B}$, while the corresponding edge of the rescaled shadow moves inward.
In fact, the radial distance from the shifted origin decreases by $3.08\%$, even though a single maximum of Eq.~\eqref{img:envelope} suffices for every direction sampled.
As a result, $D_x/D_y$ decreases by $2.30\%$ relative to Kerr at the same spin.

For the heavier spike, the retrograde light ring is at $8.953M_{\rm B}$, and the above decreases amount to $6.86\%$ and $5.12\%$, respectively.
Moreover, at $\psi=41.45^\circ$ the orbit that determines capture jumps from $8.613M_{\rm B}$ to $3.778M_{\rm B}$, giving rise to a change of $7.55^\circ$ in the direction of the tangent.
Unlike the example of Fig.~\ref{fig:spinrings}, both orbits at the cusp reside in the matter.
In particular, the absence of a photon sphere in the halo of the static seed does not preclude a cusp at finite spin.

As the matter itself moves relative to the zero-angular-momentum observers, one might expect the dragging term to enhance this displacement.
However, at the retrograde edge, the variation of $\mathcal Y$ offsets $24.2\%$ and $23.1\%$ of the inward response due to $\Delta_f$ for the two spikes, respectively.
As shown in App.~\ref{app:raytrace}, these fractions refer to an infinitesimal increase of the halo mass with the other parameters fixed.
The two contributions are tied to the same lapse by Eq.~\eqref{new:Y}, so that this comparison does not require an independent prescription for the velocity of the matter.

The large enlargement due to the compact spike can be traced to the redshift integral in Eq.~\eqref{BmassFuncFormal}.
As each shell contributes $dm/[r-2m(r)]$ to $I(\infty)$, a given mass increment has greater weight when it is concentrated at smaller radii.
To isolate the scale dependence, we hold $M_{\rm H}=10M_{\rm B}$, $\alpha=2/3$, and $r_{\rm in}=4.233M_{\rm B}$ fixed.
By reducing $r_{\rm SP}$ from $10^4M_{\rm B}$ to $8M_{\rm B}$, $D_{\rm area}$ rises from $10.568M_{\rm B}$ to $45.944M_{\rm B}$.
In the compact model, a photon with matching-time energy $E$ has energy $E_T=E/4.462$ at infinity.
While its conserved impact parameters in the cavity are those of Kerr, dividing its transverse momenta by this lower energy gives the larger screen in Eq.~\eqref{new:screen}.
Therefore, the large change of the diameter in this example is compatible with an exactly Kerr photon region.
Its magnitude also depends on the mass used for comparison.
A Kerr hole with the asymptotic charges of the compact model has mass $11M_{\rm B}$ and $D_{\rm area}=114.315M_{\rm B}$, so that the compact silhouette is $0.402$ times that reference diameter.
In other words, a mass inferred from orbits outside the halo would predict a shadow about two and a half times larger than the one observed.

This last remark deserves a closer look, since the mass of the central hole is not known independently.
In practice, the expected size of the shadow is calculated from the mass that governs the orbits of stars~\cite{agr-strong-lensing-EHT-09}, and one may therefore assign two masses to the same object.
When Proposition~\ref{prop:dilation} holds, the shadow is that of a bare hole of mass $M_{\rm sh}$ with the same $a/M_{\rm B}$, whereas a circular orbit of radius $r$ yields, through Kepler's law, the mass $M_{\rm dyn}(r)$, with
\begin{align}
M_{\rm sh}=\sqrt{\mathcal C}\,M_{\rm B}=M_{\rm B}\,e^{I(\infty)},\qquad
M_{\rm dyn}(r)=\Omega_T^2r^3=m(r)\,e^{-2[I(\infty)-I(r)]} .\label{img:masses}
\end{align}
The second relation is written for the static seed, and it is the effective mass of Eq.~\eqref{fd:nodlin} divided by $\mathcal C$.

The two masses respond to the halo differently.
A shell of mass $dm$ contributes $dm/(r-2m)$ to $\ln M_{\rm sh}$, but it contributes $dm/m$ to the logarithm of the enclosed mass.
As $r-2m>m$ wherever $r>3m$, one finds for every halo without photon orbits
\bqn
M_{\rm B}<M_{\rm sh}<M_\infty .\label{img:bracket}
\eqn
In other words, the two naive expectations are the lower and the upper bound.
The halo enlarges the shadow, but always by less than its mass would suggest.
For the static seed, the upper bound also holds when the halo possesses photon orbits.
To be specific, applying the same argument outside the outermost photon orbit $r_{\rm o}$ to Eq.~\eqref{img:control} gives $b_{\rm c}(r_{\rm o})<3\sqrt3M_\infty$, and the shadow radius is the minimum of $b_{\rm c}$.
This is consistent with the general result of Lu and Lyu that, among static black holes of a given total mass, the Schwarzschild hole has the largest shadow~\cite{agr-strong-lensing-shadow-84}.
Moreover, for a static Hernquist halo, it was recently pointed out that the sign of the change depends on whether the central or the total mass is used as the unit~\cite{agr-strong-lensing-shadow-83}.

\begin{figure}[!htbp]
\centering\includegraphics[width=0.76\linewidth]{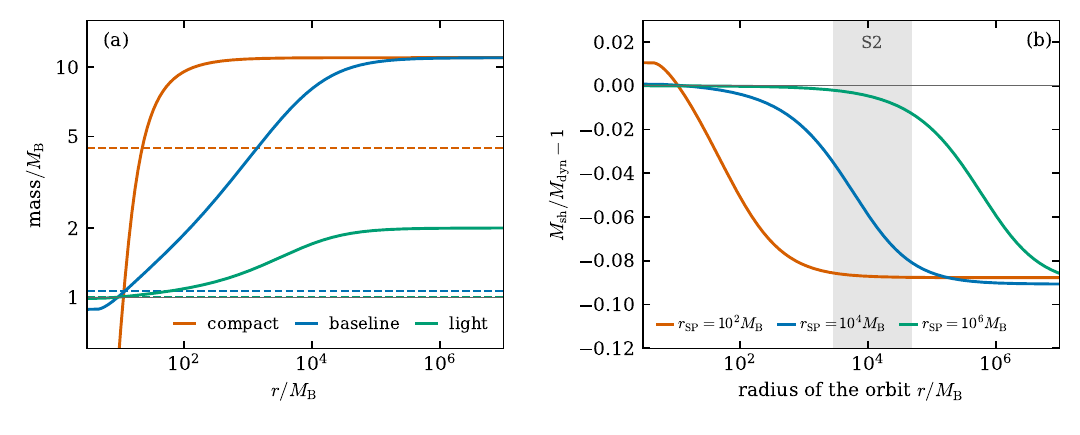}
\caption{Mass inferred from the shadow and from circular orbits, Eq.~\eqref{img:masses}.
(a) $M_{\rm dyn}(r)$ (solid) and $M_{\rm sh}$ (dashed) for the three halos of Tab.~\ref{tab:lensimages}.
(b) Deviation of the size of the shadow from the one expected from an orbit of radius $r$, for a halo of mass $M_{\rm H}=0.1M_{\rm B}$ with $\alpha=2/3$ and three scales.
The gray band is the radial range of the star S2 around Sgr~A*.}\label{fig:masses}
\end{figure}

Since the observed stars orbit neither at the edge nor at infinity, one may ask where the sign changes.
Let $r_\times$ be the radius at which $M_{\rm dyn}(r_\times)=M_{\rm sh}$.
The shadow looks too large when it is compared with orbits inside $r_\times$, and too small when it is compared with orbits outside.
It is found that $r_\times=11.3$, $11.7$, and $22.1M_{\rm B}$ for the light, baseline, and compact halos, respectively, as shown in panel (a) of Fig.~\ref{fig:masses}.
Physically, the redshift is dominated by the innermost part of the halo, while the enclosed mass keeps growing outward, so that the mass prevails as soon as the orbit encloses a small part of the halo.
For this reason, $r_\times$ is insensitive to the mass and the scale of a spike.
For $M_{\rm H}=10^{-3}M_{\rm B}$, it varies only between $9.8$ and $14.7M_{\rm B}$ for $\alpha=1/2$ and $2/3$ and $r_{\rm SP}$ from $10^2$ to $10^6M_{\rm B}$, although it moves outward for the shallower profile with $\alpha=2$, to $178M_{\rm B}$ at $r_{\rm SP}=10^4M_{\rm B}$.
The consequence can be drastic.
For instance, the light halo enlarges the shadow by $0.60\%$, but an observer who takes the mass from an orbit at $10^3M_{\rm B}$ finds the shadow $23\%$ too small.

These considerations can be applied to Sgr~A*, for which the size of the shadow agrees with the expectation from the stellar orbits within about $10\%$~\cite{agr-strong-lensing-EHT-09}.
The orbits of S2 and other stars limit the extended mass within the orbit of S2 to about $1200$ solar masses~\cite{agr-bh-exp-43}, which is a fraction $3\times10^{-4}$ of the mass of the hole.
A spike with $\rho_s\propto r^{-7/3}$ that saturates this limit enlarges the shadow by merely $3\times10^{-7}$.
Meanwhile, the shadow falls short of the size expected from the orbits by at most $3\times10^{-4}$, namely, by the enclosed mass fraction.
Both numbers are far below the present precision, in accordance with the conclusion of Konoplya that DM is unlikely to show up in the shadow, unless it is unusually concentrated near the hole~\cite{agr-strong-lensing-shadow-29}.
On the other hand, if a compact halo resides well inside the pericenter of S2, at about $3\times10^3M_{\rm B}$, the stars cannot distinguish it from the hole, and only the shadow can reveal it.
As shown in panel (b) of Fig.~\ref{fig:masses}, a halo with $M_{\rm H}=0.1M_{\rm B}$ and $r_{\rm SP}\le100M_{\rm B}$ then makes the shadow appear $8\%$ to $9\%$ too small.
Therefore, the agreement between the shadow and the stellar orbits limits the mass of such a compact halo to roughly one or two tenths of that of the hole, and the sign of the effect is opposite to the one suggested by the enlargement at fixed central mass.

\begin{figure}[!htbp]
\centering\includegraphics[width=0.365\linewidth]{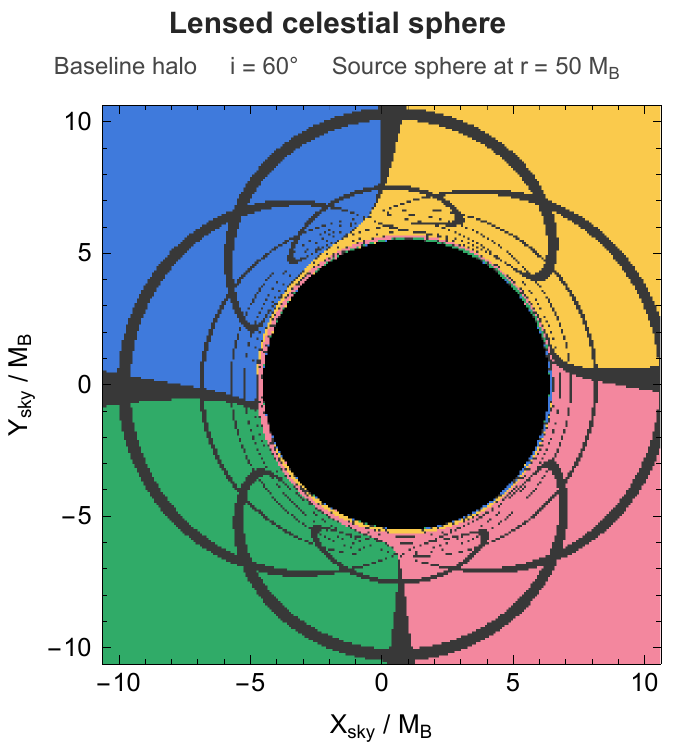}
\caption{Lensed image of the colored source sphere for the baseline halo at $i=60^\circ$.
Each color identifies a source direction and the central black region is the capture shadow.
This close view resolves the distortion of the angular grid near the shadow edge.}
\label{fig:lensedsky}
\end{figure}

A structured background also reveals what happens to the rays just outside the shadow.
In Fig.~\ref{fig:lensedsky}, we show the baseline halo against a sphere at $r_{\rm s}=50M_{\rm B}$, divided into four colored quadrants with a $30^\circ$ grid and a white marker opposite the observer.
For each screen pixel, we trace a null ray backward from infinity using the separated radial and polar equations and the azimuthal first integral in Eq.~\eqref{new:first}.
Because the polar potential is that of Kerr, the scheme reduces to two radial quadratures per ray, namely, the elapsed Mino time and the radial part of the azimuthal advance, followed by the integration of the Kerr angular motion over that Mino time (App.~\ref{app:raytrace}).
For rays that turn, we record the angular position of the outward crossing of the source sphere on the return leg, whereas captured rays are colored black.
It is observed that narrow, repeated grid arcs accumulate close to the capture boundary, where neighboring screen directions can reach widely separated parts of the source.

\begin{figure}[!htbp]
\centering\includegraphics[width=0.70\linewidth]{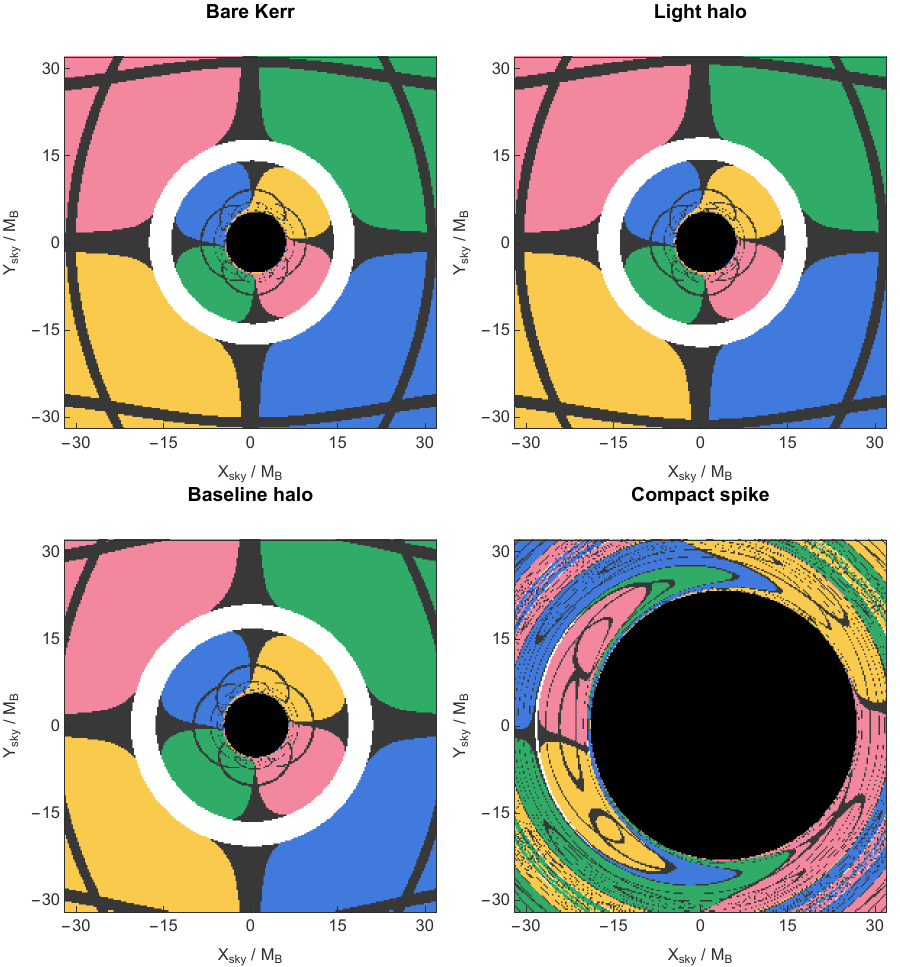}
\caption{Bare Kerr and three halos viewed at $i=60^\circ$ with $a/M_{\rm B}=0.5$.
All four panels use the same physical screen scale, the same $257\times257$ pixel grid and the same illumination at $r_{\rm s}=50M_{\rm B}$.
The model parameters are given in Tab.~\ref{tab:lensimages}.
The size of the black silhouette and the displacement of a given background grid line can therefore be compared directly across panels.}
\label{fig:matchedsky}
\end{figure}

In Fig.~\ref{fig:matchedsky}, we compare the four metrics on the same screen, $-32M_{\rm B}\le X_{\rm sky},Y_{\rm sky}\le32M_{\rm B}$, with the same source sphere and orientation.
While the light halo enlarges the shadow diameter by only $0.60\%$, raising the halo mass from $M_{\rm B}$ to $10M_{\rm B}$ at fixed slope and scale increases the enlargement to $6.24\%$.
The compact spike has the same halo mass as the baseline, but it produces a diameter $4.462$ times the bare Kerr value and a capture area $19.91$ times as large.
Nonetheless, the visible photon orbits in these four panels remain at the same radii in central-mass units.

\begin{table}[!htbp]
\centering
\begin{tabular}{lrrrrrrrr}
\toprule
Model & $M_{\rm H}/M_{\rm B}$ & $\alpha$ & $r_{\rm SP}/M_{\rm B}$ & $\sqrt{\mathcal C}$ & $D_{\rm area}/M_{\rm B}$ & $\delta_{+}$ & $\delta_{-}$ & $\bar\delta$\\
\midrule
Bare Kerr     & 0  & $\cdots$ & $\cdots$ & 1.0000 & 10.296 & $0^\circ$       & $0^\circ$ & $0^\circ$\\
Light halo    & 1  & $1/2$    & $10^4$   & 1.0060 & 10.357 & $0.54^\circ$    & $0.54^\circ$ & $0.57^\circ$\\
Baseline halo & 10 & $1/2$    & $10^4$   & 1.0624 & 10.938 & $5.65^\circ$    & $5.61^\circ$ & $5.94^\circ$\\
Compact spike & 10 & $2/3$    & $8$      & 4.4622 & 45.944 & $103.40^\circ$  & $71.91^\circ$ & $73.6^\circ$\\
\bottomrule
\end{tabular}
\caption{Shadow size and angular remapping for the images in Fig.~\ref{fig:matchedsky}.
The angles $\delta_{+}$ and $\delta_{-}$ are the great-circle separations on the source sphere between the halo and bare Kerr endpoints for the same screen rays $(X_{\rm sky},Y_{\rm sky})=(+30,0)M_{\rm B}$ and $(-30,0)M_{\rm B}$, respectively.
The last column is the median separation over all pixels that escape in both metrics (Fig.~\ref{fig:shiftmaps}).}
\label{tab:lensimages}
\end{table}

\begin{figure}[!htbp]
\centering\includegraphics[width=0.72\linewidth]{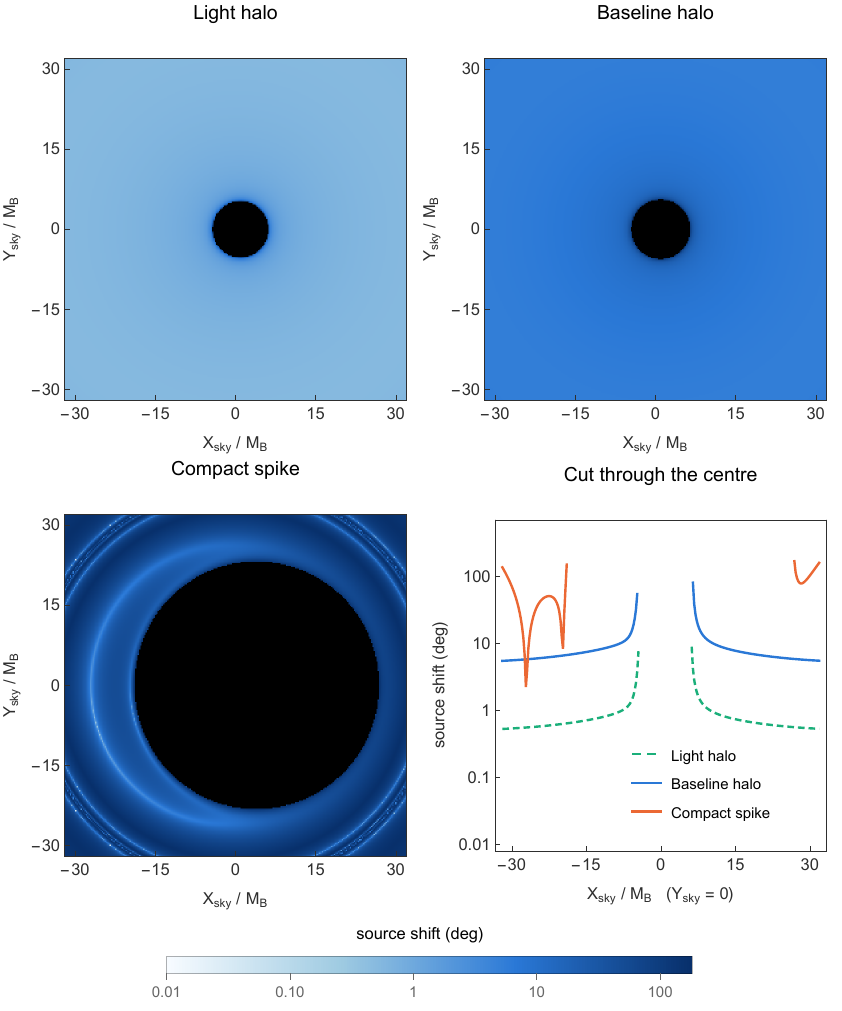}
\caption{Great-circle angle on the source sphere between the endpoints of the same screen ray in each halo and in bare Kerr, for the screen and source of Fig.~\ref{fig:matchedsky}.
Black pixels are captured in at least one of the two metrics.
The last panel is the cut along $Y_{\rm sky}=0$; its gaps are the captured directions.}\label{fig:shiftmaps}
\end{figure}

The illuminated part of the image carries information beyond the scale of the shadow, because an escaping ray also accumulates polar and azimuthal phase while crossing the halo.
At the fixed screen position $(30,0)M_{\rm B}$, the source direction moves from the Kerr value by $0.54^\circ$, $5.65^\circ$, and $103.40^\circ$ for the light, baseline, and compact halos, respectively, and the opposite side of the screen gives $71.91^\circ$ in the compact case, as shown in Tab.~\ref{tab:lensimages}.
In Fig.~\ref{fig:shiftmaps}, we extend these two probes to the whole screen.
For the light and baseline halos, the shift is nearly uniform, with medians of $0.57^\circ$ and $5.94^\circ$ and $90\%$ of the pixels below $0.80^\circ$ and $8.4^\circ$.
It rises sharply only within a few $M_{\rm B}$ of the shadow edge, where the rays wind around the photon region.
On the contrary, for the compact spike, the median shift is $73.6^\circ$, and the map is organized in rings around the shadow.
The reason is that, on this screen, the compact spike is probed only out to $|X_{\rm sky}|/\sqrt{\mathcal C}\simeq7.2M_{\rm B}$ in matching units, just outside its critical curve, whose area-equivalent radius is $5.15M_{\rm B}$ in those units, so that every escaping ray passes close to the photon region.

\begin{figure}[!htbp]
\centering\includegraphics[width=0.95\linewidth]{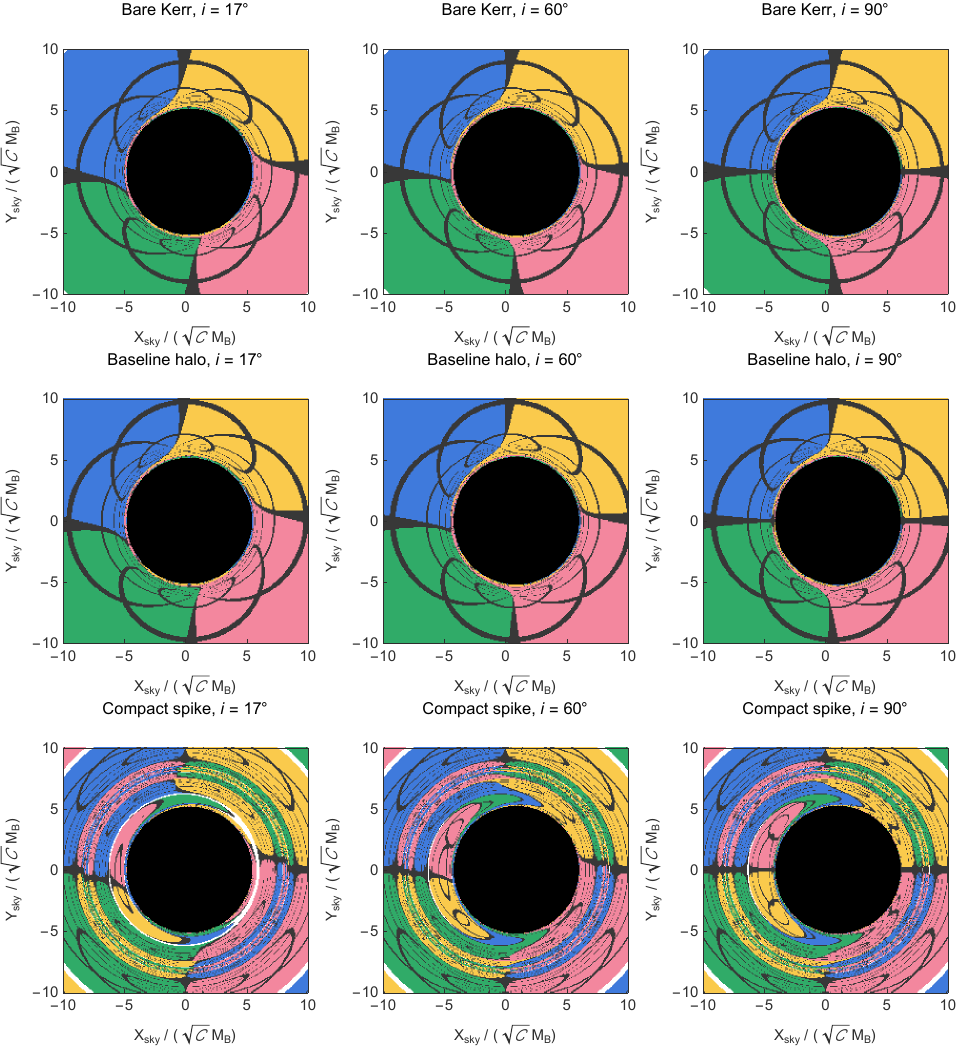}
\caption{Lensed source sphere for bare Kerr (top), the baseline halo (middle) and the compact spike (bottom) at $i=17^\circ$, $60^\circ$ and $90^\circ$, with $a/M_{\rm B}=0.5$ and $r_{\rm s}=50M_{\rm B}$.
Each screen has half width $10\sqrt{\mathcal C}M_{\rm B}$ and $257\times257$ pixels, so that corresponding pixels carry the same conserved $\xi$ and $\eta$ in the matching time.
The shadows coincide pixel by pixel, as required by Proposition~\ref{prop:dilation}, and the differences in the background arise only outside the cavity.}\label{fig:scaledscreens}
\end{figure}

The shift maps compare rays at the same physical screen position.
On the other hand, Proposition~\ref{prop:dilation} suggests a second comparison, at the same position on screens rescaled by $\sqrt{\mathcal C}$.
According to Eq.~\eqref{new:screen}, the corresponding pixels then carry the same conserved $\xi$ and $\eta$ in the matching time, so that the rays in the halo and in Kerr have the same orbit equations inside the cavity and differ only through the parts of their paths outside $r_{\rm in}$.
In Fig.~\ref{fig:scaledscreens}, we show the three models in this way at $i=17^\circ$, $60^\circ$, and $90^\circ$.
The captured pixels coincide exactly, namely, $13603$, $13754$, and $13783$ of the $66049$ pixels at the three inclinations, for all three models.
Moreover, the background pattern is nearly identical for the baseline halo and bare Kerr, but it is strongly rearranged for the compact spike, whose rays cross a deep and steep redshift profile between the cavity and the source sphere.
Therefore, in this regime, the images separate the two imprints of the halo, as the shadow measures $\sqrt{\mathcal C}$ alone, while the lensed background measures the propagation through the halo.
We note that these angles measure the remapping of the prescribed pattern on the source sphere, whereas the angular size measured by a distant observer scales as $D_{\rm area}/r_o$.
Predicting the brightness of an accreting system would additionally require the plasma emissivity and radiative transfer along these rays.

So far, the photon orbits that shape the images reside in the cavity.
We now turn to the opposite case and trace the rays for the two spikes of Fig.~\ref{fig:overlap}, which cover the retrograde light ring.
One might expect the image to follow the shadow, whose edge moves by a few percent only.
As shown below, the change of the image is far more pronounced.
For comparison, we also consider a spike with the same $M_{\rm H}=6.7M_{\rm B}$, $\alpha$ and $r_{\rm SP}$, whose inner edge is moved out to $r_{\rm in}=6M_{\rm B}$.
All photon orbits of the hole then reside in the cavity, and the halo does not hold any of its own.
The spin $a/M_{\rm B}=0.78$ and the inclination $i=90^\circ$ are the same in all cases, so that the only difference is whether the matter reaches the photon orbits.

\begin{figure}[!htbp]
\centering\includegraphics[width=\linewidth]{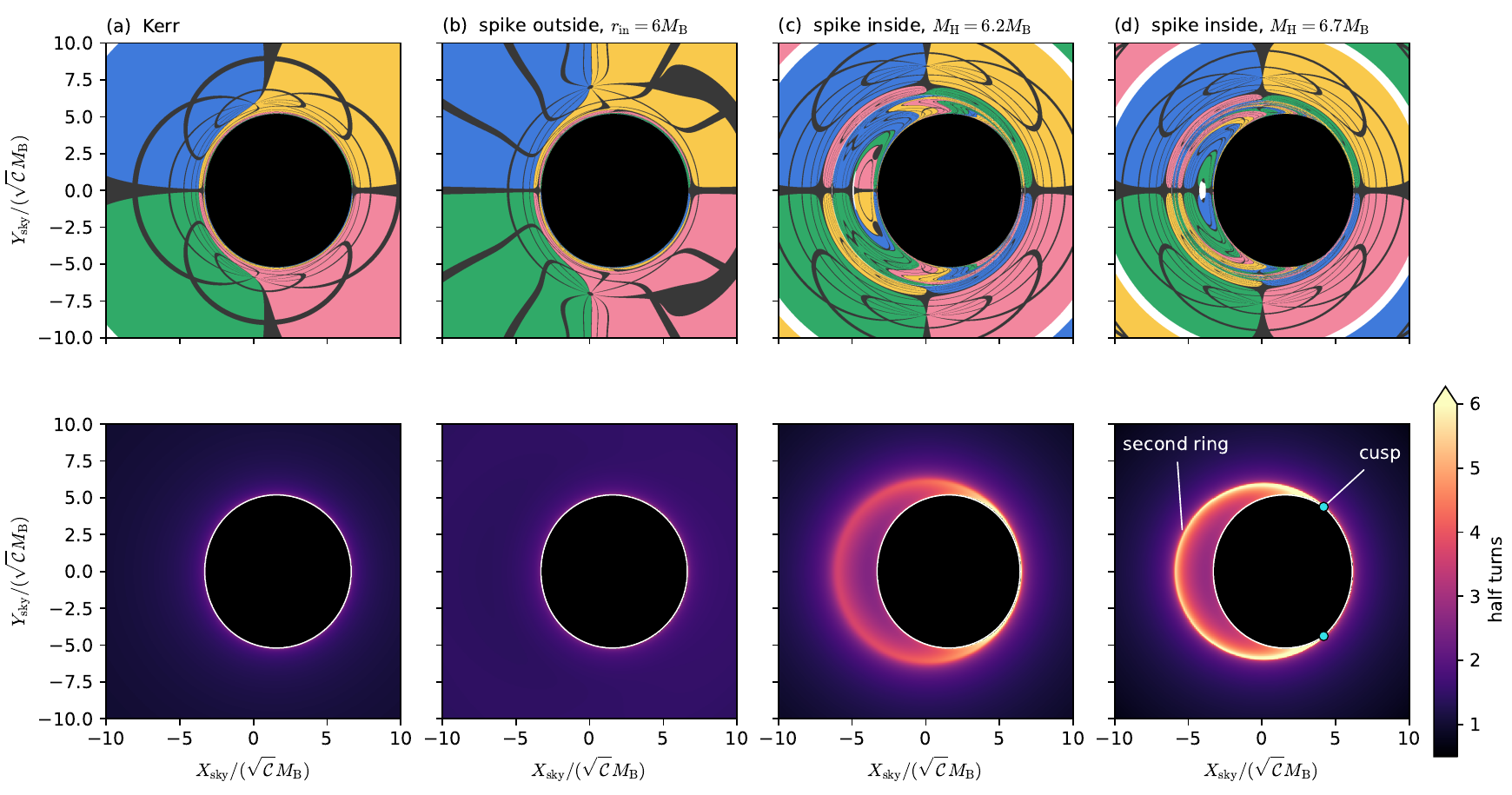}
\caption{The image when the spike reaches the photon orbits, for $a/M_{\rm B}=0.78$ and $i=90^\circ$, on screens rescaled by $\sqrt{\mathcal C}$ with the retrograde side on the right.
Upper panels: the colored source sphere at $r_{\rm s}=50M_{\rm B}$ for (a) Kerr, (b) a spike of mass $6.7M_{\rm B}$ outside the photon orbits, and (c), (d) the two spikes of Fig.~\ref{fig:overlap}, which cover the retrograde light ring.
Lower panels: number of half turns swept by the light, with the edge of the shadow in white.
In panel (d), the second ring leaves the shadow at the cusp.
The panels have $1025\times1025$ pixels.}
\label{fig:overlapimage}
\end{figure}

The results are presented in Fig.~\ref{fig:overlapimage}, where the lower panels show the number of half turns, namely, the angle swept by the angular motion of Eq.~\eqref{app:sphere} between the observer and the source, divided by $\pi$.
When the spike stays outside, the captured pixels coincide with those of Kerr without exception, as required by Proposition~\ref{prop:dilation}, and the number of half turns rises steeply only next to the edge.
On the contrary, when the spike covers the retrograde light ring, a second ring appears outside the shadow.
It coincides with the edge of the shadow on the retrograde side and passes around the prograde side at a distance.
For the heavier spike, it intersects the equator of the screen at $X_{\rm sky}=-5.86\sqrt{\mathcal C}M_{\rm B}$, where the light sweeps $5.5$ half turns, whereas the shadow ends at $-3.31\sqrt{\mathcal C}M_{\rm B}$.
The region in which the light sweeps more than three half turns covers $0.3\%$ of the area of the shadow in Kerr and $0.5\%$ when the spike stays outside, but $53\%$ and $48\%$ for the two spikes that reach the photon orbits.
In the upper panels, this region is filled with additional, strongly distorted copies of the background.

\begin{figure}[!htbp]
\centering\includegraphics[width=\linewidth]{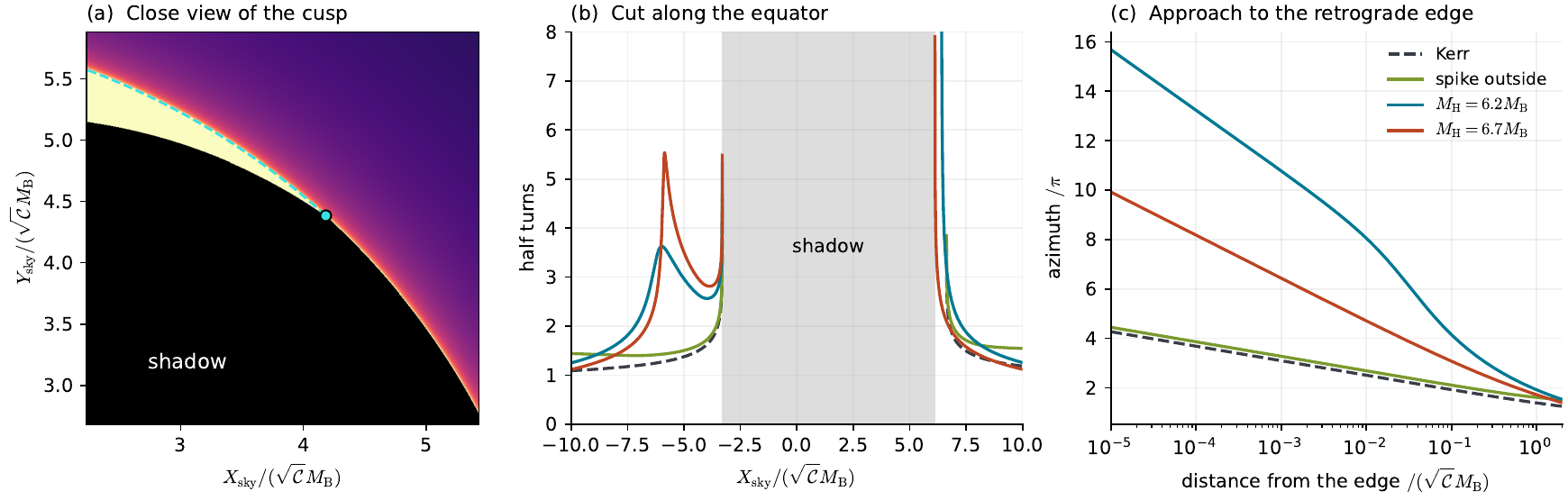}
\caption{The second ring and the edge of the shadow, for the models of Fig.~\ref{fig:overlapimage}.
(a) Number of half turns near the cusp (dot) of the spike with $M_{\rm H}=6.7M_{\rm B}$, on the color scale of Fig.~\ref{fig:overlapimage}; the dashed curve is the critical curve of the outer photon orbit, calculated separately from Eq.~\eqref{img:envelope}.
(b) Number of half turns along $Y_{\rm sky}=0$; the gray band is the shadow of the same spike.
(c) Azimuth swept by the light near the retrograde edge, as a function of the distance to the edge.
The slopes give the factors $e^{\gamma}$ quoted in the text.}
\label{fig:overlaprings}
\end{figure}

The second ring and the cusp have the same origin.
At the cusp, two photon orbits compete for the edge of the shadow.
Beyond this point, the inner orbit takes over the edge, but the outer one does not disappear.
As it now lies outside the shadow, it can be seen as a separate ring, as shown in panel (a) of Fig.~\ref{fig:overlaprings}.
Between the two, the light passes the outer orbit, turns around at the inner one, and lingers near the outer one again on its way out.
To be specific, for the heavier spike, the outer orbit persists from the cusp at $\psi=41.45^\circ$ to $\psi=69.7^\circ$, while its radius decreases from $8.61M_{\rm B}$ to $7.44M_{\rm B}$.
Along this arc, the number of half turns grows without bound.
Beyond it, the halo no longer holds the light, but it still delays its escape, and the ring continues around the prograde side with a finite number of half turns.
For the lighter spike, there is no second photon orbit and no cusp, and the ring is a smooth band throughout.
By increasing the mass at a fixed shape, it is found that the cusp appears at $M_{\rm H}=6.39M_{\rm B}$, which is below the static threshold $6.79M_{\rm B}$ for a photon sphere in the halo.

It is instructive to compare these results with the toy model of~\cite{agr-strong-lensing-shadow-35}, where the dark matter forms an infinitesimally thin shell.
There, the photon orbits split into two disconnected branches, inside and outside the shell, and the cusp is located by requiring that the two orbits share the same impact parameters.
In terms of the thermodynamic analogy, this is the Maxwell condition, and the excluded unstable orbits correspond to the metastable states.
The cusp of the present spike satisfies the same condition, with $(\xi_{\rm c},\eta_{\rm c})=(-4.183M_{\rm B},\,43.84M_{\rm B}^2)$ at both radii.
However, as the matter is now distributed continuously, the two branches are no longer disconnected.
It was anticipated in~\cite{agr-strong-lensing-shadow-35} that they would then be joined, probably by a branch of stable orbits.
Indeed, we find precisely one such branch, which extends from $4.64M_{\rm B}$ to $7.44M_{\rm B}$ inside the matter and connects the two unstable ones without interruption.
Its endpoints, where a stable and an unstable orbit merge, play the role of the limits of metastability.
In particular, the arc of the second ring between $\psi=41.45^\circ$ and $69.7^\circ$ consists of the metastable orbits, and it ends where they cease to exist.

The ray tracing thus shows explicitly the lensing pattern attached to the cusp, which was referred to as the eyelash in the literature~\cite{agr-strong-lensing-shadow-19,agr-strong-lensing-shadow-35,agr-strong-lensing-shadow-review-03}.
It also adds two features to this picture.
First, only the orbits of the outer branch can be seen in this way, since the metastable orbits of the inner one are hidden behind the outer barrier.
Second, the pattern does not terminate together with the metastable orbits, but continues as a ring of finite winding around the entire prograde side.

The edge of the shadow itself also looks different.
Close to a light ring, each additional half turn brings the image of a given source closer to the edge by a factor $e^{\gamma}$~\cite{agr-strong-lensing-shadow-71,agr-strong-lensing-correlator-07}, where $\gamma$ is determined by the metric at the light ring alone, as shown in App.~\ref{app:raytrace}.
Therefore, as long as the light ring lies in the cavity, not only the shape of the shadow but also the relative spacing of the adjacent photon rings is that of Kerr, no matter how massive the halo is.
In the present case, one finds $e^{\gamma}=49.8$ at the retrograde edge for both Kerr and the spike outside.
On the other hand, this factor drops to $2.56$ and $3.74$ for the spikes with $M_{\rm H}=6.2M_{\rm B}$ and $6.7M_{\rm B}$.
In other words, the higher-order images, which are squeezed into an extremely thin layer in Kerr, are spread over a visible part of the screen.
Physically, the gravity of the surrounding matter nearly balances the outward decrease of the barrier, so that the light lingers over a wide range of radii instead of a sharply defined one.
At the prograde edge, whose light ring remains in the vacuum, $e^{\gamma}=5.51$ in all four cases.

We note that a second ring by itself does not imply that the matter covers the photon orbits of the hole.
Indeed, the compact spike of Fig.~\ref{fig:scaledscreens} also comes close to holding photons, and a ring surrounds its shadow, but it is detached from the shadow at every angle, and the shadow remains that of Kerr.
What distinguishes the present case is that the ring merges with the edge of the shadow, and the point where they part is the cusp.
As the maps show the paths of the light rather than its intensity, the brightness of the ring depends on the emission near the hole.

\section{Concluding remarks}\label{sec:conc}
To summarize, in this work, we continued the rotating Einstein-cluster construction of~\cite{agr-dark-matter-085} for a black hole surrounded by a DM spike.
The study was motivated by the possibility that a spike can affect both the precession of orbits and the appearance of the black hole, through its mass, redshift, and angular momentum.
The metric is analytic and separable, which is what makes the present analysis feasible.
To be specific, it retains a Carter constant and the exact Kerr cavity of the earlier construction, so that the geodesic observables can be evaluated by quadrature.
The radial pressure tends to zero at the cavity edge and at infinity, and finite spin gives rise to a radial stress within the halo.
Moreover, the effective source satisfies the null, weak, and strong energy conditions in all the configurations examined, although the dominant energy condition is violated near the inner edge for rapid spin.
It is found that these properties can be understood analytically.
To be specific, the matter lags behind the ZAMOs at a velocity set by the enclosed angular momentum, no matter how dense the halo is, so that a violation can only arise from the terms quadratic in the spin.
The latter become important when a part of the halo is close to being trapped.
In an extended halo, the energy density then turns negative next to the rotation axis, once the spin parameter exceeds roughly one third of the smallest critical impact parameter in the cavity time, whereas for a compact spike the null condition fails first in the outer tail.
By choosing the dragging coefficient in Eq.~\eqref{new:Y}, we preserve the radial profile of the gravitomagnetic field of the hole in the cavity time at linear order in spin.
At finite spin, the same coefficient cancels the divergent angular momentum term and gives $J_\infty=aM_{\rm B}/\sqrt{\mathcal C}$ in the time normalized at infinity.
Equivalently, the redshift-weighted angular momentum $J(r)e^{I(r)}$ is the same on every sphere at this order.
We note that a halo that carries no angular momentum is a different, equally admissible assumption, and the two are compared at finite spin here only through the photon orbits in the halo.
Besides, the effective fluid has anisotropic principal pressures and a meridional shear, and the scalar wave equation loses its ordinary multiplicative separability at second order in spin.

The analysis of frame dragging leads to a simple physical picture.
Contrary to the intuition that a massive halo strengthens the dragging, it weakens the one seen from infinity.
At linear order in spin, it is found that the ZAMO angular velocity seen from infinity is the Kerr dipole with the asymptotic angular momentum at every radius, so that the halo acts on it only through the redshift of the current dipole of the hole.
On the other hand, the proper precession of a supported gyroscope depends on both seed functions, and the fractional nodal precession measures the effective mass $M_{\rm eff}=me^{2I}$ through the orbital period.
In principle, therefore, the combination of these measurements might break the degeneracy between the spin, the enclosed mass, and the redshift.
At large radius, the residual spin-squared stress gives rise to a fractional nodal precession proportional to $r^{-1}$, which eventually exceeds the $r^{-3/2}$ Lense-Thirring term, where the crossover estimate applies as long as it lies within the far-zone regime.

Regarding the black hole images, the capture curve provides a complementary probe of the cavity redshift.
We have proved that, when the visible critical orbits lie in the cavity and encounter no competing barrier in the halo, the critical curve is the Kerr curve enlarged by $\sqrt{\mathcal C}$.
In other words, the shadow then measures the redshift but not the halo profile.
This outcome lies between the two naive expectations mentioned in the introduction, as the shadow is larger than that of the bare hole but always smaller than that of a hole with the total mass.
Moreover, an observer who infers the mass from orbits beyond some twenty gravitational radii finds the shadow of the present spikes too small.
For Sgr~A*, an extended spike allowed by the stellar orbits is out of reach, whereas the agreement between the shadow and the orbits limits a compact halo hidden inside the orbit of S2 to roughly one or two tenths of the mass of the hole.
In particular, we have found that the circular photon orbits of the static cluster lie where $r=3m(r)$, that they appear in stable and unstable pairs, and that the unstable one sets the shadow edge when $m<M_{\rm B}e^{I}$ there.
For an edge at the prograde ISCO, the visible orbits leave the cavity above $a/M_{\rm B}\simeq0.64$ to $0.78$, depending on the inclination, and the shape departs by about $1\%$ at $a/M_{\rm B}=0.9$.
The compact spike studied here lies just below the static photon-sphere threshold, and a modest increase of its mass gives rise to a halo photon sphere that changes the shape of the shadow by more than $10\%$.
At finite spin, the condition becomes $3m/r=1\pm2\sqrt3J(r)/r^2$ at linear order, so that the retrograde photons are held first, and the splitting between the two thresholds measures the angular momentum enclosed by the orbit.

Moreover, the halo takes over the shadow gradually, starting from the retrograde side, and the critical curve exhibits a cusp where the controlling photon orbit jumps between the cavity and the halo.
When the matter extends across the retrograde light ring, the width relative to the height decreases by $2.30\%$ in an example with a smooth shadow and by $5.12\%$ in one with a cusp.
In the latter case, both competing photon orbits lie inside the matter, although the static seed with the same inner edge has $r>3m$ throughout the halo.
In our view, this cusp is the most distinctive imprint of the matter, as it can also be recognized in the lensed image.
The mechanism is the one found earlier for a thin rotating shell of dark matter~\cite{agr-strong-lensing-shadow-35}, where the transition between two branches of unstable photon orbits is determined by a Maxwell construction, in analogy with a thermodynamic phase transition.
The present results show that the cusp does not rely on the idealization of an infinitesimally thin shell.
For a continuous spike, the two branches are connected by one of stable orbits, as anticipated there, and the metastable orbits, which do not contribute to the edge of the shadow, become visible in the image.
To be specific, it is found that a second photon ring leaves the shadow at the cusp and passes around its prograde side, while the images next to the retrograde edge approach it by a factor of merely $3.7$ per half turn, compared with $50$ in Kerr.
A spike of the same mass that stays outside the photon orbits shows none of these features, and even the spacing of its innermost photon rings is exactly that of Kerr.
Therefore, the image tells whether the matter reaches the photon orbits, which the size of the shadow alone cannot.
Also, the ray tracing of a source sphere probes the propagation outside the cavity.
Relative to bare Kerr, the baseline and compact halos displace the source direction at $(X_{\rm sky},Y_{\rm sky})=(30,0)M_{\rm B}$ by $5.65^\circ$ and $103.40^\circ$, respectively, with median shifts over the screen of $5.9^\circ$ and $74^\circ$.
On screens rescaled by $\sqrt{\mathcal C}$, the shadows coincide pixel by pixel, and the remaining differences in the lensed background isolate the propagation through the halo.

These findings are consistent with the existing results for static environments, where the overall redshift was also identified as the main imprint of the halo~\cite{agr-BH-spectroscopy-024,agr-BH-spectroscopy-068}.
As for the scope of the present approach, the quadrature and the finite-spin construction extend to tabulated mass profiles satisfying the regularity conditions of Sec.~\ref{sec:rotating}, while the far-zone stress bounds and frequency expansion additionally assume the outer falloff specified in App.~\ref{app:tail}.
However, the microscopic particle or wave distribution that realizes the effective stresses and its dynamical stability remain to be determined.
In our view, it is rather inviting to explore these aspects, as well as the brightness distribution that results when the metric is combined with an emission model.
Further studies along this direction are in progress.

\section*{Acknowledgements}
We also gratefully acknowledge the financial support from Brazilian agencies Funda\c{c}\~ao de Amparo \`a Pesquisa do Estado de S\~ao Paulo (FAPESP), Funda\c{c}\~ao de Amparo \`a Pesquisa do Estado do Rio de Janeiro (FAPERJ), Conselho Nacional de Desenvolvimento Cient\'{\i}fico e Tecnol\'ogico (CNPq), and Coordena\c{c}\~ao de Aperfei\c{c}oamento de Pessoal de N\'ivel Superior (CAPES).
A part of this work was developed under the project Institutos Nacionais de Ci\^{e}ncias e Tecnologia - F\'isica Nuclear e Aplica\c{c}\~{o}es (INCT/FNA) Proc. No. 408419/2024-5.
This research is also supported by the Center for Scientific Computing (NCC/GridUNESP) of S\~ao Paulo State University (UNESP).

\appendix

\section{Construction of the rotating metric, step by step}\label{app:construction}
In this appendix, we collect the inherited spherical relations and the algebra behind Sec.~\ref{sec:rotating}.
Besides the derivation given here, each identity was also checked by computer algebra.

\paragraph*{Spherical cluster relations.}
For reference, the functions in Eq.~\eqref{qmassFunc} obey the following relations of the Einstein cluster in the limit $a=0$.
In the notation of Eq.~(1) of Ref.~\cite{agr-dark-matter-085}, the line element is
\bqn
ds_0^2 &=& \left(-1+\frac{f(r)}{r^2}\right)dt^2+\frac{dr^2}{1-2m(r)/r}+r^2d\Omega^2 .\label{MSansatz}
\eqn
Here $r$ is the areal radius, $m(r)$ is the enclosed mass including the central black hole, and $d\Omega^2=d\theta^2+\sin^2\theta\,d\phi^2$.
The squared lapse $f_{\ast}$ and radial function $g_{\ast}$ are defined in Eq.~\eqref{qmassFunc}.
For an anisotropic fluid in the static limit, $T^\mu{}_\nu=\mathrm{diag}(-\rho_s,p_r,p_t,p_t)$, the $tt$ and $rr$ components of Einstein's equations read
\bqn
8\pi\rho_s=\frac{1-g_{\ast}-rg_{\ast}'}{r^2},\qquad
8\pi p_r=\frac{g_{\ast}-1}{r^2}+\frac{g_{\ast} f_{\ast}'}{r f_{\ast}},\label{staticG}
\eqn
and $\nabla_\mu T^\mu{}_r=0$ gives the anisotropic hydrostatic balance equation
\bqn
p'_r=-\frac{f_{\ast}'}{2f_{\ast}}(\rho_s+p_r)+\frac{2}{r}(p_t-p_r).\label{TOVaniso}
\eqn
In Eq.~\eqref{TOVaniso}, the two angular Christoffel symbols $\Gamma^\theta{}_{\theta r}=\Gamma^\phi{}_{\phi r}=1/r$ give the pressure-difference term, and $\Gamma^t{}_{tr}=f_{\ast}^\prime/(2f_{\ast})$ gives the gravitational one.
By substituting $g_{\ast}=1-2m/r$, the density equation in Eq.~\eqref{staticG} becomes $2m^\prime/r^2=8\pi\rho_s$.
Following Einstein and the black hole construction of Cardoso {\it et al.}, we take $p_r=0$ in the static seed, because the particles move on circular orbits with randomly oriented orbital planes~\cite{agr-dark-matter-088,agr-BH-spectroscopy-024}.
By combining the radial-pressure equation in Eq.~\eqref{staticG} with Eq.~\eqref{TOVaniso}, one obtains
\bqn
\frac{f_{\ast}'}{f_{\ast}}=\frac{2m}{r(r-2m)},\qquad
\rho_s = \frac{m'}{4\pi r^2},\qquad p_t=\frac{r f_{\ast}'}{4f_{\ast}}\rho_s=\frac{m\rho_s}{2(r-2m)} .\label{asymRho}
\eqn
Physically, it is the positive tangential pressure that supports the cluster against gravity, and as a result, the source is anisotropic.

By substituting $f_{\ast}=1-2q/r$ into Eq.~\eqref{asymRho}, one obtains $(\ln f_{\ast})'=2(q-rq')/[r(r-2q)]$ and, on equating the two expressions for this derivative, $q-rq'=m(r-2q)/(r-2m)$.
By solving for $q'$ and using $f'=2q+2rq'$, one obtains both forms of Eq.~\eqref{relfB}.

\paragraph*{Inversion of the Killing block.}
In the coordinates $(t,\phi)$, the inverse metric of Eq.~\eqref{new:inverse} reads
\bqn
\Sigma\,g^{AB}=-\frac{u^Au^B}{\Delta_f}+\frac{w^Aw^B}{\sin^2\theta},\qquad u=(r^2+a^2,\mathcal Y),\quad w=(a \sin^2\theta,1),\label{appA:ginv}
\eqn
and $\Sigma g^{rr}=\Delta_B$, $\Sigma g^{\theta\theta}=1$, with no mixed components.
By denoting the components of the one-forms in Eq.~\eqref{dualforms} by $\tilde u=(1,-a \sin^2\theta)/H$ and $\tilde w=(-\mathcal Y,r^2+a^2)/H$,
one finds
\begin{align}
\tilde u\cdot u&=\frac{r^2+a^2-a \mathcal Y\sin^2\theta}{H}=1,&
\tilde u\cdot w&=\frac{a \sin^2\theta-a \sin^2\theta}{H}=0,\nonumber\\
\tilde w\cdot u&=\frac{-\mathcal Y(r^2+a^2)+(r^2+a^2)\mathcal Y}{H}=0,&
\tilde w\cdot w&=\frac{r^2+a^2-a \mathcal Y\sin^2\theta}{H}=1.\label{appA:dual}
\end{align}
It is straightforward to show that, for any two linearly independent vectors with dual one-forms, the inverse of $\alpha\,u\otimes u+\beta\,w\otimes w$ is $\alpha^{-1}\tilde u\otimes\tilde u+\beta^{-1}\tilde w\otimes\tilde w$.
By substituting $\alpha=-1/(\Sigma\Delta_f)$ and $\beta=1/(\Sigma \sin^2\theta)$, one obtains
\bqn
g_{AB}=\Sigma\left(-\Delta_f\tilde u_A\tilde u_B+\sin^2\theta\tilde w_A\tilde w_B\right),\label{appA:g}
\eqn
whose components are Eq.~\eqref{new:block}.
Since the matrix with rows $\tilde u$ and $\tilde w$ has determinant $((r^2+a^2)-a \mathcal Y\sin^2\theta)/H^2=1/H$, one has $\det g_{AB}=-\Sigma^2\Delta_f \sin^2\theta/H^2$.
As a result, together with $g_{rr}=\Sigma/\Delta_B$ and $g_{\theta\theta}=\Sigma$, this is Eq.~\eqref{Mansatz} and gives $\sqrt{-g}$ in Eq.~\eqref{new:det}.

\paragraph*{Static limit and cavity.}
We first note that reversing the axis, $\phi\to-\phi$, together with $a\to-a$ maps Eq.~\eqref{new:inverse} into itself if $\mathcal Y\to-\mathcal Y$, so that $\mathcal Y$ is odd in $a$ at fixed seed.
At $a=0$, $\mathcal Y=0$ and $H=\Sigma=r^2$, so Eq.~\eqref{new:block} gives $g_{tt}=-\Delta_f/r^2$, $g_{t\phi}=0$ and $g_{\phi\phi}=r^2 \sin^2\theta$, with $\Delta_f=r^2f_{\ast}$ and $\Delta_B=r^2g_{\ast}$ as in Eq.~\eqref{MSansatz}.
For $r\le r_{\rm in}$, $f_{\ast}=g_{\ast}=1-2M_{\rm B}/r$ and $\mathcal Y=a$ give $\Delta_f=\Delta_B=\Delta_K$ and $H=\Sigma$, and Eq.~\eqref{new:block} becomes $g_{tt}=-1+2M_{\rm B}r/\Sigma$, $g_{t\phi}=-2aM_{\rm B}r \sin^2\theta/\Sigma$ and $g_{\phi\phi}=\sin^2\theta((r^2+a^2)+2a^2M_{\rm B}r \sin^2\theta/\Sigma)$, the Kerr metric.

\paragraph*{Slow-rotation expansion of the dragging rate.}
The denominator of Eq.~\eqref{new:omega} is
\bqn
(r^2+a^2)^2-a^2\Delta_f \sin^2\theta=r^4+a^2r^2(2-f_{\ast} \sin^2\theta)+a^4(1-\sin^2\theta)=r^4\left[1+O(a^2)\right],\label{appA:den}
\eqn
and the numerator is Eq.~\eqref{new:omeganum}.
Since $\mathcal Y=ay_1+O(a^3)$, the term $a^2(\mathcal Y-a)$ is $O(a^3)$, which gives Eq.~\eqref{new:omegalin}.
For the restricted continuation, $y_1=1$, so that $\omega_t=a(1-f_{\ast})/r^2=2aq/r^3$ at this order, which changes sign with $q$.
On the other hand, for Eq.~\eqref{new:Y}, $y_1-f_{\ast}=2M_{\rm B}/r$, and Eq.~\eqref{new:dipolecond} holds at every radius.

\paragraph*{Far field and asymptotic charges.}
At large radius, we denote $x=1/r$ and write Eq.~\eqref{Uasym} as $f_{\ast}=\mathcal C(1-2M_\infty x+u_2x^2+\cdots)$.
One then finds
\bqn
\mathcal Y&=&a\mathcal C+2a(M_{\rm B}-\mathcal CM_\infty)\,x+O(x^2),\qquad
\Delta_f=\mathcal C r^2-2\mathcal CM_\infty r+O(1),\nonumber\\
H&=&r^2+a^2(1-\mathcal C \sin^2\theta)+O(x),\qquad
\frac{\Sigma}{H^2}=x^2\left[1+a^2(\cos^2\theta-2+2\mathcal C \sin^2\theta)x^2+O(x^3)\right].\label{appA:far}
\eqn
By inserting these expansions and Eq.~\eqref{new:cancel} into Eq.~\eqref{new:block}, one obtains
\bqn
g_{tt}=-\mathcal C+\frac{2\mathcal CM_\infty}{r}+O(r^{-2}),\qquad
g_{t\phi}=-\frac{2aM_{\rm B} \sin^2\theta}{r}+O(r^{-2}),\qquad
g_{\phi\phi}=r^2 \sin^2\theta\left[1+O(r^{-2})\right],\label{appA:block}
\eqn
and $g_{rr}=\Sigma/\Delta_B=1+2M_\infty/r+O(r^{-2})$.
In the time $T=\sqrt{\mathcal C}\,t$, $g_{TT}=g_{tt}/\mathcal C$ and $g_{T\phi}=g_{t\phi}/\sqrt{\mathcal C}$, which is Eq.~\eqref{new:charges}.
In other words, without the cancellation in Eq.~\eqref{new:cancel}, $g_{t\phi}$ would approach the constant in Eq.~\eqref{oldfar}.

\paragraph*{Junction orders.}
At $r=r_{\rm in}+x$, Eq.~\eqref{proSce1ISO} gives $m-M_{\rm B}=\beta x^2+O(x^3)$ and $M_{\rm B}-q=\beta x^3/[3(r_{\rm in}-2M_{\rm B})]+O(x^4)$.
Therefore, $\Delta_B-\Delta_K=-2r(m-M_{\rm B})=O(x^2)$, while $\Delta_f-\Delta_K=2r(M_{\rm B}-q)=O(x^3)$ and $\mathcal Y-a=2a(M_{\rm B}-q)/r=O(x^3)$.
As the tangential components $g_{tt}$, $g_{t\phi}$, $g_{\phi\phi}$, and $g_{\theta\theta}$ depend only on $\Delta_f$, $\mathcal Y$, $(r^2+a^2)$, and $\Sigma$, they agree with Kerr up to and including their second radial derivatives at $r_{\rm in}$.
Moreover, the extrinsic curvature in Eq.~\eqref{junctionCurvatureJump} involves only their first derivatives and the normalization $\sqrt{\Delta_B/\Sigma}$, which is continuous, so that $[K_{ij}]=0$.

\section{Einstein tensor in the orthonormal frame}\label{app:tensor}
In this appendix, we give a finite-spin evaluation of the Einstein tensor that uses only $2\times2$ matrices, ordinary derivatives, and the input profile.
It also furnishes a compact form of the six component field equations.
Let us use the base coordinates $x^i=(r,\theta)$ and the Killing coordinates $y^A=(t,\phi)$.
We set $h_{ij}=\mathrm{diag}(E_b,F_b)=\mathrm{diag}(\Sigma/\Delta_B,\Sigma)$ and write the Killing block of Eq.~\eqref{new:block} as the matrix $\mathsf g=(g_{AB})$.
Here $E_b$ denotes a metric coefficient, and $E=-p_t$ is the particle energy.
The determinants and inverse blocks are
\bqn
-\det\mathsf g&=&\frac{\Sigma^2\Delta_f \sin^2\theta}{H^2},\qquad
w=\sqrt{-\det\mathsf g},\quad L_b=\ln w,\quad P=\sqrt{E_bF_b},\quad
\sqrt{-g}=Pw=\frac{\Sigma^2 \sin\theta}{H}\sqrt{\frac{\Delta_f}{\Delta_B}},\label{new:det}\\
\mathsf g^{-1}&=&\frac{1}{\det\mathsf g}
\begin{pmatrix} g_{\phi\phi}&-g_{t\phi}\\-g_{t\phi}&g_{tt}\end{pmatrix},\qquad
C_i=\mathsf g^{-1}\partial_i\mathsf g,\quad \partial_i L_b=\tfrac12\,{\rm tr}\, C_i .\label{new:fibreInv}
\eqn
These equations use $H>0$ and $0<\theta<\pi$, with the axis understood by continuity.
The full four-dimensional connection has only the following kinds of nonzero coefficients,
\bqn
\Gamma^i{}_{jk}={}^{h}\Gamma^i{}_{jk},\qquad
\Gamma^i{}_{AB}=-\tfrac12h^{ij}\partial_j g_{AB},\qquad
\Gamma^A{}_{iB}=\Gamma^A{}_{Bi}=\tfrac12(C_i)^A{}_B ,\label{new:connections}
\eqn
since the mixed metric components vanish and all derivatives along $y^A$ vanish.
By inserting Eq.~\eqref{new:connections} into $R_{\mu\nu}=\partial_\lambda\Gamma^\lambda{}_{\mu\nu}-\partial_\nu\Gamma^\lambda{}_{\mu\lambda}+\Gamma^\lambda{}_{\mu\nu}\Gamma^\sigma{}_{\lambda\sigma}-\Gamma^\sigma{}_{\mu\lambda}\Gamma^\lambda{}_{\nu\sigma}$, one obtains
\bqn
R_{ij}&=&{}^{h}R_{ij}-\partial_i\partial_jL_b
+{}^h\Gamma^k{}_{ij}\partial_kL_b-\tfrac14{\rm tr}(C_iC_j),\qquad R_{iA}=0,\label{new:Rbase}\\
R_{AB}&=&-\frac1{2Pw}\partial_i(Pw\,h^{ij}\partial_j g_{AB})
+\tfrac12h^{ij}(\partial_i\mathsf g\,\mathsf g^{-1}\partial_j\mathsf g)_{AB}.\label{new:Rkill}
\eqn
For example, the extra trace in $\Gamma^\lambda{}_{i\lambda}$ is $\Gamma^A{}_{iA}=\partial_i L_b$, giving the Hessian term.
The product of two mixed connections in $R_{ij}$ gives the last trace in Eq.~\eqref{new:Rbase}.
In $R_{AB}$ there are two ways to contract one base and one Killing index in the quadratic connection term, accounting for the factor $1/2$ in Eq.~\eqref{new:Rkill}.

For explicit evaluation, a coordinate subscript on a scalar or matrix now denotes a partial derivative.
Since the base is two-dimensional, ${}^h R_{ij}=\kappa_b h_{ij}$, with
\bqn
\kappa_b=-\frac{1}{2P}\left[\partial_r\left(\frac{F_{b,r}}P\right)+
\partial_\theta\left(\frac{E_{b,\theta}}P\right)\right].\label{new:gauss}
\eqn
Its independent Christoffel symbols in the order $(rr,r\theta,\theta\theta)$ are $(E_{b,r},E_{b,\theta},-F_{b,r})/(2E_b)$ with upper index $r$, and $(-E_{b,\theta},F_{b,r},F_{b,\theta})/(2F_b)$ with upper index $\theta$.
As a result, the meridional shear is obtained without any trace subtraction,
\bqn
8\pi k=\frac{1}{P}\left[-L_{b,r\theta}
+\frac{E_{b,\theta}}{2E_b}L_{b,r}
+\frac{F_{b,r}}{2F_b}L_{b,\theta}
-\tfrac14{\rm tr}(C_rC_\theta)\right].\label{new:shear}
\eqn
In particular, $k$ vanishes by equatorial reflection at $\theta=\pi/2$, while circularity permits a nonvanishing $R_{r\theta}$ away from the equator.

Let $\mathsf R$ denote the $2\times2$ matrix $R_{AB}$ from Eq.~\eqref{new:Rkill}, and introduce columns $u=(r^2+a^2,\mathcal Y)^{\rm T}$ and $v_c=(a \sin\theta,1/\sin\theta)^{\rm T}$.
The frame Ricci tensor and its scalar trace are
\bqn
P_{00}&=&\frac{u^{\rm T}\mathsf R u}{\Sigma\Delta_f},\quad
P_{33}=\frac{v_c^{\rm T}\mathsf R v_c}{\Sigma},\quad
P_{03}=\frac{u^{\rm T}\mathsf R v_c}{\Sigma\sqrt{\Delta_f}},\nonumber\\
P_{11}&=&\frac{R_{rr}}{E_b},\quad P_{22}=\frac{R_{\theta\theta}}{F_b},\quad
P_{12}=\frac{R_{r\theta}}{P},\quad R=-P_{00}+P_{11}+P_{22}+P_{33}. \label{new:P}
\eqn
Therefore, the six field equations are
\bqn
8\pi(\rho,p_r,p_\theta,p_\phi,h,k)
=\left(P_{00}+\tfrac12R,P_{11}-\tfrac12R,P_{22}-\tfrac12R,
P_{33}-\tfrac12R,P_{03},P_{12}\right). \label{new:stress}
\eqn
All coefficients and derivatives in Eqs.~\eqref{new:Rbase} and~\eqref{new:Rkill} are fixed by Eq.~\eqref{new:block} and by $m,m',f_{\ast}$.
For example, with $\ell=2m/[r(r-2m)]$ one uses
\bqn
f_{\ast}'=\ell f_{\ast},\quad f_{\ast}''=(\ell^2+\ell')f_{\ast},\quad
\ell'=\frac{2m'}{r(r-2m)}
-\ell\left(\frac1r+\frac{1-2m'}{r-2m}\right).\label{new:seedjets}
\eqn
We note that there is no $m''$ in the final tensor, since all second derivatives of $g_{rr}$ appearing in the base curvature are polar derivatives.
These expressions reproduce Eq.~\eqref{asymRho} at $a=0$ and vanish for $m=q=M_{\rm B}$.

For completeness, the mixed time-azimuth block is $\left(\begin{smallmatrix}-\rho&-h\\h&p_\phi\end{smallmatrix}\right)$.
Its characteristic polynomial is $\lambda^2+(\rho-p_\phi)\lambda+h^2-\rho p_\phi$, which gives Eq.~\eqref{rhoPrincipal}.
The off-diagonal component after a boost to the observer $(e_{\hat0}+v e_{\hat3})/\sqrt{1-v^2}$ is $[h(1+v^2)+vX]/(1-v^2)$.
The root continuous at $h=0$ is the velocity in Eq.~\eqref{new:principal}.
An ordinary Euclidean rotation of the $(\hat1,\hat2)$ block gives $p_\pm$ and completes the diagonalization.
The two azimuthal null vectors alone yield $X\pm2h$ and hence a necessary test even when a timelike rest eigenvector ceases to exist.
A vanishing discriminant with $h\ne0$ is a null-eigenvector limit and should be tested directly.

Numerically, we integrated $I$ in $\ln r$ and differentiated the metric functions analytically.
To validate the results, an independently implemented four-dimensional calculation differentiates the metric components with arbitrary precision, constructs the full Christoffel symbols, differentiates them, forms $R_{\mu\nu}$, and only then projects into the frame.
At 50 decimal digits, the two paths agree to relative error below $3\times10^{-37}$ in the maximum component norm in spot checks at $a=0$, in a compact halo, near the rapid-spin edge, at the far-zone crossing of the restricted continuation, and at $10^8M_{\rm B}$.
The difference between the two vacuum Kerr tensors was below $4\times10^{-53}M_{\rm B}^{-2}$.

\section{Komar integral, momentum density of the restricted continuation, and tail tests}\label{app:charge}
The axial Killing field defines an angular momentum on each sphere, which allows one to assign the change between two spheres to the intervening halo.
In this appendix, we evaluate this charge and compare its large-radius behavior with the local azimuthal momentum density.
Let $N^2=(g_{t\phi}^2-g_{tt}g_{\phi\phi})/g_{\phi\phi}$ be the squared lapse and use $\beta^\phi=-\omega_t$ as the shift on $t={\rm const}$.
The metric on that slice is diagonal with entries $g_{rr},g_{\theta\theta},g_{\phi\phi}$.
In the stationary convention $K_{ij}=(D_i\beta_j+D_j\beta_i)/(2N)$, the connection terms proportional to $\partial_r g_{\phi\phi}$ cancel, so that $K_{r\phi}=-(g_{\phi\phi}/2N)\partial_r\omega_t$ and the trace $K^i{}_i$ vanishes.
On the coordinate sphere, the unit spatial normal is $s^i=\delta^i_r/\sqrt{g_{rr}}$, and the area element is $\sqrt{g_{\theta\theta}g_{\phi\phi}}\,d\theta d\phi$.
Therefore, the angular Komar integral~\cite{agr-bh-thermodynamics-13} $J=(8\pi)^{-1}\int K_{ij}(\partial_\phi)^i s^j\,dS$ becomes
\bqn
J(r)=-\frac18\int_0^\pi
\frac{g_{\phi\phi}^{3/2}}{N}\sqrt{\frac{g_{\theta\theta}}{g_{rr}}}\,
\partial_r\omega_t\,d\theta .\label{new:komar}
\eqn
As a constant rescaling of time divides both $N$ and $\omega_t$ by $\sqrt{\mathcal C}$, $J$ is left invariant.
At linear order, one has $g_{\phi\phi}=r^2 \sin^2\theta$, $g_{\theta\theta}=r^2$, $N=\sqrt{f_{\ast}}$, and $g_{rr}=1/g_{\ast}$.
Subsequently, the integral $\int_0^\pi\sin^3\theta\,d\theta=4/3$ gives Eq.~\eqref{new:hartle}, the slow-rotation angular-momentum relation of Hartle~\cite{agr-neutron-star-21}.
The exact integrand in Eq.~\eqref{new:komar} was integrated with 24 angular Gauss-Legendre nodes for the finite-spin checks.
For the dragging function in Eq.~\eqref{new:Y} the surface integral at large radius agrees with the asymptotic angular momenta of Tab.~\ref{tab:audit} to $4\times10^{-8}$ in relative terms.
The integrated halo contributions in the third and fifth rows are $-5.87\%$ and $-0.591\%$ of the horizon angular momentum.
For the restricted continuation, in the order of Tab.~\ref{tab:audit}, the finite-radius charges are
\bqn
J_{\rm old}(10^8M_{\rm B})/M_{\rm B}^2\simeq
(-7.06\times10^7,\,-2.51\times10^7,\,-2.02\times10^6,\,-6.42\times10^6,\,-1.98\times10^5). \label{new:oldcharges}
\eqn
As $r\to\infty$, the coefficient of the $r^{-3}$ term of $\omega_T$ gives $J_\infty$ directly.
On the other hand, for the distinct zero-matter-angular-momentum choice~\cite{agr-BH-spectroscopy-062}, setting $J(r)=J_{\rm H}$ gives, in the matching-time normalization at first order,
\bqn
\omega_t(r)=6J_{\rm H}\int_r^\infty\frac{du}{u^4 j_0(u)},\qquad
\mathcal Y=af_{\ast}+r^2\omega_t .\label{new:zerohaloJ}
\eqn
This boundary condition chooses a nonrotating frame at infinity.
Inside the cavity $\omega_t$ equals $2J_{\rm H}/r^3$ plus a constant, which a rigid azimuthal coordinate change removes locally.
We note that this change preserves the separability, because it only recombines $E$ and $L$.
Eq.~\eqref{new:zerohaloJ} is a linear-spin alternative to the prescription used for the finite-spin results.

A weak-field interpretation is also available in the normalized coordinates.
By writing the leading $g_{T\phi}=c_J\sin^2\theta$ as a shift one-form, the physical spatial component is $h_{\hat\phi}=c_J\sin\theta/r$.
Its curl is $\boldsymbol B_g=2c_J\cos\theta\,\hat{\boldsymbol r}/r^2$ and $(\boldsymbol\nabla\times\boldsymbol B_g)_{\hat\phi}=2c_J\sin\theta/r^3$.
Physically, the nonvanishing curl agrees with the matter current inferred from the surface charge.

For the restricted choice $\mathcal Y=a$, the linear-spin dragging rate is $\omega_t=2aq/r^3$ (App.~\ref{app:construction}), and the first form of Eq.~\eqref{new:hartle} gives
\bqn
J_{\rm old}(r)=-\frac{r^4}{6}\,j_0\,\frac{d}{dr}\left(\frac{2aq}{r^3}\right)=\frac{a}{3}\,j_0\left(3q-rq^\prime\right)+O(a^3),\qquad
q^\prime=\frac{q-m}{r-2m},\label{Jold}
\eqn
which equals $J_{\rm H}$ at $r=r_{\rm in}$, where $q=M_{\rm B}$ and $q^\prime=0$, and is plotted in panel (b) of Fig.~\ref{fig:komar}.
At large radius $q\simeq(1-\mathcal C)r/2$, $rq^\prime\simeq(1-\mathcal C)r/2$ and $j_0\to\mathcal C^{-1/2}$, so $J_{\rm old}\simeq a(1-\mathcal C)r/(3\sqrt{\mathcal C})=-c_Jr/3$.
For the restricted choice $\mathcal Y=a$, the covariant cross term tends to $a(\mathcal C-1)\sin^2\theta$ in matching time.
The term $-c_J/r^2$ in $\omega_T$ gives $J(r)=-c_Jr/3+O(1)$ for the smooth profiles of finite mass used here.
In the positively oriented frame of Eq.~\eqref{new:tetrad}, expanding Eq.~\eqref{new:stress} at fixed seed gives
\bqn
h_{\rm old}=\frac{a \sin\theta}{8\pi r^3\sqrt{f_{\ast}}}\,[f_{\ast}-g_{\ast}+m']+O(a^3),
\qquad f_{\ast}-g_{\ast}=\frac{2(m-q)}r=g_{\ast}(e^{2I}-1). \label{new:oldflux}
\eqn
To check the reduction, put $B=2rm$ and $f=r^2(1-f_{\ast})$ in the linear-spin projection.
The numerator before the tetrad normalization is $rB'(r^2-f)-rf'(r^2-B)-2f(B-f)=2f_{\ast}r^4(f_{\ast}-g_{\ast}+m')$.
At large radius $h_{\rm old}=c_J \sin\theta/(8\pi r^3)+o(r^{-3})$ for regular finite-mass tails and fixed spin.
It is the limiting value of $r^3 h_{\rm old}$ that is independent of the local tail density.
The diagonal stresses are $O(r^{-4})$ for the $r^{-4}$ seed and remain $o(r^{-3})$ for steeper smooth examples.
At any fixed $\sin\theta\ne0$ and $c_J\ne0$, the smaller azimuthal null contraction, $\rho+p_\phi-2|h_{\rm old}|$, is then negative sufficiently far out.

If the field of all the relevant halo shells is weak, $I(r)\simeq\Phi(r)=\int_{r_{\rm in}}^r m'(u)\,du/u$, $g_{\ast}\simeq1$, and $m-q\simeq r\Phi$.
Exactly, $I(\infty)=\tfrac12\ln\mathcal C$, and only at leading weak-field order does $\Phi(\infty)\simeq(\mathcal C-1)/2$.
By dropping the relative $O(a/r)$ local flux correction and the smaller pressures, one obtains $r m'\gtrsim2|a|\sin\theta\,\Phi$.
With the far-zone coefficient normalized exactly, the leading diagnostic is
\bqn
4\pi r^3\rho_s=r m'\ \gtrsim\ |c_J|\sin\theta,\qquad
r_{\rm az}\simeq\left[\frac{4\pi\mathcal A_n}{|c_J|\sin\theta}\right]^{1/(n-3)}
\quad(\rho_s\simeq \mathcal A_n r^{-n},\ n>3). \label{new:tailcriterion}
\eqn
The estimate assumes the crossing occurs in the power-law regime and subleading diagonal spin stresses are small there.
Moreover, if the inequality held eventually throughout the equatorial tail, $m'$ would have to be bounded below by a positive constant times $1/r$ at leading order, forcing at least logarithmic mass growth.
For a causal particle model in a weak field, a shell with total energy $dM$ has $|dJ|\lesssim r\,dM$.
The limit $|dJ/dr|\to |c_J|/3$ would then require $dM/dr\gtrsim |c_J|/(3r)$ and at least logarithmic mass growth.
An outer NFW power $r^{-3}$ can satisfy the azimuthal inequality of the restricted continuation if $4\pi r^3\rho_s$ exceeds $|c_J|\sin\theta$ at large radius, but the static mass then grows logarithmically and the angular momentum still grows linearly.

To isolate the outer-tail dependence, let $x=r/r_{\rm SP}$, adopt the third row of Tab.~\ref{tab:audit}, and use the original mass profile for the $r^{-4}$ row.
For the other four rows of Tab.~\ref{tab:tails} the mass is $m=M_{\rm B}+M_{\rm H}[1-\exp(-(r-r_{\rm in})/r_{\rm in})]^2 F(x)$ outside $r_{\rm in}$, with $m=M_{\rm B}$ inside.
This edge factor preserves quadratic matching and introduces no algebraic tail of its own.
The choices for $F$ are
\bqn
F_5(x)=(1+x^{-2})^{-\alpha/2},\quad F_6(x)=(1+x^{-3})^{-\alpha/3},\quad
F_{\rm exp}(x)=1-e^{-x^\alpha},\quad F_{\log}(x)=\operatorname{arsinh}\sqrt x .\label{new:tailprofiles}
\eqn
All have the same leading intermediate mass power $x^{1/2}$ for the chosen $\alpha=1/2$, and $M_{\rm H}$ is an amplitude for $F_{\log}$.
The zeros in the table use the full stress tensor and specify the tested null directions.

\begin{table}[tb]\centering
\begin{tabular}{lrrr}
\toprule
Outer seed density & $\mathcal C$ & Zero for $\mathcal Y=a$ & Radial zero for Eq.~\eqref{new:Y}\\
\midrule
$r^{-4}$, Eq.~\eqref{massF_ansatz} &1.12867&$8.121\times10^5$& none found to $10^8$\\
$r^{-5}$ &1.17524&$7.786\times10^4$&$9.932\times10^9$\\
$r^{-6}$ &1.17550&$3.929\times10^4$&$9.958\times10^6$\\
Stretched exponential &1.16676&$3.546\times10^5$&$5.434\times10^6$\\
$r^{-3}$, logarithmic mass &1.17571&none found to $10^{11}$& positive at $10^{12}$\\
\bottomrule
\end{tabular}
\caption{Equatorial zeros in units of $M_{\rm B}$ for the tail choices in Eq.~\eqref{new:tailprofiles}.
The diagnostic for $\mathcal Y=a$ is $\rho+p_\phi-2|h|$ and that for Eq.~\eqref{new:Y} is $\rho+p_r$.
A positive radial value tests only that null direction.
The far-zone sign of the latter follows independently from Eq.~\eqref{new:radnec}.}\label{tab:tails}
\end{table}

\section{Residual spin-squared stress in the outer halo}\label{app:tail}
The halo has a residual angular dependence at order $a^2$ even after its total angular momentum has been made finite.
In this appendix, we derive the leading outer stresses and test whether the static density can support them in every null direction.
Since the $r^{-3}$ flux disappears, the test takes place at order $r^{-4}$.
Let $m=M_\infty-\mathcal A/r+o(r^{-1})$ with $m'=\mathcal A/r^2+o(r^{-2})$ and a differentiably asymptotic tail.
For Eq.~\eqref{massF_ansatz}, $\mathcal A=M_{\rm H}(\alpha r_{\rm SP}+2r_{\rm in})$, Eq.~\eqref{Acoef}.
For a smooth compact seed, a stretched-exponential seed, or a density strictly steeper than $r^{-4}$, $\mathcal A=0$.
Write $d_2=a^2(\mathcal C-1)$, Eq.~\eqref{d2def}, which has units of length squared.
The static piece contributes $8\pi\rho_s=2\mathcal A/r^4+o(r^{-4})$ and $p_t=O(r^{-5})$ when $\mathcal A$ is finite.

To extract the other terms of this order, we expand the normalized metric at fixed $a$ and large $r$.
The mass monopole and spin dipole satisfy the leading exterior equations, and products of $M_\infty/r$ with $d_2/r^2$ enter one radial order later in the curvature.
The flat oblate metric already has $g_{rr}=1-a^2 \sin^2\theta/r^2+O(r^{-4})$, $g_{\theta\theta}=r^2+a^2 \cos^2\theta$ and $g_{\phi\phi}=(r^2+a^2)\sin^2\theta$, and its curvature vanishes identically.
Relative to that metric, the additional even-spin pieces needed at this order are
\bqn
\delta g_{TT}=\frac{d_2}{r^2}(\mathcal C^{-1}-\sin^2\theta),\qquad
\delta g_{\phi\phi}=d_2\,\sin^4\theta .\label{new:farpert}
\eqn
For example, $\Sigma/H^2=r^{-2}[1+a^2(\cos^2\theta-2+2\mathcal C \sin^2\theta)/r^2+\cdots]$.
By inserting this factor into Eq.~\eqref{new:block}, one obtains Eq.~\eqref{new:farpert}.
Multiplying these terms by a further power of $a^2/r^2$ affects the curvature only beyond the displayed order.

The residual Einstein tensor follows by linearizing a static line element $-N^2dT^2+dr^2+r^2d\theta^2+P_\phi^2d\phi^2$ around spherical flat space, with
\bqn
N=1+d_2\,n,\qquad n=\frac{\sin^2\theta-\mathcal C^{-1}}{2r^2},\qquad
P_\phi=P_0+d_2\,p,\qquad P_0=r \sin\theta,\qquad p=\frac{\sin^3\theta}{2r}. \label{new:warps}
\eqn
The two-dimensional base metric is $\gamma_{ij}=\mathrm{diag}(1,r^2)$.
For any scalar $u$ its Hessian entries are $u_{;rr}=u_{,rr}$, $u_{;r\theta}=u_{,r\theta}-u_{,\theta}/r$ and $u_{;\theta\theta}=u_{,\theta\theta}+ru_{,r}$, and $\Delta_2 u=u_{,rr}+u_{,r}/r+u_{,\theta\theta}/r^2$.
The curvature scalar on the three-dimensional spatial slice is ${}^{(3)}R=-2\Delta_2P_\phi/P_\phi$, and its base Ricci tensor is ${}^{(3)}R_{ij}=-(P_\phi)_{;ij}/P_\phi$.
These identities follow from the two mixed connections $\Gamma^\phi{}_{i\phi}=\partial_i\ln P_\phi$ and $\Gamma^i{}_{\phi\phi}=-P_\phi\gamma^{ij}\partial_jP_\phi$.
Define $B_p=\Delta_2p/P_0$ and $B_n=\Delta_2 n+\nabla\ln P_0\cdot\nabla n$, with gradient and inner product taken in $\gamma$.
By making use of $8\pi\rho={}^{(3)}R/2$ and the static spatial Einstein equations, the spin contributions are found to be
\bqn
8\pi\rho/d_2&=&-B_p,\qquad
8\pi T_{ij}/d_2=-p_{;ij}/P_0-n_{;ij}+\gamma_{ij}(B_p+B_n),\nonumber\\
8\pi T_{\hat\phi\hat\phi}/d_2&=&B_n-\nabla\ln P_0\cdot\nabla n .
\label{new:warpedT}
\eqn
For instance, $\Delta_2(\sin^3\theta/r)=[\sin^3\theta+\partial_\theta^2(\sin^3\theta)]/r^3=2 \sin\theta\,(3-4 \sin^2\theta)/r^3$.
When converting $T_{r\theta}$ and $T_{\theta\theta}$ to the physical frame, divide by $r$ and $r^2$, respectively.
The difference between this static frame and the frame in Eq.~\eqref{new:tetrad} is $O(a/r)$ and leaves the displayed $r^{-4}$ terms invariant.
By adding the static seed contribution, one finds
\bqn
8\pi r^4\rho&=&2\mathcal A+d_2(1-4 \cos^2\theta)+o(1),\nonumber\\
8\pi r^4 p_r&=&d_2(-5+2/\mathcal C+10 \cos^2\theta)+o(1),\nonumber\\
8\pi r^4 p_\theta&=&d_2(3-2/\mathcal C-2 \cos^2\theta)+o(1),\nonumber\\
8\pi r^4 p_\phi&=&d_2(1-2/\mathcal C)+o(1),\qquad
8\pi r^4 k=6d_2 \sin\theta \cos\theta+o(1),\qquad 8\pi r^4h=o(1).
\label{new:asymT}
\eqn
On the equator, let us take the radial null vector $\ell=e_{\hat0}+e_{\hat1}$, for which the contraction is
\bqn
8\pi r^4T_{\mu\nu}\ell^\mu\ell^\nu
=8\pi r^4(\rho+p_r)
=2\mathcal A-2a^2(\mathcal C-1)(2-\mathcal C^{-1})+o(1). \label{new:radnec}
\eqn
For $\mathcal A=0$, $a\ne0$, and $\mathcal C>1$, the coefficient is strictly negative, so that a smooth truncation of the seed density leaves a nonvacuum rotating exterior whose radial null contraction is eventually negative.
Tab.~\ref{tab:tails} gives three numerical examples.
On the other hand, for Eq.~\eqref{massF_ansatz}, the positive coefficient $\mathcal A$ supports this contraction.
However, a general test involves all principal pressures, including the meridional shear.
In units of $1/(8\pi r^4)$, the limiting density is at least $2\mathcal A-3d_2$.
The two meridional diagonal terms are at least $-5d_2$ and $-d_2$, the azimuthal term is at least $-d_2$, and $|6d_2 \sin\theta \cos\theta|\leq3d_2$.
For a real symmetric two-dimensional block, the smaller eigenvalue is bounded below by the smaller diagonal entry minus the absolute off-diagonal entry, so each limiting principal pressure is at least $-8d_2$.
Therefore, as the flux is subleading, $2\mathcal A>11d_2$ supplies a strictly positive leading null-energy margin uniformly in $\theta$.
The same bound makes the limiting density positive.
The leading coefficient of $8\pi r^4(\epsilon+\sum_i p_i)$ is $2\mathcal A+d_2(4 \cos^2\theta-2/\mathcal C)$, obtained by summing Eq.~\eqref{new:asymT}.
It too is positive under $2\mathcal A>11d_2$, which extends the sufficient large-radius result to the weak and strong conditions.

The above bound is convenient, but it can be made sharp by diagonalizing the meridional block.
According to Eq.~\eqref{new:asymT}, the sum of $\rho+p_r$ and $\rho+p_\theta$ involves only the static density, and half of their difference is $d_2(6 \cos^2\theta-c)$ with $c\equiv4-2/\mathcal C$.
By including the shear, the smaller eigenvalue is found to be
\bqn
8\pi r^4\left(\rho+p_-\right)=2\mathcal A-d_2\sqrt{c^2+12(3-c)\cos^2\theta}+o(1).\label{new:taileig}
\eqn
The square root is monotonic in $\cos^2\theta$, so that its largest value is $c$ on the equator for $\mathcal C>2$ and $6-c$ on the axis for $\mathcal C<2$.
The azimuthal contraction $\rho+p_\phi$ and the density $\rho$ do not give rise to stronger requirements.
Therefore, at leading order the null, weak, and strong conditions hold in the far zone in all directions if and only if
\bqn
2\mathcal A\geq\left(3+\left|1-\frac2{\mathcal C}\right|\right)a^2(\mathcal C-1).\label{new:sharptail}
\eqn
In other words, the numerical factor lies between three and four, and the direction that fails first is radial on the equator for a deep redshift, in agreement with Eq.~\eqref{new:radnec}.
The quadrupolar parts of $\rho$ and $p_r$ in Eq.~\eqref{new:asymT} describe the spin-squared flattening of the halo responsible for the second term of Eq.~\eqref{fd:nodfar}.

\section{Separated motion, orbital frequencies and the scalar wave operator}\label{app:separation}
The same separated Hamiltonian determines both the massive orbital frequencies and the photon capture boundary.
In this appendix, we derive its first integrals, give the algebra behind the far-zone frequency formulas, and identify where the scalar wave equation acquires a coupling between $r$ and $\theta$.
The photon-specific results are collected in App.~\ref{app:raytrace}.
In the $t,\phi$ plane the matrix of the unscaled one-forms $(dt-a \sin^2\theta\,d\phi,(r^2+a^2)\,d\phi-\mathcal Y dt)$ has determinant $H$.
Its inverse has columns $((r^2+a^2),\mathcal Y)^{\rm T}/H$ and $(a \sin^2\theta,1)^{\rm T}/H$.
Restoring the normalization of the two one-forms gives exactly the two Killing-coordinate vectors of Eq.~\eqref{new:tetrad}.
Contracting $g^{\mu\nu}=-e_{\hat0}^\mu e_{\hat0}^\nu+\sum_{i=1}^3e_{\hat i}^\mu e_{\hat i}^\nu$ with $p_\mu p_\nu$ then gives
\bqn
\Sigma g^{\mu\nu}p_\mu p_\nu=\Delta_B p_r^2+p_\theta^2
-\frac{\bigl[(r^2+a^2)E-\mathcal Y L\bigr]^2}{\Delta_f}+\left(\frac{L}{\sin\theta}-aE\sin\theta\right)^2, \label{new:HJ}
\eqn
which is Eq.~\eqref{new:inverse}.
With Hamilton's principal function $S=-Et+L\phi+S_r(r)+S_\theta(\theta)$ and $g^{\mu\nu}\partial_\mu S\partial_\nu S=-\mu^2$, the mass term splits as $\mu^2\Sigma=\mu^2r^2+\mu^2a^2 \cos^2\theta$.
By moving the two functions of $\theta$ to one side, one obtains the constant and its associated rank-two Killing tensor,
\bqn
K&=&p_\theta^2+\left(\frac{L}{\sin\theta}-aE\sin\theta\right)^2+\mu^2a^2 \cos^2\theta,\label{new:K}\\
K^{\mu\nu}&=&(\partial_\theta)^\mu(\partial_\theta)^\nu+w^\mu w^\nu-a^2 \cos^2\theta g^{\mu\nu},
\qquad w=a \sin\theta\,\partial_t+\frac{\partial_\phi}{\sin\theta} .\label{new:Kt}
\eqn
Therefore, $K=K^{\mu\nu}p_\mu p_\nu$ on the mass shell and is conserved for every massive or null geodesic.
Since the resulting homogeneous quadratic form is conserved for arbitrary initial momentum, its Poisson bracket with the geodesic Hamiltonian vanishes identically, which gives $\nabla_{(\lambda}K_{\mu\nu)}=0$.
The alternative Carter convention is $Q=K-(L-aE)^2$.
By using $\mathcal P$ from Eq.~\eqref{fd:mino} and $p_r=g_{rr}\dot r$, $p_\theta=\Sigma\dot\theta$, one obtains Eq.~\eqref{new:radmotion} together with
\bqn
\Sigma\dot t=\frac{(r^2+a^2)\mathcal P}{\Delta_f}+a(L-aE \sin^2\theta),\qquad
\Sigma\dot\phi=\frac{\mathcal Y\mathcal P}{\Delta_f}+\frac{L}{\sin^2\theta}-aE .\label{new:first}
\eqn
With $L=0$ the ratio $\dot\phi/\dot t$ agrees with the exact $\omega_t$ in Eq.~\eqref{new:omega}.

For comparison with Johannsen's separable inverse metric~\cite{agr-bh-Kerr-30}, take his angular functions equal to one, set his additive radial and polar deformations of $\Sigma$ to zero, and use $\Delta_K=r^2-2M_{\rm B}r+a^2$ as the reference radial polynomial.
Matching coefficients of $E$, $L$ and $p_r^2$ in Eq.~\eqref{new:HJ} gives
\bqn
A_1=\sqrt{\Delta_K/\Delta_f},\qquad aA_2=\mathcal Y\sqrt{\Delta_K/\Delta_f},
\qquad A_5=\Delta_B/\Delta_K .\label{new:johannsen}
\eqn
We note that this is an algebraic identification of the separable form in the matching coordinates.
The restricted continuation corresponds to $A_1=A_2$.
The asymptotic normalization of the time coordinate is specified in Eq.~\eqref{new:charges}.

The far-zone expansion of the nodal fraction can be obtained directly from the two first integrals.
For unit-mass circular motion Eq.~\eqref{fd:circle} gives $\Omega_{\phi,T}=\sqrt{M_\infty/r^3}[1+O(r^{-1})]$, $E_T=1-M_\infty/(2r)+O(r^{-2})$ and $L=\sqrt{M_\infty r}[1+O(r^{-1})]$.
The azimuthal first integral in Eq.~\eqref{new:first} on the equator yields the exact identity
\begin{align}
\frac{\Upsilon_\phi}{L}
  =1-\frac{\mathcal Y^2}{\Delta_f}
    +\frac{E((r^2+a^2)\mathcal Y-a\Delta_f)}{L\Delta_f}. \label{fd:asymphi}
\end{align}
Here $\mathcal Y$ tends to $a\mathcal C$, $\Delta_f=\mathcal C r^2[1+O(r^{-1})]$ and $(r^2+a^2)\mathcal Y-a\Delta_f=2J_{\rm H}r+O(1)$.
Therefore, the middle term of Eq.~\eqref{fd:asymphi} is $O(r^{-2})$, while the last contributes $2J_\infty/(\sqrt{M_\infty}\,r^{3/2})$ at leading order.
On the prograde branch Eq.~\eqref{fd:upsilon} gives $\Upsilon_\theta/L=\sqrt{1+a^2(1-E^2)/L^2}$.
Since $E^2=\mathcal C[1-M_\infty/r+O(r^{-2})]$, the first correction is $-d_2/(2M_\infty r)$, which establishes both coefficients in Eq.~\eqref{fd:nodfar}.

For a minimally coupled scalar of mass $\mu_s$, $(\Box-\mu_s^2)\Psi=0$ includes derivatives of the volume density.
Put $\Psi=e^{-i\nu t+in_\phi\phi}R_s(r)S_s(\theta)$ and define $W=\Sigma/H$, $D_0=\sqrt{\Delta_f/\Delta_B}$ and $W_0=\sqrt{-g}/\Sigma=D_0 W\sin\theta$.
After multiplying by $\Sigma/\Psi$, the wave equation is
\bqn
0&=&\frac{\partial_r(W_0\Delta_B R_s')}{W_0R_s}
+\frac{\partial_\theta(W_0\partial_\theta S_s)}{W_0S_s}
+\frac{((r^2+a^2)\nu-\mathcal Y n_\phi)^2}{\Delta_f}\nonumber\\
&&-\left(\frac{n_\phi}{\sin\theta}-a\nu\sin\theta\right)^2-\mu_s^2(r^2+a^2 \cos^2\theta). \label{new:KG}
\eqn
The coefficients of $R_s'/R_s$ and $\partial_\theta S_s/S_s$ acquire $\Delta_B\partial_r\ln W$ and $\partial_\theta\ln W$, respectively.
Therefore, ordinary multiplicative separation for general modes requires $\partial_r\partial_\theta\ln W=0$, so that $W$ factorizes locally.
While $W=1$ for $\mathcal Y=a$, Eq.~\eqref{new:Y} and a finite halo give $W=1+a^2(\mathcal C-1)\sin^2\theta/r^2+O(r^{-3})$, so that the mixed derivative contains $-4a^2(\mathcal C-1)\sin\theta \cos\theta/r^3$.
As a result, the usual scalar product ansatz is obstructed for a rotating halo, starting at second order in spin, even though Eq.~\eqref{new:HJ} separates exactly.
Nonetheless, the argument concerns ordinary separation in these coordinates and does not exclude a different field redefinition or perturbation system.

\section{Photon motion, screen coordinates and ray tracing}\label{app:raytrace}
In this appendix, we collect the steps behind Sec.~\ref{sec:image}, namely, the screen coordinates, the visibility of spherical photon orbits, the global capture criterion, and the scheme used to trace rays to the source sphere.

\paragraph*{Screen coordinates.}
At large $r_o$ the metric in the time $T=\sqrt{\mathcal C}\,t$ approaches Minkowski space in spherical coordinates, with corrections of order $M_\infty/r_o$ and $J_\infty/r_o^2$ that vanish as $r_o\to\infty$.
A static observer at $(r_o,i)$ therefore uses the orthonormal frame $e_{\hat T}=\partial_T$, $e_{\hat r}=\partial_r$, $e_{\hat\theta}=r_o^{-1}\partial_\theta$ and $e_{\hat\phi}=(r_o\sin i)^{-1}\partial_\phi$.
A received photon has $p^{\hat T}=-p_T=E/\sqrt{\mathcal C}=E_T$, $p^{\hat\theta}=p_\theta/r_o$ and $p^{\hat\phi}=L/(r_o\sin i)$, and its direction on the observer's sky is given by the small angles $-p^{\hat\phi}/p^{\hat r}$ and $p^{\hat\theta}/p^{\hat r}$ with $p^{\hat r}\simeq E_T$.
By multiplying the angles by $r_o$, one obtains the screen lengths $X_{\rm sky}=-L/(E_T\sin i)$ and $Y_{\rm sky}=p_\theta/E_T$.
Since $p_\theta^2=\Theta(i)$ for photons, and $\xi=L/E$, $\eta=K/E^2$ are defined with the matching-time energy, these become Eq.~\eqref{new:screen}.

\paragraph*{Visible spherical orbits.}
With $Q=\eta-(\xi-a)^2$, the polar potential of a photon at $\theta=i$ is
\bqn
\eta-\left(\frac{\xi}{\sin i}-a\sin i\right)^2
=Q+\xi^2\left(1-\frac{1}{\sin^2 i}\right)+a^2(1-\sin^2 i)
=Q+a^2\cos^2 i-\xi^2\cot^2 i,\label{app:visible}
\eqn
which is Eq.~\eqref{new:visible}.
In the cavity the spherical orbits are those of Kerr$(M_{\rm B},a)$, with
\bqn
\xi_{\rm K}(r)=\frac{r^2(3M_{\rm B}-r)-a^2(r+M_{\rm B})}{a(r-M_{\rm B})},\qquad
Q_{\rm K}(r)=\frac{r^3[4a^2M_{\rm B}-r(r-3M_{\rm B})^2]}{a^2(r-M_{\rm B})^2} .\label{app:kerrorbits}
\eqn
$Q_{\rm K}\ge0$ between the prograde and retrograde equatorial light rings $r_\mp=2M_{\rm B}\{1+\cos[\tfrac23\arccos(\mp a/M_{\rm B})]\}$.
At a given inclination the visible radii are the interval on which Eq.~\eqref{app:visible} is nonnegative, and its endpoints are the roots of that expression.
In practice, Fig.~\ref{fig:spinband} was obtained by bracketing these roots for each spin, and Eq.~\eqref{img:acrit} by solving $r_{\rm max}(a,i)=r_{\rm ISCO}(a)$.

For photons, the radial condition for a capture direction must hold on the entire interval from the horizon to infinity.
An explicit global check is obtained by setting $x=X_{\rm sky}/\sqrt{\mathcal C}$ and $y=Y_{\rm sky}/\sqrt{\mathcal C}$ and using polar coordinates on the shifted screen,
\begin{align}
 x=-a\sin i+h_\gamma\cos\psi,\qquad y=h_\gamma\sin\psi,\qquad
 \eta=h_\gamma^2,\qquad \xi=a\sin^2 i-h_\gamma\sin i\cos\psi .\label{img:screenpolar}
\end{align}
With $h_\gamma\geq0$, a photon arriving from infinity lies initially on the branch $(r^2+a^2)-\mathcal Y\xi\geq\sqrt{\Delta_f}\,h_\gamma$, and for capture at fixed $\psi$ this inequality must persist down to the horizon.
By substituting $\xi$ from Eq.~\eqref{img:screenpolar}, one finds the factorization
\bqn
(r^2+a^2)-\mathcal Y\xi-\sqrt{\Delta_f}\,h_\gamma=((r^2+a^2)-a\mathcal Y\sin^2i)\left[1-h_\gamma\,\mathcal G(r)\right],\qquad
\mathcal G(r)=\frac{\sqrt{\Delta_f}-\mathcal Y\sin i\cos\psi}{(r^2+a^2)-a\mathcal Y\sin^2i} .\label{img:factor}
\eqn
Since $F=((r^2+a^2)-\mathcal Y\xi-\sqrt{\Delta_f}\,h_\gamma)((r^2+a^2)-\mathcal Y\xi+\sqrt{\Delta_f}\,h_\gamma)$ and the second factor is positive on this branch, $F>0$ is equivalent to $h_\gamma\,\mathcal G<1$ as long as $(r^2+a^2)-a\mathcal Y\sin^2i>0$.
The latter holds outside the horizon for the models used here, and therefore the limiting screen radius from the shifted origin obeys
\begin{align}
 \frac{1}{h_{\gamma,\rm crit}(\psi)}
 =\max_{r\geq r_{\rm h}^+}
 \frac{\sqrt{\Delta_f(r)}-\mathcal Y(r)\sin i\cos\psi}
      {r^2+a^2-a\mathcal Y(r)\sin^2 i} . \label{img:envelope}
\end{align}
The physical radial length is $\sqrt{\mathcal C}\,h_{\gamma,\rm crit}$.
At a smooth interior maximum, the saturation and stationarity conditions reproduce $F=F'=0$, namely, the spherical photon orbits are the stationary points of $\mathcal G$.
Moreover, taking the global maximum also tests every competing outer barrier.
For the Kerr metric, $\mathcal G$ rises from the horizon to a single maximum and decreases afterward, as the exterior spherical orbit of given $\psi$ is unique, which was also confirmed numerically for $525$ combinations of $a/M_{\rm B}\le0.94$, $i$, and $\psi$.
We employ this criterion for Figs.~\ref{fig:spinband}, \ref{fig:captures}, and~\ref{fig:departure}.
For example, in the vacuum Schwarzschild limit the maximum of $\sqrt{1-2M_{\rm B}/r}/r$ occurs at $r=3M_{\rm B}$ and gives a diameter $6\sqrt{3}M_{\rm B}$.
For equatorial light rings the same radial equation with $\eta=(\xi-a)^2$ gives the turning curves of Eq.~\eqref{img:xisigma}, wherever the denominator is nonzero.

\paragraph*{Static photon spheres.}
At $a=0$, the envelope reduces to $1/h_{\gamma,\rm crit}=\max_r\sqrt{f_{\ast}}/r$, that is, to the minimum of $b_{\rm c}(r)$ in Eq.~\eqref{img:bc}, whose stationary points satisfy Eq.~\eqref{img:3m}.
The value of $b_{\rm c}$ at a halo photon sphere follows from $g_{\ast}(r_{\rm o})=1-2m/(3m)=1/3$ and $f_{\ast}=g_{\ast}e^{2I}$, which gives Eq.~\eqref{img:control}.
The thresholds quoted in Sec.~\ref{sec:image} were obtained as follows.
For $m=M_{\rm B}+M_{\rm H}g(r)$ outside $r_{\rm in}$, a halo photon sphere exists when $M_{\rm H}>\min_{r>r_{\rm in}}(r/3-M_{\rm B})/g(r)$, and the seed is regular when $M_{\rm H}<\min_{r>r_{\rm in}}(r/2-M_{\rm B})/g(r)$.
On the other hand, the control threshold requires the redshift and was found by bracketing the sign change of $m(r_{\rm o})e^{-I(r_{\rm o})}-M_{\rm B}$ in $M_{\rm H}$.

\paragraph*{Equatorial light rings at finite spin.}
The purpose of this paragraph is to derive Eq.~\eqref{img:3mspin}, namely, to find how the spin displaces the photon orbits that the halo holds.
With $\eta=(\xi-a)^2$, the function $F(r,\xi)=(r^2+a^2-\mathcal Y\xi)^2-\Delta_f(\xi-a)^2$ vanishes identically along $\xi=\xi_\sigma(r)$.
By differentiating this identity, one has $\partial_rF+\xi_\sigma^\prime\,\partial_\xi F=0$, so that, for $\partial_\xi F\ne0$, the condition $\partial_rF=0$ of a circular orbit is equivalent to $\xi_\sigma^\prime=0$.

Let us keep the radial profile of the dragging rate arbitrary for the moment.
At linear order in spin, Eq.~\eqref{new:omegalin} gives $\mathcal Y=af_{\ast}+r^2\omega_t$, while $\sqrt{\Delta_f}=r\sqrt{f_{\ast}}+O(a^2)$.
Inserting these expressions into Eq.~\eqref{img:xisigma}, the two terms proportional to $af_{\ast}$ cancel, and one finds
\bqn
\xi_\sigma=\frac{\sigma r}{\sqrt{f_{\ast}}}-\frac{r^2\omega_t}{f_{\ast}}+O(a^2) .\label{app:xilin}
\eqn
The first term is the static impact parameter $b_{\rm c}/\sqrt{\mathcal C}$, and the second one is the displacement due to the dragging.
By differentiating Eq.~\eqref{app:xilin} and eliminating $f_{\ast}^\prime=2mf_{\ast}/[r(r-2m)]$, one obtains
\bqn
\xi_\sigma^\prime=\frac{\sigma r}{\sqrt{f_{\ast}}\,(r-2m)}\left\{1-\frac{3m}r
-\frac{\sigma}{\sqrt{f_{\ast}}}\left[2\omega_t(r-3m)+r\omega_t^\prime(r-2m)\right]\right\}+O(a^2) .\label{app:dxilin}
\eqn
Since $r-3m$ vanishes on the static orbit, the term $2\omega_t(r-3m)$ is of second order in spin on the displaced one, and only the derivative $\omega_t^\prime$ remains.
This is expected, as a constant added to $\omega_t$ merely corresponds to a rigid rotation of the azimuthal frame, which cannot affect the radius of an orbit.
Moreover, Eq.~\eqref{new:hartle} relates the derivative to the enclosed angular momentum, $\omega_t^\prime=-6J(r)e^{I(r)}/r^4$.
At $r=3m$, one has $r-2m=r/3$ and $\sqrt{f_{\ast}}=e^{I}/\sqrt3$, so that the redshift factors cancel and the braces in Eq.~\eqref{app:dxilin} vanish where $1-3m/r+2\sqrt3\,\sigma J/r^2=0$, which is Eq.~\eqref{img:3mspin}.

To see how an orbit moves, let $r_{\rm c}=3m(r_{\rm c})$ be a static orbit.
By expanding Eq.~\eqref{img:3mspin} about $r_{\rm c}$, its displacement is found to be
\bqn
\delta r_\sigma=-\sigma\,\frac{2\sqrt3\,J(r_{\rm c})}{r_{\rm c}\left[1-3m^\prime(r_{\rm c})\right]}+O(a^2) .\label{app:ringshift}
\eqn
As the unstable orbit has $3m^\prime<1$ and the stable one has $3m^\prime>1$, the two members of a pair move in opposite directions.
For the retrograde photons they separate, whereas for the prograde ones they approach each other, in accordance with panel (a) of Fig.~\ref{fig:spinrings}.
At the onset, the two members merge at the maximum of $3m/r$, where $3m^\prime=1$ and Eq.~\eqref{app:ringshift} ceases to apply.
There, it is more convenient to vary the halo mass at fixed shape, $m=M_{\rm B}+M_{\rm H}g(r)$.
Since the maximum of $3m/r$ has to reach the right-hand side of Eq.~\eqref{img:3mspin}, one obtains
\bqn
M_{\rm H}^{\sigma}=M_{\rm H}^{(0)}+\sigma\,\frac{2J(r_{\rm m})}{\sqrt3\,r_{\rm m}\,g(r_{\rm m})}+O(a^2) ,\label{app:onset}
\eqn
where $r_{\rm m}$ is the radius of the static onset orbit.
For the compact family of Fig.~\ref{fig:spinrings}, $r_{\rm m}=12.2M_{\rm B}$, and the last term is $\pm0.060M_{\rm B}$ for the adopted metric with $J(r_{\rm m})=0.389J_{\rm H}$, and $\pm0.155M_{\rm B}$ for a halo that carries no angular momentum.

\paragraph*{Transfer of control and the cusp.}
We now derive the two branches of the critical curve in Eq.~\eqref{img:branches} and its slope at the point where they meet.
At linear order in spin, the capture function of Eq.~\eqref{img:factor} is $\mathcal G=\sqrt{f_{\ast}}/r-\mathcal Y\sin i\cos\psi/r^2+O(a^2)$.
As its first term is stationary at a static photon orbit, the displacement of the orbit does not contribute to the value of the maximum at this order, and $\mathcal G$ may be evaluated at the static radius.
By taking the inverse at an orbit of radius $r_{\rm p}$, one finds
\bqn
\frac1{\mathcal G}=\frac{r_{\rm p}}{\sqrt{f_{\ast}}}+\frac{\mathcal Y}{f_{\ast}}\sin i\cos\psi+O(a^2),\qquad
\frac{\mathcal Y}{f_{\ast}}=a\left(1+\frac{2M_{\rm B}}{r_{\rm p}f_{\ast}}\right) .\label{app:branch}
\eqn
In the cavity, $r_{\rm p}=3M_{\rm B}$ and $f_{\ast}=1/3$, so that the bracket equals three, whereas in the halo $r_{\rm p}=r_{\rm o}$, which gives Eq.~\eqref{img:branches}.
Equating the two expressions leads to Eq.~\eqref{img:cusp}.

The slope does not require the expansion in spin.
On either branch, $1/h=\mathcal G(r_{\rm p};\psi)$ with $\partial_r\mathcal G=0$, and therefore only the explicit dependence on $\psi$ contributes to the derivative,
\bqn
\frac{d\ln h}{d\psi}=-\,\frac{h\,\mathcal Y(r_{\rm p})\sin i\sin\psi}{r_{\rm p}^2+a^2-a\mathcal Y(r_{\rm p})\sin^2i} .\label{app:slope}
\eqn
At $\psi_{\rm c}$ the two branches have the same $h$, and the slopes differ because $\mathcal Y/(r^2+a^2-a\mathcal Y\sin^2i)$ takes different values at the two orbits.
Also, a common $h$ and $\psi$ implies, through Eq.~\eqref{img:screenpolar}, common impact parameters $(\xi_{\rm c},\eta_{\rm c})$, for which $F$ has a double root at both radii.
The four conditions $F=F^\prime=0$ at two radii determine the four unknowns $(r_1,r_2,\xi_{\rm c},\eta_{\rm c})$ without reference to the inclination.
On the screen, the cusp is located at $X_{\rm sky}=-\sqrt{\mathcal C}\,\xi_{\rm c}/\sin i$, and the values of $(\xi_{\rm c},\eta_{\rm c})$ obtained separately at $i=17^\circ$, $60^\circ$, and $90^\circ$ agree to better than $10^{-7}$.

\paragraph*{Response of a light ring inside the matter.}
For Fig.~\ref{fig:overlap}, we set $i=\pi/2$ and write $h=h_{\gamma,\rm crit}$.
By evaluating the capture condition $F\geq0$ at $r=3M_{\rm B}$ in the cavity, one finds
\begin{equation}
 (3M_{\rm B}^2+a^2)y^2+3M_{\rm B}^2(x-2a)^2
 \leq 27M_{\rm B}^2(3M_{\rm B}^2+a^2).
\label{app:height}
\end{equation}
The global test in Eq.~\eqref{img:envelope} confirms that the points $(2a,\pm3\sqrt3M_{\rm B})$ are accessible in both examples.
Therefore, the height in the rescaled coordinates remains $6\sqrt3M_{\rm B}$, while the width is $h(0)+h(\pi)$.

To see how the motion of the halo enters the result, we differentiate the turning condition $r^2+a^2-\mathcal Y\xi=h\sqrt{\Delta_f}$ at fixed $\psi$ along a smooth branch.
Since the orbit is a double root, all terms proportional to the displacement of its radius cancel.
By using $\xi=a-h\cos\psi$ and $\delta\mathcal Y=a\,\delta f_{\ast}$, one obtains
\begin{equation}
 \left(\sqrt{\Delta_f}-\mathcal Y\cos\psi\right)\delta h =
 -\left(\frac{h r^2}{2\sqrt{\Delta_f}}+a\xi\right)\delta f_{\ast}.
\label{app:overlap}
\end{equation}
Here the variation of the lapse is taken at the unperturbed orbit.
Indeed, varying the logarithmic derivative of the lapse at fixed inner edge gives
\begin{equation}
 \delta\ln f_{\ast}(r) = 2\int_{r_{\rm in}}^r
 \frac{\delta m(u)}{[u-2m(u)]^2}\,du,\qquad r>r_{\rm in}.
\label{app:overlaplapse}
\end{equation}
For an increase of $M_{\rm H}$, this expression is positive, whereas the lapse in the cavity is unchanged.
The first term in parentheses on the right of Eq.~\eqref{app:overlap} therefore reduces $h$.
For a retrograde photon, $\xi<0$ at positive $a$, and the second term compensates a fraction $-2a\xi\sqrt{\Delta_f}/(hr^2)$ of the first.
This separation concerns the two terms in the radial potential of the adopted metric, rather than two independently adjustable sources.

Numerically, we located all maxima resolved on a logarithmic grid from just outside the horizon to $10^3M_{\rm B}$ for $721$ values of $\psi$ from $0$ to $\pi$.
By increasing the number of radial points from $6000$ to $18000$ and refining the stationary points, the changes in $h$ and $r_{\rm p}$ were below $10^{-9}M_{\rm B}$.
We also solved $F=F^\prime=0$ independently at the two radii of the cusp.
For each spike the rotating source admits a timelike rest frame and satisfies the dominant energy condition at the $45$ radii and six polar angles sampled, with $\max |p_i|/\epsilon=0.858$.
Both spikes satisfy the asymptotic bound in Eq.~\eqref{new:sharptail}.

\paragraph*{Tracing rays to the source sphere.}
The images in Figs.~\ref{fig:lensedsky}, \ref{fig:matchedsky}, \ref{fig:scaledscreens} and~\ref{fig:overlapimage} are computed backward from each screen pixel.
Set $E=1$, so that $(\xi,\eta)$ follow from $(X_{\rm sky},Y_{\rm sky})$ by Eq.~\eqref{new:screen}.
In Mino time $d\lambda=d\tau/\Sigma$, Eqs.~\eqref{new:radmotion} and~\eqref{new:first} read
\bqn
\left(\frac{dr}{d\lambda}\right)^2=\frac{\Delta_B}{\Delta_f}\mathcal R(r),\qquad
\left(\frac{d\theta}{d\lambda}\right)^2=\Theta(\theta),\qquad
\frac{d\phi}{d\lambda}=\underbrace{\frac{\mathcal Y\mathcal P}{\Delta_f}-a}_{\Phi_r(r)}+\underbrace{\frac{\xi}{\sin^2\theta}}_{\Phi_\theta(\theta)} .\label{app:mino}
\eqn
The radial and polar motions decouple, and the azimuthal rate is a sum of a radial and a polar function.
A ray from infinity that turns at the largest root $r_{\rm t}$ of $\mathcal R$ and then reaches the source sphere $r_{\rm s}>r_{\rm t}$ on its way out spends the Mino time
\bqn
\Lambda=\left(\int_{r_{\rm t}}^\infty+\int_{r_{\rm t}}^{r_{\rm s}}\right)\frac{dr}{\sqrt{\Delta_B\mathcal R/\Delta_f}},\qquad
\Delta\phi_r=\left(\int_{r_{\rm t}}^\infty+\int_{r_{\rm t}}^{r_{\rm s}}\right)\frac{\Phi_r(r)\,dr}{\sqrt{\Delta_B\mathcal R/\Delta_f}} .\label{app:radialint}
\eqn
In $u=1/r$, the substitution $u=u_{\rm t}-(u_{\rm t}-u_{\rm end})\sigma^2$ removes the inverse square-root singularity at the turning point, and the two integrals are evaluated with the midpoint rule in $\sigma$, doubling the number of panels until the change is below $10^{-3}$.
A ray with no turning point outside the horizon is captured.

Since the polar potential is that of Kerr, the polar motion and the polar part of the azimuthal motion over the interval $\Lambda$ are those of a photon in Kerr with the same $(\xi,\eta)$.
They are integrated most conveniently with the unit vector $\boldsymbol n=(\sin\theta\cos\phi,\sin\theta\sin\phi,\cos\theta)$.
By differentiating Eq.~\eqref{app:mino}, one finds that, with only $\Phi_\theta$ in the azimuthal rate,
\bqn
\frac{d^2\boldsymbol n}{d\lambda^2}=-\left(\left|\frac{d\boldsymbol n}{d\lambda}\right|^2+a^2n_z^2\right)\boldsymbol n+a^2n_z\,\hat{\boldsymbol z},\label{app:sphere}
\eqn
the motion on the unit sphere in the potential $-a^2n_z^2/2$.
Its conserved quantities are the angular momentum about $\hat{\boldsymbol z}$, equal to $\xi$, and $|d\boldsymbol n/d\lambda|^2-a^2n_z^2=\eta+2a\xi-a^2$.
Since Eq.~\eqref{app:sphere} has no coordinate singularity on the axis, it is preferred over the $(\theta,\phi)$ form.
We start at the observer's direction $\boldsymbol n=(\sin i,0,\cos i)$ with the reversed velocity $d\boldsymbol n/d\lambda=(-Y_{\rm sky}\cos i,X_{\rm sky},Y_{\rm sky}\sin i)/\sqrt{\mathcal C}$, integrate Eq.~\eqref{app:sphere} with a fourth-order Runge-Kutta scheme over the interval $\Lambda$, and finally rotate the result about $\hat{\boldsymbol z}$ by $-\Delta\phi_r$.
Therefore, the halo enters a lensed image only through the two radial integrals in Eq.~\eqref{app:radialint}.
On screens rescaled by $\sqrt{\mathcal C}$, as in Fig.~\ref{fig:scaledscreens}, the initial data on the unit sphere are the same for the halo and for Kerr, and all differences in the image come from $\Lambda$ and $\Delta\phi_r$.

The source sphere is colored by the latitude and longitude of the endpoint in a frame whose pole is the observer's direction.
Doubling the quadrature panels, tightening the tolerance fivefold, and halving the angular step change the endpoint directions of sample pixels of the baseline image by at most $3\times10^{-5}$ in chord length.
Moreover, the parallelized implementation used for Figs.~\ref{fig:shiftmaps} and~\ref{fig:scaledscreens} reproduces the serial calculation pixel by pixel on a $33\times33$ test screen.
The capture statuses at $i=60^\circ$ reproduce those of Fig.~\ref{fig:matchedsky}, and no ray in any image was left unresolved.
As an independent check, we also integrated the second-order radial and polar equations in Mino time through their turning points from a distant observer, which reproduces the six angles $\delta_\pm$ of the halos in Tab.~\ref{tab:lensimages} to the quoted digits.

\paragraph*{Spacing of the images next to a light ring.}
The purpose of this paragraph is to derive the factor $e^{\gamma}$ of Sec.~\ref{sec:image} and to show that it is unaffected by a halo outside the light ring.
Let us write Eq.~\eqref{app:mino} as $(dr/d\lambda)^2=V(r)$ with $V=\Delta_B\mathcal R/\Delta_f$.
At a light ring $r_{\rm p}$, one has $V=V^\prime=0$ and $V^{\prime\prime}>0$, so that a small displacement grows as $e^{\kappa\lambda}$ with $\kappa^2=V^{\prime\prime}(r_{\rm p})/2$.
When the screen position is displaced from the edge by $\delta h$, the turning point lies at a distance proportional to $\sqrt{\delta h}$ from the light ring, and the ray spends the Mino time $-\kappa^{-1}\ln\delta h+O(1)$ in its vicinity on the way in and out.
Meanwhile, the azimuth advances at the rate $\dot\phi_{\rm p}=\Phi_r(r_{\rm p})+\xi$ in the equatorial plane.
Therefore, an additional half turn requires that $\delta h$ decreases by the factor $e^{\gamma}$ with
\bqn
\gamma=\frac{\pi\kappa}{|\dot\phi_{\rm p}|} .\label{app:lyapunov}
\eqn
All quantities in this expression are evaluated at $r_{\rm p}$.
If the light ring lies in the cavity, they coincide with those of Kerr at the same $\xi$ and $\eta$, and the halo only enters the $O(1)$ term, which shifts all images by a common factor.
In the Schwarzschild limit, one recovers $\gamma=\pi$.

The images of Fig.~\ref{fig:overlapimage} were calculated by an independent implementation of the above scheme, in which the two radial integrals are evaluated by Gauss-Legendre quadrature to a tolerance of $10^{-8}$.
It reproduces the six angles $\delta_\pm$ of Tab.~\ref{tab:lensimages}.
For the four models, the endpoints of $48$ random rays agree within $2\times10^{-5}$ degrees with a direct integration of the second-order equations, and the values of $\gamma$ from Eq.~\eqref{app:lyapunov} agree with the spacing of the traced rays within $0.1\%$.
The spike with $r_{\rm in}=6M_{\rm B}$ also satisfies the dominant energy condition at the points sampled above.

\section{Comparison with the Newman-Janis tetrad}\label{appA}
In this appendix, we ask whether the present metric could have been obtained by the Newman-Janis algorithm, which is the most common way to add spin to a static halo, and we show that its standard form does not furnish it.
The angular part of the Newman-Janis tetrad fixes a mixed radial-azimuthal component of the inverse metric.
By evaluating that component in the same outgoing coordinates on both sides, one obtains a direct test of the prescription.
For a direct comparison with the usual Newman-Janis complexification of the static seed~\cite{agr-Newman-Janis-01,agr-Newman-Janis-02}, we use outgoing coordinates $u,\varphi$ and fix their normalization in the Kerr cavity.
In the static problem $du=dt-dr/\sqrt{f_{\ast}g_{\ast}}$.
The angular part of the standard complexified tetrad is proportional to $ia\sin\theta(\partial_u-\partial_r)+\partial_\theta+i\csc\theta\,\partial_\varphi$, with denominator $\sqrt2(r+ia\cos\theta)$.
The radial null pair has no azimuthal components.
As a result, the inverse reconstructed as $g^{-1}=-l n-n l+m\bar m+\bar m m$ has $\Sigma g^{r\varphi}=-a$ independently of the complexification of the radial seed functions.
On the other hand, for Eq.~\eqref{Mansatz}, an outgoing system adapted to the separated radial null direction obeys
\bqn
du=dt-\frac{(r^2+a^2)}{\sqrt{\Delta_f\Delta_B}}\,dr,\qquad
d\varphi=d\phi-\frac{\mathcal Y}{\sqrt{\Delta_f\Delta_B}}\,dr .\label{new:EF}
\eqn
Indeed, the $dr$ term in $(r^2+a^2)\,d\phi-\mathcal Y\,dt$ cancels, and the square from $dt-a \sin^2\theta\,d\phi$ cancels $\Sigma\,dr^2/\Delta_B$, so that the coordinate vector $\partial_r$ at fixed $(u,\theta,\varphi)$ is null.
Transforming the inverse metric gives
\bqn
\Sigma g^{ur}=-(r^2+a^2)\sqrt{\Delta_B/\Delta_f},\qquad
\Sigma g^{r\varphi}=-\mathcal Y\sqrt{\Delta_B/\Delta_f} .\label{new:EFInv}
\eqn
Therefore, the standard angular tetrad in these common coordinates would require $\mathcal Y\sqrt{\Delta_B/\Delta_f}=a$ for all radii.
For Eq.~\eqref{new:Y} its limit is $a\sqrt{\mathcal C}$, whereas it equals $a$ in the Kerr cavity.
In other words, the obstruction concerns that particular complexification prescription.
Other ansatz choices, including modified Newman-Janis constructions~\cite{agr-bh-Kerr-55}, require their own comparison of the inverse metrics.

\section{Closed-form quadrature for the inner NFW slope}\label{app:quadrature}
In this appendix, we evaluate the redshift of the cavity in closed form for one profile, so that the reader can follow how the enclosed mass turns into a redshift without numerical integration.
At the inner NFW slope, the mass is rational in $r$.
Therefore, factoring its cubic denominator expresses the lapse in elementary functions and provides a direct check of the redshift used in the numerical comparisons.

For $\alpha=2$ and $r\ge r_{\rm in}$, substituting Eq.~\eqref{massF_ansatz} into the integrand of Eq.~\eqref{BmassFuncFormal} gives
\bqn
 r-2m(r) &=& r-2 M_\mathrm{B}-\frac{2 M_\mathrm{H}}{(r+r_\mathrm{SP})^2} (r-r_{\rm in})^2 \nb\\
&=&\frac{r^3+2r^2(r_\mathrm{SP}-M_\mathrm{B}-M_\mathrm{H})+r(r_\mathrm{SP}^2-4M_\mathrm{B} r_\mathrm{SP}+4M_\mathrm{H} r_{\rm in})-2 (M_\mathrm{B} r_\mathrm{SP}^2+M_\mathrm{H} r_{\rm in}^2)}{(r+r_\mathrm{SP})^2} \nb\\
&=&\frac{(r-r_0)(r-r_1)(r-r_2)}{(r+r_\mathrm{SP})^2} ,\label{threeRootsDef}
\eqn
where the three roots satisfy
\bqn
r_0+r_1+r_2&=&-2(r_\mathrm{SP}-M_\mathrm{B}-M_\mathrm{H}) ,\nonumber \\
r_0r_1+r_0r_2+r_1r_2&=&r_\mathrm{SP}^2-4M_\mathrm{B} r_\mathrm{SP}+4M_\mathrm{H} r_{\rm in} ,\nonumber\\
r_0r_1r_2&=&2 (M_\mathrm{B} r_\mathrm{SP}^2+M_\mathrm{H} r_{\rm in}^2) .\label{rpara}
\eqn
Let $r_0$ be a real root and let $r_1,r_2$ be the remaining real roots or a complex-conjugate pair.
The regularity condition in the halo excludes any pole on the integration interval, and coincident roots are treated by the continuous partial-fraction limit.
For distinct roots,
\bqn
\frac{1}{r-2m(r)}=\frac{\mathcal{X}}{r-r_0}+\frac{\mathcal{V}(2r-r_1-r_2)}{2(r-r_1)(r-r_2)}+\frac{\mathcal{Z}}{(r-r_1)(r-r_2)} ,\label{polyForm}
\eqn
where the real coefficients $\mathcal X,\mathcal V,\mathcal Z$ solve the linear system
\bqn\label{cE1}
\mathcal{X}+\mathcal{V}&=&1 ,\nonumber \\
\mathcal{X}(r_1+r_2)+\mathcal{V}\left(\frac{r_1+r_2}{2}+r_0\right)-\mathcal{Z} &=&-2r_\mathrm{SP} ,\nonumber\\
\mathcal{X} r_1 r_2+\mathcal{V}\frac{(r_1+r_2)r_0}{2}-\mathcal{Z} r_0&=&r_\mathrm{SP}^2 .
\eqn
Using the representation of $q$ in Eq.~\eqref{seed:matchedq}, one finds for $r>r_{\rm in}$
\bqn
\ln\frac{r-2q}{r_{\rm in}-2M_{\rm B}}=\int_{r_{\rm in}}^r\frac{ds}{s-2m(s)}
=\mathcal{X} \ln\left[\frac{r-r_0}{r_{\rm in}-r_0}\right]+ \frac{\mathcal{V}}{2}\ln\left[\frac{(r-r_1)(r-r_2)}{(r_{\rm in}-r_1)(r_{\rm in}-r_2)}\right] +\mathcal{Z}\left[\mathcal{I}(r)-\mathcal{I}(r_{\rm in})\right],\label{AnaSolFull}
\eqn
with
\bqn
\mathcal{I} &=&\left\{\begin{array}{ll}
    \displaystyle\frac{2}{|r_1-r_2|}\left(\arctan{\frac{2r-r_1-r_2}{|r_1-r_2|}}-\frac{\pi}{2}\right),& \mbox{if $r_1,r_2$ are complex},\\[3mm]
    \displaystyle\frac{1}{|r_1-r_2|}\ln\left|\frac{2r-r_1-r_2-|r_1-r_2|}{2r-r_1-r_2+|r_1-r_2|}\right|,& \mbox{if $r_1,r_2$ are real}.
\end{array}\right.\label{defI}
\eqn
By taking $r\to\infty$ and using $\mathcal X+\mathcal V=1$ and $\mathcal I(\infty)=0$, one obtains the integration constant
\bqn
\ln\mathcal C=\ln(r_{\rm in}-2M_{\rm B})-\mathcal X\ln|r_{\rm in}-r_0|
-\tfrac12\mathcal V\ln|(r_{\rm in}-r_1)(r_{\rm in}-r_2)|-\mathcal Z\mathcal I(r_{\rm in}). \label{AnaSol1}
\eqn
For the parameters of Fig.~\ref{anaDKalpha02}, the exact ISCO gives $\mathcal C=4.02382$, the second row of Tab.~\ref{tab:audit}.

\section{Motion and energy conditions of a compact halo}\label{app:compact}

In this appendix, we derive the velocity of the halo matter relative to the ZAMOs, and we show which condition limits the present construction when a part of the halo is close to being trapped.
For convenience, we use the compactness $\kappa(r)\equiv2m(r)/r=1-g_{\ast}$, and the ratio $\zeta(r)\equiv a\sqrt{f_{\ast}}/r$, which is the equatorial velocity of the frame in Eq.~\eqref{new:tetrad} relative to the ZAMOs at linear order in spin.

Let us start with the angular momentum of a shell.
On a slice of constant time, the volume element of the static seed is $r^2 \sin\theta\,dr\,d\theta\,d\phi/\sqrt{g_{\ast}}$.
At linear order, a ZAMO measures the azimuthal momentum density $(\rho_s+p_t)v_Z$, whose lever arm is $r \sin\theta$.
As $v_Z$ is proportional to $\sin\theta$, the angular integral is $\int_0^\pi \sin^3\theta\,d\theta=4/3$, and one arrives at Eq.~\eqref{ec:shell}.
By substituting $\rho_s+p_t=(1+3g_{\ast})m'/(16\pi r^2g_{\ast})$ and $J'=-Jm'/(rg_{\ast})$, the factor $m'$ cancels on both sides, and the first relation of Eq.~\eqref{ec:vz} follows.
The derivative of $\sqrt{g_{\ast}}/(1+3g_{\ast})$ with respect to $g_{\ast}$ is proportional to $1-3g_{\ast}$, which gives the maximum at $g_{\ast}=1/3$.
We note that the logic is the reverse of that in Ref.~\cite{agr-dark-matter-104}, where the angular velocity of an anisotropic fluid is prescribed and the resultant frame dragging is calculated.
Here, the dragging rate is prescribed by the dipole condition in Eq.~\eqref{new:dipolecond}, and the velocity of the matter is the outcome.

For the restricted continuation, we use the flux in Eq.~\eqref{new:oldflux} instead.
In the frame of Eq.~\eqref{new:tetrad}, the matter moves with the velocity $-h_{\rm old}/(\rho_s+p_t)$, and adding $\sin\theta\,\zeta$ gives the velocity relative to the ZAMOs,
\bqn
v_Z^{\rm old}=\frac{a \sin\theta}{r}\left[\sqrt{f_{\ast}}-\frac{2g_{\ast}\,(f_{\ast}-g_{\ast}+m')}{\sqrt{f_{\ast}}\,(1+3g_{\ast})\,m'}\right]+O(a^3).\label{ec:vzold}
\eqn
In this case, the density does not cancel.
At large radius, $f_{\ast}-g_{\ast}$ tends to $\mathcal C-1$ while $m'\simeq\mathcal A/r^2$, so that $|v_Z^{\rm old}|$ grows linearly with $r$ and reaches one half at $r\simeq\sqrt{\mathcal C}\mathcal A/[a(\mathcal C-1)\sin\theta]$, in agreement with Eq.~\eqref{new:tailcriterion}.
On the equator, by evaluating Eq.~\eqref{ec:vzold} for $a/M_{\rm B}=0.5$, one finds that this occurs at $8.1\times10^5M_{\rm B}$ for the baseline halo and already at $69M_{\rm B}$ for the compact spike.

Since the linear terms never violate the null, weak, or strong condition for the dragging function in Eq.~\eqref{new:Y}, we now turn to the terms quadratic in the spin.
By expanding Eq.~\eqref{new:stress} at fixed $m$ and $f_{\ast}$, one finds on the axis, where $h=k=0$ and the energy density is $\epsilon=\rho$,
\bqn
8\pi r^2\epsilon\big|_{\sin\theta=0}=2m'-\frac{a^2}{r^2}\left[3(f_{\ast}-1-\kappa)+\frac{12M_{\rm B}}r+4m'\right]+O(a^4),\label{ec:pole}
\eqn
and on the equator
\bqn
8\pi r^2(\rho+p_r)\big|_{\cos\theta=0}=2m'-\frac{a^2}{r^2}\left[2(3g_{\ast}-1)f_{\ast}+\frac{1+g_{\ast}}{f_{\ast}}-\frac{1+g_{\ast}+4g_{\ast}^2}{g_{\ast}}+\frac{12M_{\rm B}g_{\ast}}r\right]+O(a^4).\label{ec:equator}
\eqn
Both brackets vanish for Kerr, where $\kappa=2M_{\rm B}/r$ and $f_{\ast}=g_{\ast}$, and they reproduce $2\mathcal A-3d_2$ and Eq.~\eqref{new:radnec} at large radius.
In both expressions, the first term is supplied by the local density of the seed.
On the other hand, the remaining terms are produced by the rotation of the geometry and grow with $f_{\ast}$, namely, with the redshift accumulated between the edge and the radius in question.
As a result, the density cannot support the rotation in the region where the halo is dilute but its clock runs fast compared with that of the cavity.

The competition is particularly transparent when $f_{\ast}\gg1$ and $r\gg M_{\rm B}$.
In this limit, the central mass drops out, and the metric depends on the spin only through $\zeta$, whose size is not restricted.
To be specific, the principal values on the axis become
\bqn
8\pi r^2\epsilon=2m'-3\zeta^2,\qquad 8\pi r^2p_r=5\zeta^2,\qquad
8\pi r^2p_\theta=8\pi r^2p_\phi=\frac{\kappa m'}{2(1-\kappa)}+\zeta^2,\label{ec:strong}
\eqn
while the radial null contraction on the equator reads
\bqn
8\pi r^2(\rho+p_r)=2m'-\frac{2(2-3\kappa)\zeta^2}{1-\zeta^2} .\label{ec:strongeq}
\eqn
Therefore, the energy density vanishes near the poles once $\zeta^2=2m'/3$, where every $\epsilon+p_i$ is still positive.
In other words, the violation of the weak energy condition is due to a negative energy density, and it is avoided if
\bqn
\frac{a^2f_{\ast}}{r^2}<\frac23\,m'(r).\label{ec:weak}
\eqn

To see what this requires of the halo, let us consider the range of radii where $m\propto r^\alpha$ and, therefore, $m'=\alpha\kappa/2$.
By making use of $rf_{\ast}'/f_{\ast}=\kappa/(1-\kappa)$, one finds
\bqn
\zeta=\frac{a}{b_{\min}}\left[\frac{27}{4}\kappa^2(1-\kappa)\right]^{1/[2(1-\alpha)]},\label{ec:zeta}
\eqn
whose maximum $a/b_{\min}$ is located at $\kappa=2/3$, namely, at the outer and unstable photon orbit of the halo.
The inequality in Eq.~\eqref{ec:weak} is most restrictive at $\kappa=(1+\alpha)/(2+\alpha)$, where it gives
\bqn
\frac{a}{b_{\min}}<\sqrt{\frac{\alpha(1+\alpha)}{3(2+\alpha)}}
\left[\frac{27(1+\alpha)^2}{4(2+\alpha)^3}\right]^{-1/[2(1-\alpha)]} .\label{ec:powerlaw}
\eqn
The right-hand side is $0.325$, $0.379$, and $0.418$ for $\alpha=1/2$, $2/3$, and $4/5$, respectively.
It involves neither $M_{\rm B}$ nor $M_{\rm H}$.
Therefore, it is the ratio $a/b_{\min}$, rather than $a/M_{\rm B}$, that decides whether the rotating halo respects the weak energy condition.
For halos without photon orbits of their own, $b_{\min}$ is close to the cavity value $3\sqrt3M_{\rm B}$ or larger, and this ratio stays below $0.2$ at any spin.
Once the compactness approaches unity, $b_{\min}$ decreases rapidly, and the condition fails even for a slowly rotating hole.

\begin{table}[!htbp]
\caption{Critical compactness $\max2m/r$ at which the energy conditions and the regularity of the metric are lost when $M_{\rm H}$ increases, for $\alpha=1/2$, $r_{\rm SP}=10^4M_{\rm B}$ and $r_{\rm in}=r_{\rm ISCO}(a)$.
The third and fourth columns give the halo mass and the ratio $a/b_{\min}$ at which the energy density vanishes.
The last column refers to the weak condition of the restricted continuation $\mathcal Y=a$ inside $r_{\rm SP}/10$.}\label{tab:compact}
\begin{ruledtabular}
\begin{tabular}{ccccccccc}
$a/M_{\rm B}$ & dominant & $M_{\rm H}/M_{\rm B}$ & $a/b_{\min}$ & weak & strong & null & $H=0$ & restricted\\ \hline
$0.1$ & $0.800$ & $345.1$ & $0.355$ & $0.904$ & $0.907$ & $0.911$ & $0.923$ & $0.891$\\
$0.2$ & $0.799$ & $325.0$ & $0.357$ & $0.886$ & $0.889$ & $0.895$ & $0.910$ & $0.868$\\
$0.3$ & $0.798$ & $305.9$ & $0.357$ & $0.872$ & $0.876$ & $0.882$ & $0.900$ & $0.850$\\
$0.4$ & $0.796$ & $286.6$ & $0.359$ & $0.858$ & $0.863$ & $0.870$ & $0.891$ & $0.832$\\
$0.5$ & $0.793$ & $266.1$ & $0.359$ & $0.845$ & $0.851$ & $0.859$ & $0.882$ & $0.815$\\
$0.6$ & $0.788$ & $243.8$ & $0.361$ & $0.831$ & $0.837$ & $0.847$ & $0.873$ & $0.797$\\
$0.7$ & $0.779$ & $218.3$ & $0.364$ & $0.815$ & $0.823$ & $0.833$ & $0.863$ & $0.774$\\
$0.8$ & $0.754$ & $187.1$ & $0.367$ & $0.795$ & $0.804$ & $0.816$ & $0.851$ & $0.746$\\
\end{tabular}
\end{ruledtabular}
\end{table}

These estimates are confirmed by the full stress tensor at finite spin, as summarized in Tab.~\ref{tab:compact}.
For each halo mass, the principal stresses are evaluated at six angles, $\cos\theta=0$, $0.25$, $0.5$, $0.75$, $0.9$, and $0.999$, and about sixty radii between the edge and $10^3r_{\rm SP}$, and the critical mass is found by bisection.
At all the spins, the energy density vanishes before the strong and null conditions are lost, and the metric stays regular up to $a/b_{\min}=1.00$ within one percent, so that Eq.~\eqref{ec:reg} is practically also a necessary condition.
Moreover, the masses obtained from Eq.~\eqref{ec:weak} with the actual seed agree with those of the full tensor within $0.1\%$ for $a/M_{\rm B}=0.1$ to $0.8$.
The corresponding ratio $a/b_{\min}$ increases from $0.355$ to $0.367$ in this range, somewhat above the value $0.325$ of the pure power law, since the mass function in Eq.~\eqref{massF_ansatz} rises faster than $r^\alpha$ near the edge.
For $a/M_{\rm B}=0.9$, the dominant condition is violated already by the static seed, as discussed below Eq.~\eqref{ec:dec}, while the density vanishes at $a/b_{\min}=0.375$.
We have also repeated the calculation for $\alpha=1$ at three spins, where the density vanishes at $a/b_{\min}=0.38$ to $0.43$.
In other words, an extended halo violates the weak condition only if its outer photon orbit has a critical impact parameter smaller than about three times the spin parameter, which requires a region that is close to being trapped.

The situation is different for the family of the compact spike, with $\alpha=2/3$ and $r_{\rm SP}=8M_{\rm B}$.
There, the mass function leaves the power-law regime close to its most compact region, and $m'$ decreases as $\mathcal A/r^2$ further out, at the same rate as $\zeta^2$.
As a result, the competition is decided at large radius by Eq.~\eqref{new:sharptail}.
For $a/M_{\rm B}=0.5$, the full stress tensor gives $M_{\rm H}=13.15M_{\rm B}$ for the null condition, which fails first and on the equator, and $13.34M_{\rm B}$ for the energy density, while Eq.~\eqref{new:sharptail} and the condition $2\mathcal A=3d_2$ give $13.14$ and $13.33M_{\rm B}$, respectively.
In comparison, the dominant condition is lost at $12.59M_{\rm B}$, and the halo shares the control of the shadow with the cavity between $11.47$ and $12.52M_{\rm B}$.
Therefore, the entire transition discussed in Sec.~\ref{sec:image} takes place while all four energy conditions are satisfied.

\bibliographystyle{h-physrev}
\bibliography{references_qian}

\end{document}